\documentclass[aps,prd,reprint,nofootinbib]{revtex4-2}

\usepackage{xspace}
\usepackage{amsmath}
\usepackage{graphicx}
\usepackage{csvsimple}
\usepackage{booktabs}
\usepackage{mathtools}
\usepackage{nicematrix}
\usepackage{orcidlink}

\usepackage{graphicx}
\usepackage{amsmath,amssymb,bm,bbm}
\usepackage{hyperref}
\usepackage[capitalise]{cleveref}
\usepackage{autobreak,mathtools}
\usepackage{enumitem}
\usepackage{comment}
\usepackage[dvipsnames]{xcolor}
\usepackage[scr=boondoxo,scrscaled=1.05]{mathalfa}
\usepackage[mode=buildnew]{standalone}
\usepackage{tabularray}
\usepackage{standalone}

\usepackage[normalem]{ulem}

\usepackage{cancel}

\newcolumntype{C}{>{\Centering\arraybackslash}X}
\numberwithin{equation}{section}

\newcommand{\FA}[1]{{\color{purple}{FA: #1}}}
\definecolor{ABlue}{rgb}{0.0,0.7,0.8}

\definecolor{p-r}{RGB}{171, 40, 52}
\hypersetup{colorlinks=true, citecolor=p-r, linkcolor=p-r,urlcolor=p-r}

\newcommand{\bbreakline}{\nonumber\\&\qquad}
\newcommand{\breakline}{\nonumber\\&\quad}

\newcommand{\cornersurf}{\mathfrak{C}}
\newcommand{\ourgauge}{$\tilde G$-gauge}

\begin{document}

\title{Local boundaries in GR and the gauge question for well-posedness}
\author{Antonia Seifert}
\affiliation{Department of Physics and Astronomy, University of Waterloo, Waterloo, ON, N2L 3G1, Canada}
\affiliation{Perimeter Institute for Theoretical Physics, 31 Caroline St. North, Waterloo, ON, N2L 2Y5, Canada}
\author{Fernando Abalos}
\affiliation{Departament de Física \& Institute of
Applied Computing and Community Code (IAC3), Universitat de les Illes Balears, Palma de Mallorca, Baleares E-07122, Spain}
\author{Luis Lehner}
\affiliation{Perimeter Institute for Theoretical Physics, 31 Caroline St. North, Waterloo, ON, N2L 2Y5, Canada}

\begin{abstract}
The initial-boundary value problem (IBVP) for Einstein's equations seeks initial and boundary data that lead to a well-posed evolution. This is considerably harder than for the initial value problem, because the boundary data must at the same time be consistent with the constraints, carry the physical degrees of freedom, and fix the gauge, including the location of the boundary itself. Recent analyses based on different geometrically motivated boundary data have reached apparently different conclusions, particularly for Dirichlet, conformal-volume and conformal--mean-curvature data. \\
We approach this question from the characteristic structure of Einstein's equations. A strongly hyperbolic formulation with auxiliary gauge and constraint metrics separates the incoming characteristic modes into physical, gauge and constraint sectors. Incoming constraint violations are excluded by the boundary conditions, and the remaining modes identify the geometric information the boundary data must carry. This leads to two necessary requirements: the data must be compatible with the constraint-satisfying characteristic fields, and they must determine the incoming fields uniquely. Together with the Kreiss–Lopatinski criterion, which addresses continuous dependence on the data, these requirements provide a framework for determining whether the IBVP is well-posed. Applied to linear perturbations of flat spacetime,  they show that no boundary data containing the conformal class give a strongly well-posed problem, and they clarify the apparently different conclusions of recent analyses. 
\end{abstract}
\maketitle

\section{Introduction}

The initial-boundary value problem for Einstein's equations asks a natural question: which data, in addition to the initial ones,  may be prescribed on a timelike boundary so that the resulting spacetime is determined uniquely and robustly? Traditionally, this question has been approached by proposing particular geometrically motivated boundary data and then studying whether the resulting initial-boundary value problem is well-posed. This strategy has led to several important formulations, beginning with the foundational understanding of the Cauchy problem due to Choquet-Bruhat~\cite{ChoquetBruhat1952}, and continuing through Friedrich's work on asymptotically anti--de Sitter spacetimes~\cite{Friedrich1995,Friedrich2004}, the Friedrich--Nagy formulation for asymptotically flat spacetimes~\cite{FriedrichNagy1999}, and strongly hyperbolic formulations with constraint-preserving boundary conditions~\cite{Kreiss2002,Winicour:2012znc,Sarbach2012}. In this work we revisit this problem, taking as a launching platform the characteristic structure of Einstein's equations and asking what geometric information the incoming characteristic modes carry given a convenient gauge choice. In the strongly hyperbolic formulation considered here, we can separate the incoming characteristic fields at a timelike boundary into three sectors: 
\begin{itemize}[topsep=0pt,itemsep=0pt] \item physical gravitational modes, \item gauge modes, \item constraint modes. \end{itemize}
Our main result is that this decomposition determines two necessary requirements for the boundary data:
\begin{enumerate}[label=(\roman*)]
\item\label{num:intro-ex} they must be compatible with the constraint-satisfying characteristic fields, so that a solution exists; 
\item\label{num:intro-uni} they must determine the incoming characteristic fields uniquely. 
\end{enumerate}
\begin{table*}[t]
  \caption{Well-posedness of the IBVP for different combinations of boundary data and geometry. Any IBVP with boundary data including the conformal class of the boundary metric is not \textit{strongly well-posed in the generalized sense}. The IBVP may however be \textit{well-posed with loss of derivatives} (well-posed in generalized sense and allowing for glancing modes and surface waves at the boundary \cite{motamed2020generalized}). For a flat boundary this depends on how $\tilde h^p$ (the gauge eigenperturbation associated with the boundary normal) enters in the sixth datum. For boundary geometries with lower order terms, the dependencies on $h^+$ (the ``$+$'' polarization) and $\tilde h^n$ (the gauge eigenperturbation associated with the evolution direction) can further affect the well-posedness of the IBVP. In the table, $H_{\perp\perp}$ denotes the component of the metric perturbation in the direction normal to the boundary. $H_\cornersurf$ is the metric perturbation on the slice of the boundary orthogonal to the evolution direction. On a flat boundary, every solution induces a boundary metric with vanishing linearized scalar curvature, as a consequence of the contracted Gauss equation (\cref{sec:contr-gauss}). Dirichlet data that violate this, at normal incidence this corresponds to data with $\mathrm{tr}(H_\cornersurf)\neq0$, admit no solution. Entries quoting a loss of derivatives refer to boundary stability with that loss. For conformal-volume and conformal--mean-curvature data on a flat boundary this extends to well-posedness in the generalized sense (\cref{sec:gen-wp}).
 For conformal-volume and conformal--mean-curvature data on a spherical boundary, the weak Kreiss--Lopatinski criterion holds at $\mathcal O(1/R)$, and the flat losses persist outside the glancing layers. Whether the curvature terms produce growth inside the layers, as found for conformal--mean-curvature data in Refs.~\cite{LiuSantosWiseman2024,LiuReallSantosWiseman2025}, is not decided by the local expansion (\cref{app:loss-cmc-sph}).}
  \label{tab:summary}
  \begin{ruledtabular}    
    \begin{tblr}{
      colspec={XXXX},
      row{1}={font={\bfseries}},
      column{1}={font={\bfseries}},
      columns={halign=c},
      rows={valign=m},
      hlines,vlines
    }
        & Dirichlet data & Conformal-volume data & Conformal--mean-curvature data \\
                Flat boundary & For data with nonzero linearized scalar curvature (at normal incidence, $\mathrm{tr}(H_\cornersurf)\neq0$), ill-posed as no solution exists. For the remaining data, ill-posed due to missing information about boundary location ($H_{\perp\perp}$ not uniquely determined) & Loss of $1$ derivative & Loss of $\frac{3}{2}$ derivatives \\
        Spherical boundary & Boundary location (and thus $H_{\perp\perp}$) determined through lower order terms. Boundary stable, with a loss of $2$ derivatives outside the glancing layers &Loss of $1$ derivative outside the glancing layers; behavior inside the layers not settled by the local expansion & Loss of $\frac{3}{2}$ derivatives outside the glancing layers; behavior inside the layers not settled by the local expansion \\
        General picture & If lower order terms determine location (and thus $H_{\perp\perp}$) $\Longrightarrow$ boundary stable with loss of derivatives (otherwise ill-posed) & Loss of $1$ derivative, lower order terms may cause ill-posedness & Loss of $\frac{3}{2}$ derivatives, lower order terms may cause ill-posedness \\
    \end{tblr}
  \end{ruledtabular}    
\end{table*}

When these two requirements are satisfied, continuous dependence on initial and boundary data --the remaining requirement for well-posed-- can be ascertained through the Kreiss--Lopatinski criterion\footnote{This criterion is often referenced as the \textit{Kreiss--Lopatinski condition}, however we will use the word ``criterion'' to avoid confusion with other conditions mentioned in this work.}~\cite{Kreiss1970,kreiss2004initial, Kreiss:2010uh, Sarbach2012,Hilditch:2013sba, motamed2020generalized}. This gives a classification principle for local boundary data in General Relativity which explains why some geometric data are compatible with the constrained hyperbolic system and others are not. This perspective is particularly useful in light of recent work on local gravitational boundaries. Finite timelike boundaries arise in gravitational observatories~\cite{AnninosGalanteManeerat2023, AnninosAriasGalanteManeerat2025}, finite de Sitter and anti--de Sitter settings~\cite{AnninosGalanteMuhlmann2022,LiuSantosWiseman2024, LiuReallSantosWiseman2025,AnninosGalanteGeorgescuManeeratSvesko2026}, exotic compact objects~\cite{Danielsson:2021ykm,Dailey:2024kjg}, and driven gravitational systems~\cite{Ma:2025rnv}. In parallel, recent mathematical work has studied geometric boundary data including Dirichlet, conformal-volume (so-called twisted Dirichlet), conformal--mean-curvature data, and umbilic boundaries \cite{AndersonAn2025b,AndersonAn2025c,AndersonAn2025a,FournodavlosSmulevici2021}. 
Some of these analyses have led to apparent tensions regarding well-posedness; in particular, when comparing flat and curved boundary geometries. Our framework provides a common interpretation of these results. We find that, in addition to specifying the desired physical content of the boundary conditions, one must determine how these conditions constrain the incoming characteristic modes in the physical, gauge, and constraint sectors. 

We begin by outlining the general formalism for the well-posedness of initial-boundary value problems in \cref{sec:grl-form}.  We illustrate it in  electrodynamics, where the separation into physical, gauge, and constraint modes is particularly simple, in~\cref{sec:em}. We then apply the same logic to Einstein's equations written in a strongly hyperbolic form, derive the corresponding characteristic fields, and identify the restrictions they impose on admissible boundary data in \cref{sec:grav-formalism}. We subsequently analyze Dirichlet, conformal-volume, and conformal--mean-curvature data, comparing with recent results in the literature in \cref{sec:tensions}. We summarize the steps needed for classification in \cref{fig:flowchart} and the results for selected boundary geometries in \cref{tab:summary}, and conclude with some final remarks in \cref{sec:final-words}.


\section{Executive Summary}\label{sec:summary}
In this work we study the vacuum Einstein equations in a strongly hyperbolic modified harmonic gauge with auxiliary gauge and constraint metrics, in which physical, gauge and constraint modes propagate on distinct null cones. The incoming fields at a timelike boundary then separate by sector, which yields a classification of admissible boundary data. For the constraint sector, consistency with the constraints is straightforward to handle. In the gauge sector, one incoming gauge mode displaces the boundary along its normal and must be fixed by the data. Boundary data must be compatible with the incoming physical and remaining gauge modes and must determine them uniquely. Continuous dependence is then decided by the Kreiss--Lopatinski criterion. If its uniform form holds, no derivatives are lost. If only the weak form holds, as is the case at glancing incidence for the data considered here, the problem can be well-posed with a loss of derivatives, and lower-order terms, in particular those due to the extrinsic curvature of the boundary, must be taken into account.

Applied to linear perturbations of flat spacetime, with gauge modes that propagate at least as fast as light (gauge speed $\tilde\alpha\geq1$, which includes harmonic gauge), this classification gives the following. The derivative losses we quote refer to the estimate of the solution at the boundary in terms of the boundary data, which we call boundary stability. Where known results extend this estimate to the interior, we speak of well-posedness in the generalized sense with loss of derivatives.
\begin{itemize}
\item Dirichlet data at a flat boundary. The IBVP is ill-posed. The boundary location is undetermined, and generic data admit no solution.
\item Dirichlet data at a spherical boundary. Any data determine a unique solution. Outside the glancing layers the IBVP is boundary stable, with a loss of two derivatives.
\item Conformal-volume data. On a flat boundary the IBVP is well-posed in the generalized sense, with a loss of one derivative. On a sphere this loss persists outside thin layers around glancing incidence; inside them our local analysis does not settle the question, as for conformal--mean-curvature data.
\item Conformal--mean-curvature data. On a flat boundary the IBVP is well-posed in the generalized sense, with a loss of $\tfrac32$ derivatives. This loss comes from three factors of $\nu$ that stack in a single direction at glancing incidence. On a sphere the curvature can destabilize high-multipole glancing modes~\cite{LiuReallSantosWiseman2025}, and our local analysis does not settle whether the problem remains well-posed.
\item Any data containing the conformal class. Derivatives are always lost, whatever the sixth datum, because the conformal class does not control glancing modes. Lower-order terms are relevant to decide the outcome, with possibly different verdicts for different boundary geometries.
\end{itemize}

These cases are collected in \cref{tab:summary}, and the procedure in \cref{fig:flowchart}.

\section{General formulation}\label{sec:grl-form}

In this section we recall the notion of well-posedness for the initial value problem (IVP) and for the initial-boundary value problem (IBVP), focusing on the class of strongly hyperbolic systems considered in this work. A problem is well-posed if
\begin{enumerate}[itemsep=0pt,topsep=3pt,label=(\Roman*)]
    \item\label{num:def-ex} a solution exists;
    \item\label{num:def-uni} the solution is unique;
    \item\label{num:def-cont} the solution depends continuously on the data---the initial data and, for the IBVP, the boundary data.
\end{enumerate}
A problem that fails any of these requirements is ill-posed.

Our interest is in the IBVP. After linearizing, the linearity of the equations and of the boundary conditions allows us to split the solution as
\begin{align}
u=u_{\mathrm{I}}+u_{\mathrm{B}}.
\end{align}
The first contribution, \(u_{\mathrm{I}}\), carries the initial data. It is obtained by extending the initial data beyond the physical domain and solving the Cauchy problem on the whole space; for constant coefficients it is a superposition of plane waves (\cref{sec:grl-ivp}). It satisfies the initial data but, in general, not the boundary conditions.

The second contribution, \(u_{\mathrm{B}}\), corrects the boundary values without changing the initial data. It solves the homogeneous bulk equations with vanishing initial data and with the boundary conditions
\begin{align}
Bu_{\mathrm{B}}=f-Bu_{\mathrm{I}},
\end{align}
where \(B\) is the linear boundary operator and \(f\) the prescribed boundary data. The effectiveness of this split---that a problem which is well-posed for vanishing initial data remains so for initial data in $L^2$---was shown by Rauch~\cite{Rauch1972}.

Since \(u_{\mathrm{B}}\) has vanishing initial data, a Laplace transform in time turns the bulk equations into homogeneous ones. For a planar boundary, a further Fourier transform along the boundary gives the solutions that decay away from it, and the boundary conditions fix their amplitudes through the Kreiss--Lopatinski matrix (\cref{sec:grl-ibvp}).

This determines the structure of what follows. We first use the plane-wave solutions of the bulk equations to establish strong hyperbolicity and, with it, well-posedness of the IVP. We then study the boundary problem in the Kreiss--Lopatinski framework, which determines how the boundary conditions fix the decaying modes. The uniform Kreiss--Lopatinski condition is sufficient for strong well-posedness of the problem with frozen coefficients in the half-space; the extension to variable coefficients and curved boundaries rests on a localization argument~\cite{Kreiss1970}, which requires the characteristic speeds to have constant multiplicity~\cite{Agranovich1972,Metivier2000}, as is the case for the systems considered here. Finally, when the uniform condition fails, we ask whether well-posedness can still be established with a loss of derivatives (\cref{sec:loss-deriv}); in that case terms of lower order, among them those due to the extrinsic curvature of the boundary, may decide the answer (\cref{sec:ibvp-lo,app:scalar-ex}).

\subsection{Initial value problem}\label{sec:grl-ivp}

The classical theory is presented in Ref.~\cite{kreiss2004initial}. Here we follow instead the matrix-pencil formulation of Ref.~\cite{Abalos:2026kim}, which gives an equivalent but simpler characterization of strong hyperbolicity; its extension to systems with differential constraints is discussed in Refs.~\cite{Aba17, AbaReu18, Aba22, AbaReuHil24}.

We consider the spacetime region $M\equiv\cup_{t\in[0,T)}\Sigma_{t}$, with $T>0$ fixed, foliated by spacelike hypersurfaces $\Sigma_{t}$ and endowed with a Lorentzian metric $g_{ab}$. We denote by $n_{a}$ the unit normal to $\Sigma_{t}$, with $g^{ab}n_{a}n_{b}=-1$. Throughout this work we consider second-order evolution equations on $M$ of the form
\begin{equation}
\mathfrak{N}_{B}^{Aab}\partial_{a}\partial_{b}\Phi^{B}+\text{lower-order
terms}=0\text{.} \label{eq_evo_1}%
\end{equation}
Lowercase Latin indices are spacetime indices; uppercase ones are multi-indices labelling the independent components of the fields $\Phi^{A}$. We assume $\det\left(\mathfrak{N}_{B}^{Aab}n_{a}n_{b}\right)\neq0$, so that the hypersurfaces $\Sigma_{t}$ are non-characteristic and \cref{eq_evo_1} can be solved for the second time derivatives of all components of $\Phi^{A}$. Terms with fewer than two derivatives are of lower order.

Hyperbolicity is a property of the principal part, which governs the propagation of high-frequency perturbations. For a strongly hyperbolic system the IVP remains well-posed when lower-order terms are added: they affect only the constants in the estimates.\footnote{This robustness is specific to strongly hyperbolic systems and, for the IBVP, to boundary conditions satisfying the uniform Kreiss--Lopatinski condition. For weakly hyperbolic systems, and for boundary conditions that satisfy only the weak condition, lower-order terms can decide whether the problem is well-posed; see \cref{sec:loss-deriv} and \cref{app:scalar-ex}.} For a quasilinear system we therefore linearize about a background solution, $\Phi^{A}=\Phi_{0}^{A}+H^{A}$, and keep the principal part,
\begin{align}
\left(  \mathfrak{N}_{0}\right)  _{B}^{Aab}\partial_{a}\partial_{b}%
H^{B}=0.\label{Eq_princ_part_1}%
\end{align}
In the high-frequency limit the wavelength of the perturbation is much shorter than the scale on which the background varies, so the background is locally homogeneous and the principal symbol can be frozen at a spacetime point $P$, $\left(\mathfrak{N}_{0}\right)_{B}^{Aab}\equiv\left.\mathfrak{N}_{B}^{Aab}\right|_{\Phi=\Phi_{0}(P)}$, and treated as constant. Substituting the plane-wave ansatz
\begin{equation}
H^{B}=e^{i\left(  \ell\cdot x\right)  }\mathbbm{h}^{B} \label{plane_wave_ansatz}  
\end{equation}
into \cref{Eq_princ_part_1} gives the characteristic equation
\begin{equation}
\left(  \mathfrak{N}_{0}\right)  _{B}^{Aab}\ell_{a}\ell_{b}\mathbbm{h}^{B}%
=0,\label{eq_char_1}%
\end{equation}
to be solved simultaneously for the characteristic covectors $\ell_{a}$ and the corresponding eigenvectors $\mathbbm{h}^{B}$. We write $\ell$ and $\mathbbm{h}$ for generic characteristic covectors and eigenvectors, and $l$ and $h$, with subscripts or accents, for specific ones.

Following Ref.~\cite{Abalos:2026kim}, \cref{eq_evo_1} is strongly hyperbolic if:
\begin{enumerate}[itemsep=0pt, topsep=0pt,label=(\arabic*)]
    \item\label{num:stghyp-char} writing $\ell_{a}=\mu n_{a}+k_{a}$ with $n^{a}k_{a}=0$, all roots $\mu$ of
    \begin{align}
        p\left(  \mu\right)  =\det\left(  \left( \mathfrak{N}_{0}\right)  _{B}^{Aab}\ell_{a}\ell_{b}\right)
        \label{p_det}
    \end{align}
    are real for every $k_{a}$; they determine the characteristic speeds of the system;
    \item\label{num:stghyp-mult} for every $k_{a}$, the algebraic and geometric multiplicities\footnote{The geometric multiplicity of a root $\mu_i$ is $\dim\ker\left(\left.\left(\mathfrak{N}_{0}\right)_{B}^{Aab}\ell_{a}\ell_{b}\right\vert_{\mu_{i}}\right)$, cf.~\cite{Abalos:2026kim}.} of each root $\mu_{i}$ coincide;
    \item\label{num:stghyp-cont} 
    the eigenvectors $\mathbbm{h}^{B}$ associated with all the roots depend continuously on $k_a$. For variable coefficients one requires, in addition, that these eigenvectors can be chosen to depend smoothly on $k_{a}$ and on the spacetime point.
\end{enumerate}
Since $p$ is homogeneous in $(\mu,k_a)$, one may normalize $k^2=1$, and the frame can be adapted so that $k_a$ has no time component. Under conditions \ref{num:stghyp-char}--\ref{num:stghyp-cont} the frozen-coefficient linearized IVP associated with \cref{eq_evo_1} is well-posed. Indeed, for a suitable first-order reduction,
condition~\ref{num:stghyp-cont} ensures that the
change-of-basis matrix that diagonalizes the principal symbol, and its inverse, are uniformly bounded
over all unit spatial covectors $k_a$, yielding an energy estimate
that guarantees continuous dependence on the initial data.
When the system carries constraints that are propagated by the evolution equations, as in general relativity and electrodynamics, these restrict the initial data on $\Sigma_0$ to the constraint surface. An application of this definition to viscous fluids can be found in Ref.~\cite{Schianchi:2026ayx}. Henceforth we assume that the characteristic speeds have constant multiplicity, which avoids technical complications in the IBVP~\cite{Agranovich1972,Metivier2000}.

The systems considered in this work are strongly hyperbolic under mild assumptions. To make the discussion of boundary conditions concrete, we consider a strongly hyperbolic toy model with $\left\vert A\right\vert=2$ independent components on a four-dimensional spacetime $M$, with constant principal symbol $\left(\mathfrak{N}_{0}\right)_{B}^{Aab}$ and characteristic speeds that come in pairs $\pm\mu_i$. The determinant of the principal symbol then takes the form
\begin{equation}
\det\left(  \left(  \mathfrak{N}_{0}\right)  _{B}^{Aab}\ell_{a}\ell_{b}\right)
=\left(  \mu^{2}-\alpha^{2}k^{2}\right)  \left(  \mu^{2}-\tilde
{\alpha}^{2}k^{2}\right)  =0,\label{eq_det_1}%
\end{equation}
where $\alpha$ and $\tilde{\alpha}$ are real, positive and distinct, and $\left\vert k\right\vert=\sqrt{k^{2}}$. The solution for $H^{B}$ is therefore
\begin{align}
H^{B}&=
\lambda_{+\alpha}
e^{i\left(\alpha\left\vert k\right\vert t+k\cdot x\right)}
\left(h_{+\alpha}\right)^{B}
\bbreakline+
\lambda_{-\alpha}
e^{i\left(-\alpha\left\vert k\right\vert t+k\cdot x\right)}
\left(h_{-\alpha}\right)^{B}
\bbreakline+
\lambda_{+\tilde{\alpha}}
e^{i\left(\tilde{\alpha}\left\vert k\right\vert t+k\cdot x\right)}
\left(h_{+\tilde{\alpha}}\right)^{B}
\bbreakline+
\lambda_{-\tilde{\alpha}}
e^{i\left(-\tilde{\alpha}\left\vert k\right\vert t+k\cdot x\right)}
\left(h_{-\tilde{\alpha}}\right)^{B},
\label{ex_1_sol_1}
\end{align}
where $\left(h_{\pm\alpha}\right)^{B}$ solves \cref{eq_char_1} for $(l_{\pm\alpha})_{a}=\pm\alpha\left\vert k\right\vert n_{a}+k_{a}$, and $\left(h_{\pm\tilde{\alpha}}\right)^{B}$ for $(l_{\pm\tilde\alpha})_{a}=\pm\tilde{\alpha}\left\vert k\right\vert n_{a}+k_{a}$. We refer to these as Fourier modes. The general solution follows by integrating over $k_{a}$, with the coefficients $\lambda_{\pm\alpha}$ and $\lambda_{\pm\tilde{\alpha}}$ fixed by the initial data $\left.H^{B}\right\vert_{\Sigma_{0}}$ and $\left.n^{a}\partial_{a}H^{B}\right\vert_{\Sigma_{0}}$ induced by $\left.\Phi^{A}\right\vert_{\Sigma_{0}}$ and $\left.n^a\partial_{a}\Phi^{A}\right\vert_{\Sigma_{0}}$; it holds within the domain of dependence of the initial data. Conditions \ref{num:stghyp-char} and \ref{num:stghyp-mult} hold trivially, since the four roots are real and simple, and condition \ref{num:stghyp-cont} holds by assumption. The toy model is therefore strongly hyperbolic, and its IVP is well-posed.

\subsection{Initial-boundary value problem and the uniform Kreiss--Lopatinski criterion}\label{sec:grl-ibvp}

In the IVP, the initial data are prescribed throughout space at a fixed time. A spatial Fourier decomposition allows us to study the time evolution of each spatial mode separately.

When the slices $\Sigma_t$ have a boundary $\partial\Sigma_t$, the spacetime region $M$ is bounded by $\mathcal{C}\equiv\cup_{t\in\left[0,T\right)}\partial\Sigma_{t}$, and the IVP is replaced by an IBVP. Throughout this work we take $\mathcal{C}$ to be timelike.
In this setting, the data prescribed on the boundary vary in time and along the tangential directions. A Laplace--Fourier decomposition of these data plays an analogous role to the plane wave ansatz in the IVP, allowing us to study the bulk response to each boundary Laplace-Fourier mode separately.

In addition to the initial data, boundary data must be prescribed,
\begin{equation}
	\left.  B_{A}^{i}\left(  \partial\right)  H^{A}\right\vert _{\mathcal{C}%
	}=\left.  f^i\right\vert _{\mathcal{C}}.\label{Eq_Boundary_1}%
\end{equation}
The linear boundary operator $B_{A}^{i}$ may contain derivatives; the range of the index $i$ is the number of boundary conditions, and $f^i$ are the boundary data. We now discuss sufficient conditions on $B_A^i$ for the IBVP to be strongly well-posed in the generalized sense (Definition~2.5 of Ref.~\cite{motamed2020generalized}) or, when this fails, well-posed in the generalized sense (Definition~2.6 of Ref.~\cite{motamed2020generalized}).

To analyse well-posedness locally, we freeze the coefficients at an arbitrary boundary point and straighten the boundary, which reduces the problem to one with constant coefficients on the half-space
\begin{align}
	M=\left\{x^{a}\in\mathbb{R}^{4}\text{ with }x>0,\ t \in [0, T)\right\},
\end{align}
with boundary
\begin{align}
	\mathcal{C}=\left\{x^{a}\in\mathbb{R}^{4}\text{ with }x=0,\ t \in [0, T)\right\}.
\end{align}

To isolate the response to the boundary data, we set the initial data and the interior sources to zero and keep the boundary data arbitrary. This is the contribution $u_{\rm B}$ of \cref{sec:grl-form}.
After a Laplace transform in time and a Fourier transform in the tangential directions, the field equations reduce to a homogeneous system of ordinary differential equations in the normal coordinate $x$, whose solutions we seek in the form
\begin{align}
H^{B}
&=
e^{st+\nu x}
e^{i(\eta_{2}y+\eta_{3}z)}
\mathbbm{h}^B,
\label{eq:laplace-fourier-org}
\end{align}
with $s$ and $\nu$ complex, $\operatorname{Re}(s)>0$, and $\eta_2,\eta_3$ real. We refer to these as Laplace--Fourier modes.

For the problems considered here the exponential modes $e^{\nu x}$ span all decaying solutions, so a general decaying solution is a linear combination of them.\footnote{Repeated roots $\nu$ do occur, but for $\operatorname{Re}(s)>0$ each has as many independent eigenvectors as its multiplicity, so no generalized modes $x^m e^{\nu x}$ arise. Such modes appear only in the limit $\operatorname{Re}(s)\to0$, at the glancing points where a decaying and a growing root coalesce.}
Substituting the Laplace--Fourier ansatz into the equations \eqref{eq_evo_1} gives the characteristic equation of the IBVP,
\begin{equation}
	\left(  \mathfrak{N}_{0}\right)  _{B}^{Aab}q_{a}q_{b} \mathbbm{h}^B %
	=0,\qquad q_a=(s,\nu,i\eta_{2},i\eta_{3}),\label{eq_char_LF_1}%
\end{equation}
and therefore
\begin{equation}
	\det ( \left(  \mathfrak{N}_{0}\right)  _{B}^{Aab}q_{a}q_{b} ) =0,
	\label{eq:det_LF}
\end{equation}
which determines the admissible values of $\nu$. Here the characteristic equation is solved for $\nu$, the complex component of $q$ along the spacelike normal to the boundary, whereas in the IVP it was solved for $\mu$, the real component of $\ell$ along $n$. \Cref{eq:det_LF} follows from \cref{p_det}, and for the toy model from \cref{eq_det_1}, by replacing $\ell_a$ with $q_a$.

Since the domain is $x>0$, square integrability selects the roots with
\begin{equation}
	\mathrm{Re}(\nu)<0.
\end{equation}
For $\operatorname{Re}(s)>0$, hyperbolicity of the frozen
principal part excludes roots with $\operatorname{Re}(\nu)=0$, so no root
can cross the imaginary axis as $(s,\eta)$ varies within this region.
The number of roots with $\operatorname{Re}(\nu)<0$, counted with
multiplicity, is therefore constant~\cite{Hersh1963,Kreiss1970}.

 The general decaying solution of the transformed homogeneous problem is then
\begin{align}
	H^B
	&=
	e^{st+i(\eta_2y+\eta_3z)}
	\sum_{j}
	\Lambda^j
	e^{\nu_j(s,\eta)x}
	\mathcal H_j^B(s,\eta),
	\label{eq:grl-kl-sol}
\end{align}
where $\nu_j$ are the roots with $\mathrm{Re}(\nu_j)<0$, $\mathcal H_j^B$ the corresponding solutions of \cref{eq_char_LF_1},\footnote{The vectors $\mathcal H_j$ are not unique, and the basis they form must be chosen uniformly well conditioned over the normalized frequency domain: there must be frequency-independent constants $c_0,C_0>0$ such that $c_0|\Lambda|\leq\left|\sum_j\Lambda^j\mathcal H_j(s,\eta)\right|\leq C_0|\Lambda|$. The upper bound keeps the basis vectors bounded; the lower bound prevents them from becoming nearly linearly dependent as the frequency varies.} and $\Lambda^j$ the amplitudes of the modes. 
For the toy model of \cref{sec:grl-ivp}, the decaying roots are
\begin{align}
	\nu_{\alpha}=-\sqrt{\frac{s^{2}}{\alpha^{2}}+|\eta|^{2}},
	\qquad
	\nu_{\tilde{\alpha}}=-\sqrt{\frac{s^{2}}{\tilde{\alpha}^{2}}+|\eta|^{2}},
	\label{eq:negative-nu-alpha}
\end{align}
with the branch chosen so that $\mathrm{Re}(\nu)<0$ for $\mathrm{Re}(s)>0$, and the toy model has two independent Laplace--Fourier modes, $j\in\{\alpha,\tilde{\alpha}\}$.

Applying the boundary operator \eqref{Eq_Boundary_1} to \cref{eq:grl-kl-sol} at $x=0$ gives the algebraic system
\begin{align}
    \mathcal{M}^{i}{}_{j}(s,\eta)\Lambda^{j} &= \widehat{f}^{i},\label{eq:bdy-data-unifKL}\\
	\mathcal{M}^{i}{}_{j}(s,\eta)&\equiv B_{A}^{i}(s,\nu_{j},i\eta)\,\mathcal{H}_{{j}}^{A}.
\end{align}
The number of independent boundary conditions must equal the number of modes with $\mathrm{Re}(\nu_j)<0$, so that $\mathcal M$ is square; in the toy model it is a $2\times2$ matrix.

A first, necessary condition for well-posedness follows at once. For homogeneous boundary data, $\widehat f^{\,i}=0$, we must have
\begin{equation}
	\Lambda^\alpha
	=
	\Lambda^{\tilde{\alpha}}
	=
	0;
\end{equation}
otherwise the homogeneous problem admits a nontrivial mode that decays into the bulk and grows exponentially in time. Because the frozen problem is homogeneous, such a mode comes with the whole family obtained by rescaling $(s,\eta)\to(\lambda s,\lambda\eta)$, $\lambda>0$, whose growth rate increases without bound with the frequency, so that the problem is ill-posed in the sense of Hadamard~\cite{Kreiss:2010uh,motamed2020generalized}. This is the weak Kreiss--Lopatinski criterion,
\begin{equation}
	\det\mathcal M(s,\eta)\neq0,
	\qquad
	\mathrm{Re}(s)>0.\label{eq:weakKL}
\end{equation}
Invertibility at each frequency is not sufficient, since $\mathcal M^{-1}$ may become unbounded as $\operatorname{Re}(s)\to0$. With the rows of $\mathcal M$ and the basis vectors $\mathcal H_j$ scaled so that $\mathcal M$ is homogeneous of degree zero in $(s,\eta)$, a rescaling of the frequencies does not change $\mathcal M$, and it suffices to impose the condition on the normalized hemisphere $|s|^2+|\eta|^2=1$, $\mathrm{Re}(s)\geq0$. There the uniform Kreiss--Lopatinski criterion reads
\begin{align}
	\left\Vert \mathcal{M}^{-1}(s,\eta)\right\Vert &\leq C,& \operatorname{Re}%
	\left(  s\right)  &>0, & \left\vert s\right\vert ^{2}+\left\vert
	\eta\right\vert ^{2}&=1.
\end{align}
Equivalently, if the weak criterion holds and $\mathcal{M}$ extends continuously to $\operatorname{Re}(s)=0$,
\begin{align}
	\lim_{\operatorname{Re}(s)\to0^{+}}
	\det\mathcal{M}(s,\eta)
	&\neq0,
	&
	|s|^{2}+|\eta|^{2}&=1,\label{eq:uniform-kl}
\end{align}
for all normalized frequencies. For nonhomogeneous boundary data this gives
\begin{equation}
	|\Lambda|
	\leq
	C|\widehat f|,
\end{equation}
i.e.\ the amplitudes of the admissible modes are controlled uniformly by the boundary data. The uniform Kreiss--Lopatinski criterion is equivalent to strong boundary stability, and implies strong well-posedness in the generalized sense of the frozen-coefficient problem (see definitions below). This was proved by Kreiss for strictly hyperbolic systems~\cite{Kreiss1970}, and extends to characteristic speeds of constant multiplicity~\cite{Agranovich1972,Metivier2000}; see Ref.~\cite{motamed2020generalized} for a review.
Following Ref.~\cite{motamed2020generalized}, the IBVP for a first-order system $Pu + F = 0$ with vanishing initial
data is \textit{strongly well-posed in the generalized sense} if every smooth,
compactly supported, and compatible pair of data\footnote{Compact support is understood in the spacetime bulk ($x>0$) for the
source $F$ and on the timelike boundary ($x=0$) for the datum $f$. More generally, the estimate applies to noncompact data for $\omega>\omega_0\geq0$, where $\omega_0$ is chosen so that the right-hand side of \eqref{eq:strong-estimate} is finite for every $\omega>\omega_0$.}  $(F,f)$ gives rise
to a unique solution $u$ satisfying
\begin{align}
    &\int_0^\infty e^{-2\omega t}\bigl(\omega \|u\|_{M}^2 +  \|u\|_{\mathcal{C}}^2\bigr)dt 
    \bbreakline\le K\int_0^\infty e^{-2\omega t}\bigl(\tfrac{1}{\omega}\|F\|^2_{M} + \|f\|^2_{\mathcal{C}}\bigr)dt\label{eq:strong-estimate}
\end{align}
for all $\omega > 0$, with $K > 0$ independent of $F$ and  $f$. The notion extends to the second-order systems considered here, with the norms of $u$ replaced by norms that include its first derivatives~\cite{Kreiss:2010uh}. After the Laplace--Fourier transform, a second-order system can always be written as a first-order system of pseudo-differential equations to which the classical theory applies~\cite{KreissWinicour2006,Kreiss:2010uh}; it therefore suffices to verify the uniform Kreiss--Lopatinski criterion for the second-order system itself.

For symmetric hyperbolic systems, maximal dissipative boundary conditions form a class for which well-posedness follows directly from energy estimates~\cite{Sarbach2012}. They need not satisfy the uniform Kreiss--Lopatinski criterion---Neumann data for the wave equation are maximally dissipative but satisfy only the weak criterion (Appendix~\ref{app:scalar-ex})---whereas strictly dissipative conditions do. Conversely, for symmetric hyperbolic systems with constant coefficients the uniform criterion implies strong $L^2$ well-posedness without further structural assumptions, even for characteristic speeds of variable multiplicity~\cite{gues2007uniform}.

\subsection{Well-posedness in the generalized sense}\label{sec:gen-wp}

When the uniform criterion fails, the IBVP may still be well-posed, possibly with a loss of derivatives associated with the frequencies at which $\mathcal M$ becomes singular (\cref{sec:loss-deriv}). We first present the relevant estimates. The initial data vanish throughout this discussion. The possible interior source $F$ and the boundary datum $f$ are first considered separately:
\begin{itemize}[leftmargin=*,itemsep=0pt,topsep=3pt]
    \item \textbf{Interior forcing ($f=0$).}
For a first-order system $Pu+F=0$, \emph{well-posedness in the generalized sense} is defined as the existence, for every admissible source $F$, of a unique solution $u$ satisfying
\begin{align}
    \int_0^\infty e^{-2\omega t}\|u\|_M^2\,dt
    &\le
    \frac{K}{\omega^2}
    \int_0^\infty e^{-2\omega t}\|F\|_M^2\,dt,
\end{align}
for all $\omega>0$, where $K>0$ is independent of $\omega$ and the data. This is the definition used in Ref.~\cite{motamed2020generalized}.
    \item \textbf{Boundary forcing ($F=0$).}
Following Ref.~\cite{Kreiss:2010uh}, \emph{boundary stability} is defined by the weak Kreiss--Lopatinski criterion together with an estimate
\begin{equation}
    \int_0^\infty e^{-2\omega t}
    \|u\|_{\mathcal C}^2\,dt
    \le
    \frac{K}{\omega^\sigma}
    \int_0^\infty e^{-2\omega t}
    \|f\|_{\mathcal C}^2\,dt\label{eq:weak-bdy-stable}
\end{equation}
for some exponent $\sigma$, with constants independent
of the boundary data.\footnote{%
For a boundary operator $B_A^i$ of order one, this estimate
follows if, as $\operatorname{Re}(s)\to0^+$,
\begin{align}
\|\mathcal M^{-1}\| \le C\bigl(|s|^2+|\eta|^2\bigr)^{(q-1)/2}\bigl(\operatorname{Re}(s)\bigr)^{-q}, \qquad q\le1.
\end{align}
Higher-order and mixed-order boundary operators require
the corresponding row and frequency normalizations.
The flat-boundary matrices for conformal-volume and
conformal--mean-curvature data are analyzed
in \cref{sec:loss-bdy-mat}.
For Dirichlet data, this bound cannot hold
because $\det\mathcal M$ vanishes identically.}
\end{itemize}
For second-order systems, the corresponding definitions and estimates use the appropriate derivative norms~\cite{motamed2020generalized,Kreiss:2010uh}.
For $f \neq 0 \neq F$, we refer to the IBVP as \textit{well-posed with loss of derivatives} if the corresponding system with $f = 0$ is well-posed in the generalized sense and for $F=0$, it is boundary stable with a loss of derivatives.

Two statements of different strength appear in this paper. Boundary stability means that the solution at the boundary is controlled by the boundary data, as in \cref{eq:weak-bdy-stable}, possibly with a loss of derivatives. This is what we establish for each set of boundary data, from the growth of $\mathcal M^{-1}$. Well-posedness in the generalized sense requires, in addition, control of the solution in the interior, and we do not derive interior estimates ourselves. We rely instead on Ref.~\cite{motamed2020generalized}, which proves well-posedness in the generalized sense for strictly hyperbolic first-order systems with constant coefficients when the boundary matrix degenerates only at glancing points or at surface waves. That theorem does not cover our system as it stands. Its extension from strictly to strongly hyperbolic systems is conjectured in Ref.~\cite{motamed2020generalized}. Our system is moreover of second order, but after the Laplace--Fourier transform it can be written as a first-order system of pseudo-differential equations~\cite{KreissWinicour2006,Kreiss:2010uh}, and Ref.~\cite{motamed2020generalized} indicates that the analysis carries over to systems of that form, although the details are not given there.

Dirichlet data on a sphere are of a different kind.
The theorem of Ref.~\cite{motamed2020generalized} assumes
boundary stability of the principal part of the problem and concludes
well-posedness in the generalized sense. For a sphere the principal part is
the problem on its tangent plane, and with Dirichlet data that problem is
ill-posed, since its boundary matrix is singular at every frequency.
On the sphere the full boundary matrix is invertible, and
$\mathcal M^{-1}$ grows only polynomially in the frequency, but this is
produced entirely by the terms of order $1/R$, which are lower-order terms
and do not belong to the principal part.
We thus have boundary stability of the full problem but not of its principal
part, and the theorem does not apply. Bounded lower-order terms in the
equations preserve well-posedness in the generalized
sense~\cite{motamed2020generalized} when the principal
problem is already well-posed (we are not aware of a result in which they
make a problem well-posed when its principal part is not). For Dirichlet
data on a sphere we therefore state boundary stability
only, and a derivation of interior estimates would be
needed to conclude generalized well-posedness.

In our analysis we first check the uniform Kreiss--Lopatinski criterion, which involves only the principal part:
\begin{itemize}[leftmargin=*,itemsep=0pt,topsep=3pt] \item If it holds, we can conclude strong well-posedness and the estimate from \cref{eq:strong-estimate} holds. \item If it fails, we turn to the weak criterion, for which terms of lower order have to be taken into account.
\end{itemize}
When the weak criterion holds but the uniform criterion fails, the problem may be well-posed in the generalized sense, and possible loss of derivatives at the boundary needs to be examined. As the uniform criterion fails, lower-order terms can shift the limiting zeros and affect boundary stability, cf. \cref{eq:weak-bdy-stable}, i.e. the loss of derivatives. This is explained in \cref{sec:loss-deriv} and the scalar example in Appendix~\ref{app:scalar-ex} illustrates the analysis. 
The weak Kreiss--Lopatinski criterion can fail in two ways:
\begin{itemize}[leftmargin=*,itemsep=0pt,topsep=3pt] \item If $\det\mathcal{M}$ has an isolated zero with $\operatorname{Re}(s_0)>0$, the problem is ill-posed by the homogeneity argument above, and terms of lower order do not change this (\cref{sec:ibvp-lo}). \item If instead the principal boundary matrix has a kernel at every frequency, lower-order terms of the boundary condition---including those associated with the extrinsic curvature of the boundary---can lift the kernel. The criterion must then be checked for the full boundary matrix.\end{itemize}
For a summary of the verdicts based on Kreiss--Lopatinski criteria and lower order terms, see \cref{tab:kl-cases}.

\begin{table*}[t]
\caption{Kreiss--Lopatinski criteria for the principal IBVP and the
role of lower-order terms.}
\label{tab:kl-cases}
\footnotesize
\begin{tblr}{
  width = \textwidth,
  colspec = {Q[l,t] X[14,l,t] X[25,l,t] X[22,l,t] X[26,l,t]},
  colsep = 3pt,
  rowsep = 3pt,
  hline{1,2,Z} = {solid},
}
Case & Kreiss--Lopatinski criteria, uniqueness & Principal boundary matrix
& Consequence for the principal IBVP & Effect of lower-order terms \\
(1) &
Uniform $\checkmark$\newline Weak $\checkmark$ \newline Uniqueness $\checkmark$ &
$\mathcal M$ is invertible for $\mathrm{Re}(s)>0$, and its inverse
is uniformly bounded on normalized frequencies. &
The IBVP is strongly well-posed, and the estimate in
Eq.~(\ref{eq:strong-estimate}) holds. & None \\
(2) &
Uniform $\times$ \newline Weak $\checkmark$ \newline Uniqueness $\checkmark$ &
$\mathcal M$ is invertible for $\mathrm{Re}(s)>0$, but its inverse
becomes unbounded near a limiting zero at $\mathrm{Re}(s)=0$. &
The IBVP may be well-posed in the generalized sense.
The possible loss of derivatives at the boundary must be examined. &
Lower-order terms can shift the limiting zeros and affect boundary
stability and the possible loss of derivatives. \\
(3) &
Uniform $\times$ \newline Weak $\times$ \newline Uniqueness $\checkmark$ &
$\det\mathcal M(s_0,\eta_0)=0$ for some $\mathrm{Re}(s_0)>0$.
By homogeneity, $\mathcal M(\lambda s_0,\lambda\eta_0)$ is singular
for every $\lambda>0$. &
The IBVP is ill-posed. The corresponding modes have arbitrarily large
growth rates $\lambda\mathrm{Re}(s_0)$. &
Lower-order terms move the zero only by $\mathcal O(1/R)$ in $s$ (by $o(\varrho)$ for a multiple zero) and cannot remove the growth $\propto\varrho$. The IBVP remains ill-posed (\cref{sec:ibvp-lo}).\\
(4) &
Uniform $\times$ \newline Weak $\times$ \newline Uniqueness $\times$ &
$\mathcal M$ has a nontrivial kernel at every frequency with
$\mathrm{Re}(s)>0$. Equivalently, $\det\mathcal M(s,\eta)=0$
for all such $(s,\eta)$. & The verdicts of the Kreiss--Lopatinski criteria are a special case of (3). The IBVP is ill-posed by the same
scaling argument. Uniqueness fails&
Lower-order terms in the boundary conditions, including those
associated with extrinsic curvature, can lift the kernel.
The criteria must then be checked for the full boundary matrix, and at least one derivative is lost, for all directions of incidence rather than only near glancing or surface waves.  \\
\end{tblr}
\end{table*}

\subsection{Initial-boundary value problem with loss of derivatives}\label{sec:loss-deriv}

\newcommand{\ordercond}{a} 
The uniform Kreiss--Lopatinski criterion may fail in two situations, which must be distinguished:
\begin{itemize}[leftmargin=*,itemsep=0pt,topsep=3pt]
    \item
    \textbf{Singularities at limiting frequencies:}
    the weak Kreiss--Lopatinski criterion holds, but $\mathcal M$ becomes singular as $\operatorname{Re}(s)\to0^+$.

    \item
    \textbf{A kernel at every frequency:}
    the principal boundary matrix is identically singular, so the weak Kreiss--Lopatinski criterion fails for the principal problem. Flat-boundary Dirichlet data provide such a case; see \cref{sec:loss-bdy-mat}.
\end{itemize}
As per \cref{sec:grl-ibvp}, a kernel at every frequency makes the principal problem ill-posed, unless terms of lower order lift it (\cref{sec:ibvp-lo}).\footnote{The homogeneity argument uses the principal part only. A zero with $\mathrm{Re}(s) > 0$ that appears once terms of lower order are kept does not scale in this way, and whether it is harmful depends on its behavior at large frequency $\varrho = (|s|^2+|\eta|^2)^{1/2}$. A growth rate $\mathrm{Re}(s)$ that is unbounded as $\varrho\to\infty$ makes the IBVP ill-posed. A bounded one gives exponential growth at a fixed rate, which is compatible with well-posedness on any finite time interval. We return to this in \cref{sec:ibvp-lo}.} We will now focus on the case of limiting singularities throughout this section. In this situation, the uniform Kreiss--Lopatinski criterion fails but the weak criterion holds.

For limiting singularities, the relevant normal roots $\nu_j$ distinguish the following cases as $\operatorname{Re}(s)\to0^+$ in the wave systems considered here:
\begin{itemize}[leftmargin=*,itemsep=0pt,topsep=3pt]
    \item
    \textbf{Glancing.}
    A relevant root satisfies $\nu_j\to0$.

    \item
    \textbf{Surface wave.}
    All roots contributing to the mode retain strictly negative real parts in the limit, so the mode remains localized near the boundary.

    \item
    \textbf{Oscillatory normal mode.}
    A relevant root satisfies $\operatorname{Re}(\nu_j)\to0^-$ and $\operatorname{Im}(\nu_j)\to\kappa\neq0$. Its normal factor tends to $e^{i\kappa x}$, which oscillates without decaying.
\end{itemize}
For strictly hyperbolic first-order systems with constant coefficients and a noncharacteristic boundary, Ref.~\cite{motamed2020generalized} proves generalized well-posedness under the weak Kreiss--Lopatinski criterion when all limiting zeros are of glancing or surface-wave type. The extension to strongly hyperbolic systems is conjectured there. Related results for second-order wave systems are given in Ref.~\cite{Kreiss:2010uh}.

Boundary stability must be checked separately. It can coexist with generalized well-posedness, but it can also hold in oscillatory cases where the required interior regularity estimate fails. In such cases each reflection off the boundary costs one derivative~\cite{Kreiss:2010uh,motamed2020generalized}; we return to them below, when discussing zeros away from glancing.

\subsubsection{Derivative loss for a scalar boundary condition.}

The following discussion explains how many additional derivatives of the boundary data are needed to control the solution. This is determined by how $\mathcal M^{-1}$ grows as the frequency increases. Using $\det\mathcal M$ alone may overestimate the number of derivatives required.
As we assume the weak Kreiss--Lopatinski criterion to hold, all zeros lie on $\operatorname{Re}(s_0)=0$. The question becomes how fast $\mathcal{M}$ degenerates as $s \to s_0$. This determines how many derivatives are lost.

Consider a normalized path $(s,\eta(s))$ that approaches the zero
$(s_0,\eta_0)$ of $\det\mathcal{M}$. Along this path,
$|s|^2+|\eta(s)|^2=1$ and
\begin{align}
    \lim_{\substack{s\to s_0\\ \operatorname{Re}(s)\to0^+}}
    \det\mathcal{M}\bigl(s,\eta(s)\bigr)
    = \det\mathcal{M}(s_0,\eta_0) 
    = 0.
\end{align}
Near the zero, bounding the solution and its first derivatives at the
boundary may require additional derivatives of the prescribed data.
Consider a decaying Laplace--Fourier mode of amplitude $\Lambda$ for which
the boundary condition reduces to the scalar equation
$\mathcal{M}\Lambda=\widehat{f}$, where $\widehat{f}$ is the transformed
boundary datum. The boundary operator has order $a$ if the highest
derivative of the solution appearing in the boundary condition has
order $a$. For example, $u=f$ has order zero, while $\partial_x u=f$ has
order one.

To quantify the loss of derivatives, define the frequency magnitude
$\varrho=(|s|^2+|\eta|^2)^{1/2}$ using the original Laplace--Fourier
variables $(s,\eta)$.
A time derivative
multiplies the mode amplitude by $s$, and a tangential derivative in
the $j$-th direction multiplies it by $i\eta_j$. The combined amplitude
of these first derivatives at the boundary is therefore
\begin{align}
    \varrho|\Lambda|
    = \frac{\varrho}{|\mathcal{M}|}\,|\widehat{f}|.
\end{align}
When $|\mathcal{M}|$ is small, the boundary condition requires a large
solution amplitude $|\Lambda|$ even for a datum of unit amplitude, and
this increases the size of the first time and tangential derivatives
at the boundary.
The reference bound $|\mathcal{M}|\gtrsim\varrho^a$ gives
\begin{align}
    \varrho|\Lambda|\lesssim\varrho^{1-a}|\widehat{f}|.
\end{align}
Without derivative loss, the first time and tangential derivatives at
the boundary are bounded in terms of the $H^{1-a}$ norm of the boundary
datum.

On the normalized frequency sphere, consider a path
$(\bar{s},\bar{\eta})\to(s_0,\eta_0)$ along which
$\bar{\gamma}=\operatorname{Re}(\bar{s})\to0^+$. Suppose that
\begin{align}
    |\mathcal{M}(\bar{s},\bar{\eta})|
    \asymp \bar{\gamma}^{L},
    \qquad L>0.
\end{align}
The boundary symbol tends to zero along this path, so it has no
positive uniform lower bound on the normalized sphere. This is the
failure of the uniform Kreiss--Lopatinski criterion.

To quantify the derivative loss, return to the original frequencies
$(s,\eta)=\varrho(\bar{s},\bar{\eta})$ and keep
$\gamma=\operatorname{Re}(s)>0$ fixed. Since
$\bar{\gamma}=\gamma/\varrho$, approaching the zero along the same
normalized path now corresponds to taking $\varrho\to\infty$.
By homogeneity of order $a$,
\begin{align}
    |\mathcal{M}(s,\eta)|
    = \varrho^a|\mathcal{M}(\bar{s},\bar{\eta})|
    \asymp \varrho^a\left(\frac{\gamma}{\varrho}\right)^L.\label{eq:loss-from-asymp}
\end{align}
For each fixed $\gamma\geq\gamma_0>0$, the factor $\gamma^{-L}$ enters
the constant of the estimate. The extra power $\varrho^L$ relative to
the estimate without loss corresponds to $L$ additional derivatives
of the datum. If the corresponding upper bound holds uniformly in
frequency, the $H^{1-a+L}$ norm of the boundary datum suffices.\footnote{The estimate holds for every fixed $\gamma \geq \gamma_0 > 0$, with a constant of order $\gamma^{-L}$.} The count is sharp. The modes decaying away from the boundary are exact solutions of the frozen-coefficient problem, so no estimate with a smaller loss can hold, and a matching upper bound settles the question. 

This count concerns the estimate at the boundary. For the glancing
and surface-wave cases discussed below, the interior estimate for the
response to $F$ has no derivative loss when
$f=0$~\cite{Kreiss:2010uh,motamed2020generalized}. The interior estimate
for the response to a nonzero boundary datum $f$ can still lose
derivatives. The loss can be smaller than at the boundary because the
interior $L^2$ norm also depends on how quickly the modes decay in the
normal direction. A mode can have a large amplitude at the boundary,
and as its frequency increases, a shorter distance into the interior
is enough for its amplitude to drop to a small fraction of that value.

\subsubsection{Derivative loss for glancing modes.}
Consider as an example the first-order Neumann condition in \cref{app:scalar-ex},
for which $\mathcal{M}=K\nu$ with $K\neq0$ constant. For unit
characteristic speed and tangential frequency $(\eta,0)$, with
$\eta>0$, the normal root satisfies $\nu^2=(s-i\eta)(s+i\eta)$.
At the glancing point $s=i\eta$, $\nu=0$.

Along the path $s=\gamma+i\eta$, with $0<\gamma\ll\eta$,
\begin{align}
    |\nu|^2 &= \gamma\sqrt{\gamma^2+4\eta^2}
    \asymp \gamma\varrho, \label{eq:scale-root}\\
    \varrho &= \sqrt{\gamma^2+2\eta^2}.
\end{align}
Thus the boundary symbol has the scale
\begin{align}
    |\mathcal{M}|\asymp |K|\sqrt{\gamma\varrho}
    = |K|\varrho\left(\frac{\gamma}{\varrho}\right)^{1/2}.
\end{align}
This gives $L=\tfrac12$ along this path, corresponding to a loss of
half a derivative.

To check whether $|\mathcal{M}|$ can become smaller along another
path, take $s=\gamma+i(\eta+\delta)$, with $|\delta|\leq\eta$ and
$0<\gamma\leq\eta$. Then $|s-i\eta|\geq\gamma$, while
$|s+i\eta|\geq\eta$ and $\varrho^2\leq6\eta^2$. Consequently,
\begin{align}
    |\nu|^2 &= |s-i\eta|\,|s+i\eta|
    \geq \frac{\gamma\varrho}{\sqrt{6}}, \\
    |\mathcal{M}|
    &\geq 6^{-1/4}|K|\,\varrho
    \left(\frac{\gamma}{\varrho}\right)^{1/2}.
\end{align}
This lower bound holds throughout the region, and the path $\delta=0$
attains the same order. Thus half a derivative suffices throughout
this region.
Therefore, the Neumann problem is boundary stable with a sharp loss of half a
derivative in the boundary datum $f$. With vanishing initial data and
interior source, the corresponding version of Eq.~\eqref{eq:weak-bdy-stable} is
\begin{equation}
    \int_0^\infty e^{-2\gamma t}
    \bigl\|\partial u(t,0,\cdot)\bigr\|_{L^2_y}^{2}\,dt
    \leq
    \frac{C}{\gamma}\,\|f\|_{H^{1/2}}^{2},    
\end{equation}
where  $\gamma=\operatorname{Re}(s)>0$, $\partial u=(\partial_tu,\partial_xu,\partial_yu)$ and $C$ is
independent of $\gamma$ and $f$.

Each further factor of $\nu$ in the same direction costs another half: the boundary d'Alembertian of \cref{app:scalar-ex} has $\mathcal{M} = \nu^2$ with $\ordercond = 2$ and loses one derivative. Nothing changes for a mode with characteristic speed $\alpha_j$, $\nu_j^2 = s^2/\alpha_j^2 + \eta^2$, except that the glancing point moves to $s = \pm i \alpha_j \eta$.

The same example shows what the count at the boundary means for the energy in the interior. For $K=1$ the solution with boundary datum $\widehat f$ is $\widehat u=(\widehat f/\nu)\,e^{\nu x}$. We insert this into the energy on the slices, $E(t)=\tfrac12\int_{x>0}\bigl(|\partial_t u|^2+|\partial_x u|^2+|\partial_y u|^2\bigr)\,dx\,dy$, and integrate the normal profile, $\int_0^\infty e^{2\operatorname{Re}(\nu)x}dx=1/(2|\operatorname{Re}\nu|)$. Writing $s=\gamma+i\varsigma$, this gives
\begin{align}
    \int_0^\infty e^{-2\gamma t}E(t)\,dt
    =\int\frac{\varrho^2+|\nu|^2}{2}\frac{1}{2\,|\operatorname{Re}\nu|\,}\frac{|\widehat f|^2}{|\nu|^2}\,d\varsigma\,d\eta,
    \label{eq:bulk-energy-neumann}
\end{align}
after exchanging the integral $dt\, dy$ for $d\varsigma\, d\eta$ with Parseval's identity.  Near glancing, $|\nu|^2\asymp\gamma\varrho$ and $|\operatorname{Re}\nu|\asymp(\gamma\varrho)^{1/2}$, so the multiplier grows like $\gamma^{-3/2}\varrho^{1/2}$; a bound of the same order holds at all frequencies, and
\begin{align}
    \int_0^\infty e^{-2\gamma t}E(t)\,dt
    &\leq C\,\gamma^{-3/2}
    \int \varrho^{1/2}\,|\widehat f|^2\,d\varsigma\,d\eta \notag\\
    &= C\,\gamma^{-3/2}\|f\|_{H^{1/4}}^2 .
\end{align}
This gives the bulk part of the estimate in Eq.~\eqref{eq:strong-estimate} for $F=0$,
with a loss of one quarter of a derivative in the boundary datum $f$.
This is half the loss in the boundary trace estimate~\cite{Kreiss:2010uh}.
The difference comes from the normal profile: Near glancing the mode is large at the boundary, but it occupies a layer of depth $1/|\operatorname{Re}\nu|\sim(\gamma\varrho)^{-1/2}$, which shrinks with frequency. In the gravitational problem we count the loss at the boundary from the growth of $\mathcal M^{-1}$. The corresponding estimate for the energy in the interior requires, in addition, the normal profiles of the decaying modes, as in this example, and is not carried out in this work.

\subsubsection{Derivative loss for surface waves and oscillatory normal modes}
We now turn to surface waves and oscillatory normal modes, which can
arise when the boundary determinant vanishes away from glancing.
We consider a zero of the determinant,  at $s_0 = i\omega_0$ with $|\omega_0| \neq \alpha_j \eta$ for all $j$. The roots $\nu_j$ are then analytic in $s$, and so is $\mathcal{M}$. A simple zero gives $|\det\mathcal{M}| \propto |s - s_0| \geq \gamma$, a factor $\gamma/\varrho$ relative to the generic scaling, and costs one derivative. Its physical meaning, however, depends on the roots. If $|\omega_0|<\alpha_j|\eta|$ for all $j$, every decaying root is real and negative at $s_0$, and the zero describes a mode that travels along the boundary and decays into the bulk, a surface wave like the Rayleigh wave of elasticity. The IBVP is then well-posed in the generalized sense~\cite{Kreiss:2010uh,motamed2020generalized}. If $|\omega_0|>\alpha_j|\eta|$ for some $j$, the corresponding root is purely imaginary and the mode propagates into the domain instead of hugging the boundary. Although the weak criterion holds, the problem is unstable: a derivative is lost at each reflection off the boundary, and the estimate cannot be localized~\cite{Kreiss:2010uh,motamed2020generalized}. Zeros at different points of the frequency domain, such as $s_0 = \pm i\eta/\sqrt{2}$ for $2s^2 + \eta^2 = 0$, are each simple, and their losses do not add up.

\subsubsection{Counting derivative loss in the presence of more than one boundary condition}

With several boundary conditions, the rows of $\mathcal{M}$ may have different differential orders $\ordercond_q$, and each row is compared with its own $\varrho^{\ordercond_q}$. The determinant is then only a first indication. Since $\mathcal{M}^{-1} = \operatorname{adj}(\mathcal{M})/\det(\mathcal{M})$, it bounds the loss from above, but it overestimates it whenever $\operatorname{adj}(\mathcal{M})$ vanishes too. The sharp count comes from the rows of $\mathcal{M}^{-1}$, each controlling one amplitude $\Lambda^j$. The loss of the IBVP is the largest among them or, equivalently, is read off the smallest singular value of $\mathcal M$ in a normalized basis. The distinction matters in practice. If $\det\mathcal{M} \propto \nu^3$ comes from three uncoupled columns, each linear in $\nu$, every $\Lambda^j$ sees a single factor and the loss is $\frac{1}{2}$, not $\frac{3}{2}$. Coupling can push the factors into one direction instead. The block
\begin{equation*}
\begin{pmatrix}\nu^2&\nu\\0&\nu^2\end{pmatrix}
\end{equation*}
has singular values of order $\nu$ and $\nu^3$ and loses $\frac32$ derivatives. This is what happens for conformal--mean-curvature data, see \cref{app:loss-cmc-flat}.

A related subtlety concerns factors that multiply a whole column. If they come only from the normalization of the basis vector $\mathcal H_j$, they can be absorbed into $\Lambda^j$, provided the rescaled basis stays uniformly well conditioned (cf.\ the footnote in \cref{sec:grl-ibvp}). Powers of $\varrho$ are harmless in this sense; powers of $s$ in general are not. When a factor of $s$ appears only in the components of $\mathcal H_j$ that the boundary data see, while $|\mathcal H_j|$ itself is of order $\varrho^{k}$, it is a genuine zero of $\mathcal{M}$ at the point $s = 0$, $|\eta| = 1$. It is counted like any other: a pole of order $m$ of $\mathcal{M}^{-1}$ at $s = 0$ gives a factor $(\varrho/|s|)^m \leq (\varrho/\gamma)^m$ and a loss of up to $m$ derivatives. Physically, these are static modes, typically gauge modes, invisible to the boundary data and growing polynomially in time. There is, however, a second way to produce factors of $s$, with no such mode behind it. At $s=0$ the physical and gauge roots coincide, $\nu=\nu_{\tilde\alpha}=-|\eta|$, and a physical eigenperturbation can become parallel to a combination of gauge ones. The kernel of $\mathcal M$ then describes the trivial solution, and the factor of $s$ disappears once a uniformly well-conditioned basis of the incoming subspace is used. A zero should therefore be counted only if the corresponding combination of eigenperturbations does not vanish, or, more simply, the loss should be read off $\|\mathcal M^{-1}\|$ in such a basis.

\subsection{Initial-boundary value problem with lower-order corrections}\label{sec:ibvp-lo}

We write $\mathcal M_0$ for the boundary matrix of the principal problem,
denoted by $\mathcal M$ in the preceding sections, and use $\mathcal M$
for the full boundary matrix, including lower-order terms. In case~(1)
of \cref{tab:kl-cases}, $\mathcal M_0$ satisfies the uniform Kreiss--Lopatinski
criterion, and the IBVP remains well-posed in the presence of
lower-order terms. When the uniform criterion fails, we examine how
lower-order terms affect the singularities of $\mathcal M_0$ and whether
the full boundary matrix admits modes with unbounded growth rates as
the frequency increases. We first discuss cases~(3) and~(4), in which
the weak criterion fails, and then case~(2), in which only the uniform
criterion fails.

Let $R$ be a characteristic length scale, such as the radius of
curvature of the boundary. A term with one fewer derivative than
the boundary operator and a coefficient of order $R^{-1}$ contributes
at relative order $\varepsilon\sim(\varrho R)^{-1}$ at high frequencies.\footnote{For example, the radial
part of the three-dimensional Laplacian is
$\partial_r^2+(2/r)\partial_r$. At a spherical boundary $r=R$, a mode
with radial frequency of order $\varrho$ gives contributions of order
$\varrho^2$ and $2\varrho/R$, respectively. Their ratio is
$2/(\varrho R)$.}

\subsubsection{Case (3) of \texorpdfstring{\cref{tab:kl-cases}}{Table II}: Isolated zero in the right half-plane}

Suppose $\det\mathcal M_0$ has an isolated zero at a normalized
frequency $(\bar s_0,\bar\eta_0)$ with $\operatorname{Re}\bar s_0>0$.
By homogeneity, the principal determinant vanishes at
$(s_0,\eta_0)=\varrho(\bar s_0,\bar\eta_0)$ for every $\varrho>0$.

At each scale $\varrho$, we seek a zero $s_\varepsilon=\varrho\bar s_\varepsilon$
of $\det\mathcal M(s,\eta_0)$ near $s_0=\varrho\bar s_0$, keeping the
tangential frequency $\eta_0=\varrho\bar\eta_0$ fixed. 
If the principal zero is simple, $\det\mathcal M_0(\bar s,\bar\eta_0)$
vanishes linearly in $\bar s-\bar s_0$. The lower-order terms change
the determinant by $\mathcal O(\varepsilon)$ near the zero, so the
shifted zero satisfies $\bar s_\varepsilon=\bar s_0+\mathcal O(\varepsilon)$.
In the original frequency this gives
$s_\varepsilon=\varrho\bar s_\varepsilon
=\varrho\bar s_0+\mathcal O(1/R)$, since
$\varepsilon\sim1/(\varrho R)$. Thus $\operatorname{Re}s_\varepsilon$
grows proportionally to $\varrho$ at high frequencies, and the IBVP
remains ill-posed. The same holds for a zero of any finite order $m$, as the shift is then $\mathcal O(\varepsilon^{1/m})$ in normalized frequency, so that $s_\varepsilon=\varrho\bar s_0+\mathcal O(\varrho^{1-1/m}R^{-1/m})$, and $\operatorname{Re}(s_\varepsilon)$ still grows proportionally to $\varrho$. A single such family of modes suffices for ill-posedness.

\subsubsection{Case (4) of \texorpdfstring{\cref{tab:kl-cases}}{Table II}: A kernel at every frequency}

In this case, $\det\mathcal M_0\equiv0$. This occurs for flat-boundary Dirichlet data in gravity
(see \cref{sec:loss-bdy-mat}).
The principal boundary conditions leave
a combination of incoming modes undetermined at every frequency.
Lower-order terms can lift this kernel.

For a one-dimensional kernel, let $\boldsymbol v$ and $\boldsymbol w$
be right and left null vectors of $\mathcal M_0$, and let $\Lambda$ be
the amplitude along $\boldsymbol v$. The first correction to the
normalized boundary matrix is $\varepsilon\mathcal M_1$, with
$\varepsilon\sim1/(\varrho R)$. Projecting the boundary equation onto
$\boldsymbol w$ gives, to leading order,
\begin{equation}
     \boldsymbol w \cdot \bigl( \varepsilon \mathcal M_1\boldsymbol v\bigr)\Lambda
    = \boldsymbol w \cdot \widehat{\boldsymbol f},
\end{equation}
where $\widehat{\boldsymbol f}$ denotes the normalized boundary data.

Where the expansion is regular and
$\boldsymbol w \cdot \mathcal M_1\boldsymbol v\neq0$, this equation fixes
$\Lambda$. Solving for it introduces a factor
$\varepsilon^{-1}\sim\varrho R$, which costs one derivative in the
boundary estimate at fixed $R$. Where the first-order coupling
vanishes, the kernel may be lifted at a higher order in $\varepsilon$,
with a greater loss of derivatives, or it may persist.

If the full boundary matrix is invertible in a fixed right half-plane
and its inverse grows at most as $\varrho^L$, we obtain boundary
stability with a loss of up to $L$ derivatives. A well-posedness
estimate of the form \eqref{eq:strong-estimate} with derivative loss
also requires an interior estimate. This is not
covered by the results recalled below, in \cref{num:glanc-surf}, since here
$\mathcal M_0$ degenerates at every frequency rather than at isolated
glancing or surface-wave points, and the outcome rests entirely on
terms of lower order. In this case we therefore state our results as
boundary stability with the corresponding loss.

\subsubsection{Case (2) of \texorpdfstring{\cref{tab:kl-cases}}{Table II}: Zeros on the imaginary axis}

Here $\mathcal M_0$ satisfies the weak Kreiss--Lopatinski criterion
\eqref{eq:weakKL} and fails the uniform criterion \eqref{eq:uniform-kl}
at zeros on the imaginary axis. This case is central to our analysis.
On a flat boundary, glancing zeros cost one derivative for
conformal-volume data and $3/2$ for conformal--mean-curvature data in
trace estimates of the form \eqref{eq:weak-bdy-stable}
(see \cref{sec:conf-vol,sec:conf-mean}). For general IBVPs in this
class, we examine how lower-order terms shift the zeros of
$\det\mathcal M_0$ and whether they can produce unbounded positive
growth rates at high frequencies.

\noindent\textbf{Order of vanishing of the principal boundary matrix $\mathcal M_0$.}
In the scalar estimate \eqref{eq:loss-from-asymp}, the factor
$\varrho^a$ accounts for the differential order $a$ of the boundary
operator. Dividing by $\varrho^a$ leaves $(\gamma/\varrho)^L$, which
measures how fast the normalized symbol vanishes along the path
considered there. For a system, we divide each row by $\varrho^{a_q}$,
where $a_q$ is the order of the corresponding boundary condition.
At fixed tangential frequency $\eta$, suppose that the smallest
singular value of the resulting matrix $\mathcal M_0$ vanishes like
$(|s-s_0|/\varrho)^L$ near $s_0$.\footnote{The smallest singular value
controls the growth of the inverse through
$\|\mathcal M_0^{-1}\|_2=1/\sigma_{\min}(\mathcal M_0)$.
Since $|\det\mathcal M_0|=\prod_j\sigma_j(\mathcal M_0)$, the
determinant has the same order of vanishing as the smallest singular
value when all other singular values stay bounded away from zero.}
At glancing, $|\nu|/\varrho$ scales as
$(|s-s_0|/\varrho)^{1/2}$, so a singular value of order
$(|\nu|/\varrho)^k$ gives $L=k/2$. Away from glancing, if only one
singular value tends to zero, an analytic zero of order $m$ of the
determinant gives $L=m$.

\noindent\textbf{Lower-order terms in the boundary matrix.}
With the rows and basis vectors normalized, we expand the full boundary
matrix as
\begin{equation}
    \mathcal M(s,\eta)
    = \mathcal M_0(\bar s,\bar\eta)
    + \varepsilon\,\mathcal M_1(\bar s,\bar\eta)
    + \cdots.
    \label{eq:M-lo-expansion}
\end{equation}
Here $\bar s=s/\varrho$, $\bar\eta=\eta/\varrho$, and
$\varepsilon\sim 1/(\varrho R)$.
In the scalar example of \cref{app:scalar-ex}, the expansion near
glancing contains a correction proportional to
$\varepsilon(\varrho/\nu)^3$. This correction becomes order one
when $|\nu/\varrho|^3\sim\varepsilon$ and grows larger closer to
glancing. In this example, a zero predicted by the truncated
expansion in the region $|\nu/\varrho|^3\lesssim\varepsilon$ may
therefore be spurious. To determine whether a zero exists in this
region and locate it if it does, we must compute the determinant
from the full boundary matrix $\mathcal M$ or use an approximation
that remains valid there.

\noindent\textbf{Displacement of a zero for $\mathcal M$.}
Where the expansion is regular, suppose that only one singular value
tends to zero and that the lower-order terms contribute an
order-$\varepsilon$ correction to the factor of the determinant
that vanishes at $s_0$. Consider the leading-order balance
\begin{equation*}
    \det\mathcal M(s,\eta)
    \propto
    \left(\frac{s-s_0}{\varrho}\right)^L-\varepsilon.
\end{equation*}
At the perturbed zero $s_\varepsilon$, the right-hand side vanishes
to leading order. Taking absolute values gives
\begin{equation*}
    |s_\varepsilon-s_0|
    \sim \varrho\,\varepsilon^{1/L}
    \sim \varrho^{1-1/L}R^{-1/L}.
\end{equation*}
At fixed $R$, this displacement remains bounded for $L\leq 1$ and
grows with frequency for $L>1$. Since $s_0$ lies on the imaginary
axis, the growth rate is $\operatorname{Re}(s_\varepsilon-s_0)$.
Whether it becomes positive and unbounded depends on the direction
of the shift, which must be determined from the full boundary matrix.
For a glancing zero this applies only if the displaced zero lies outside the layer $|\nu/\varrho|^3\lesssim\varepsilon$. With $L=k/2$, the displacement gives $|\nu/\varrho|\sim\varepsilon^{1/k}$, which lies inside the layer for $k<3$ and at its edge for $k=3$. For such zeros the displacement is set by the singular corrections, and a zero that leaves the imaginary axis has $\operatorname{Re}s\sim\varrho^{1/3}R^{-2/3}$, whatever $L$.
This does not contradict the robustness of well-posedness in the generalized sense established in Ref.~\cite{motamed2020generalized}. There, robustness refers to bounded zeroth-order terms added to the bulk equations, which act as a source in the interior estimate, and to changes of the boundary data. The lower-order terms considered here instead enter the boundary operator acting on the solution and are part of the boundary matrix itself: they move its zeros rather than adding a forcing.

\noindent\textbf{Weak criterion for the full boundary matrix $\mathcal M$.}
By homogeneity, if $(s,\eta)$ is a zero of $\mathcal M_0$
with $\operatorname{Re}s>0$, then $(\lambda s,\lambda\eta)$ is also a
zero for every $\lambda>0$. Its growth rate is
$\lambda\operatorname{Re}s$, which becomes arbitrarily large as
$\lambda\to\infty$. This is why the principal criterion
\eqref{eq:weakKL} excludes all zeros with $\operatorname{Re}s>0$.

Lower-order terms break this scaling relation. For example, consider
a zero of the $\det\mathcal M$ of the form
$s_\varepsilon(\eta)=i\eta+1/R$. At the rescaled frequency
$\lambda\eta$, the zero is $s_\varepsilon(\lambda\eta)=i\lambda\eta+1/R$,
and the corresponding time factor is $e^{t/R}e^{i\lambda\eta t}$.
As $\lambda$ increases, the oscillation becomes faster, while the
growth rate remains fixed at $1/R$, independently of the frequency.

The weak Kreiss--Lopatinski criterion for the full boundary matrix
therefore requires
\begin{equation}
    \det\mathcal M(s,\eta)\neq 0
    \qquad\text{for }\operatorname{Re}s>\gamma_0,
    \label{eq:weakKL-lo}
\end{equation}
for some fixed $\gamma_0$ independent of frequency. 

Suppose that, along a high-frequency path at fixed
$\operatorname{Re}s$ in the half-plane where the trace estimate is
sought, the smallest singular value of the normalized principal
boundary matrix $\mathcal M_0$ is of order $\varrho^{-L}$, with
$L>0$, and the lower-order correction is $O(\varrho^{-1})$. Then,
along this path,
\begin{equation*}
    \sigma_{\min}(\mathcal M)
    \leq C\bigl(\varrho^{-L}+\varrho^{-1}\bigr)
    \leq C'\varrho^{-\min(L,1)}.
\end{equation*}
The right-hand side tends to zero as $\varrho\to\infty$, so the
uniform Kreiss--Lopatinski bound for $\mathcal M$ still fails in
that half-plane. The inverse grows at least as fast as
$\varrho^{\min(L,1)}$ along this path, and the boundary trace
estimate therefore requires at least $\min(L,1)$ additional
derivatives of the boundary data.

Once \eqref{eq:weakKL-lo} holds, we check three further conditions.
%
%
\begin{enumerate}[label=(\alph*),itemsep=0pt,topsep=0pt]
\item\label{num:bound-inv}
\textbf{Boundary trace estimate.}
For the normalized full boundary matrix $\mathcal M$, we require
\begin{equation*}
    \|\mathcal M^{-1}\|\leq C\varrho^\ell
    \qquad
    \bigl(\operatorname{Re}s\geq\gamma_0'>\gamma_0\bigr),
\end{equation*}
with a single constant $C$ throughout this half-plane, including
along high-frequency sequences for which a normalized principal
normal root $\nu/\varrho$ tends to zero.\footnote{Near glancing,
lower-order terms can become comparable to the principal term.
If the expansion \eqref{eq:M-lo-expansion} breaks down, the bound
must be proved using the full boundary matrix or an approximation
valid in that region.}

For $F=0$ and a fixed Laplace weight, this bound gives a trace estimate
of the form \eqref{eq:weak-bdy-stable} with $\ell$ additional derivatives
of the scaled boundary data. The loss is optimal if
$\|\mathcal M^{-1}\|\geq c\varrho^\ell$ along a high-frequency sequence
at fixed $\operatorname{Re}s$ in the same half-plane. To determine the
exponent $\sigma$ in \eqref{eq:weak-bdy-stable}, we also need to
estimate how $\|\mathcal M^{-1}\|$ depends on the Laplace weight
$\gamma=\operatorname{Re}s$.

\item\label{num:pure-imag}
\textbf{Exclusion of oscillatory normal modes at limiting zeros.}
At each limiting zero of $\det\mathcal M_0$, we require that every
combination of modes satisfying the homogeneous boundary conditions
have zero amplitude in the oscillatory normal modes. These modes
have nonzero, purely imaginary normal roots and propagate into the
domain. In the oscillatory cases discussed in \cref{sec:loss-deriv},
each reflection can cost a derivative, so the loss can grow with
the number of reflections.

\item\label{num:glanc-surf}
\textbf{Interior estimate and localization.}
For vanishing initial data and $F=0$, \cref{num:bound-inv} controls
the boundary trace at fixed Laplace weight. To obtain an estimate
of the form \eqref{eq:strong-estimate} with derivative loss for these
data, we must also control the interior energy in terms of the
boundary datum $f$. For the wave systems treated in
Ref.~\cite{Kreiss:2010uh}, Theorem~1.4 shows how boundary stability
yields an interior estimate.
To apply the frozen-coefficient estimate to a curved boundary or
to variable coefficients, we must show that it remains valid after
localization. Under the uniform Kreiss--Lopatinski criterion, this
step is justified under the hypotheses
of~\cite{Kreiss1970,Agranovich1972,Metivier2000}.
When only the weak criterion holds, the cases of interest here
include glancing zeros and surface-wave zeros.
For strictly hyperbolic first-order systems with constant coefficients
and a noncharacteristic boundary, Ref.~\cite{motamed2020generalized}
establishes generalized well-posedness under its hypotheses on the
glancing and surface-wave modes. This result controls the interior
response to the source $F$ for homogeneous boundary data ($f=0$).
Its extension to the strongly hyperbolic systems considered here
remains conjectural. For boundary forcing ($F=0$), localization
of the estimate with derivative loss requires a separate justification.

\end{enumerate}
For vanishing initial data and $F=0$, the weak Kreiss--Lopatinski
criterion \eqref{eq:weakKL-lo} for the full boundary matrix and the
inverse bound in \cref{num:bound-inv} give a boundary trace estimate
of the form \eqref{eq:weak-bdy-stable} at fixed Laplace weight, with
a loss of at most $\ell$ derivatives in the scaled boundary data.
For variable coefficients or curved boundaries, this conclusion also
requires the localization argument in \cref{num:glanc-surf}. Our verdicts of well-posedness in the generalized sense are to be read with these assumptions. Where they are not all met, as for Dirichlet data on a sphere (case (4) of \cref{tab:kl-cases}), we state the result as boundary stability with the corresponding loss, as explained in \cref{sec:gen-wp}.

\section{Electrodynamics}\label{sec:em}

Electrodynamics provides a simple setting in which to illustrate how the
characteristic structure restricts admissible boundary data.
Following Refs.~\cite{Kovacs:2020ywu,Abalos:2026kim}, we consider a
spacetime \((M,g_{ab})\), write the electromagnetic tensor as
\(F_{ab}=2\nabla_{[a}A_{b]}\), and introduce the system
\begin{align}
\nabla_a F^{ab}+\hat g^{ba}\nabla_a Z &=0,
\label{eq_ele_1}\\
\tilde g^{ab}\nabla_a A_b &= Z,
\label{eq_ele_2}
\end{align}
where \(\hat g^{ab}\) and \(\tilde g^{ab}\) are auxiliary inverse
Lorentzian metrics.

Decomposing these equations with respect to the foliation gives
evolution equations for the spatial components of \(A_a\), its normal
component, and the auxiliary field \(Z\).
The gauge condition \cref{eq_ele_2} determines the evolution of
\(n^aA_a\), while the term involving \(\hat g^{ab}\) in
\cref{eq_ele_1} governs the propagation of constraint violations.
The role of \(Z\) is analogous to that of the \(Z_4\) variable in the
Einstein equations~\cite{BonaLedvinkaPalenzuelaZacek2003}.
Taking the divergence of \cref{eq_ele_1} yields a homogeneous wave
equation for \(Z\), with principal part
\(\hat g^{ab}\nabla_a\nabla_b Z\).
If the initial data satisfy \(Z=0\) and the Gauss constraint
\(n_b\nabla_aF^{ab}=0\), both \(Z\) and its normal derivative vanish
on \(\Sigma_0\).
Thus \(Z\) remains zero in the domain of dependence of the initial
surface, and the resulting solution satisfies Maxwell's equations.
For an IBVP, boundary conditions must also prevent constraint
violations from entering the domain.

If \(n_a\) is timelike with respect to both auxiliary inverse metrics,
and the null cones of \(g^{ab}\), \(\hat g^{ab}\), and
\(\tilde g^{ab}\) do not intersect away from the zero covector,
the system is strongly hyperbolic~\cite{Kovacs:2020ywu,Abalos:2026kim}.
We exhibit its characteristic fields below for a convenient choice
of auxiliary metrics.

Eliminating \(Z\) using \cref{eq_ele_2} gives four second-order
equations for the components of \(A_a\),
\begin{align}
\nabla_c F^{ca}
+
\hat g^{ac}\nabla_c
\left(
\tilde g^{de}\nabla_d A_e
\right)
=0.
\end{align}
On a fixed background, with the auxiliary metrics prescribed, these
equations are linear in \(A_a\).
Writing
\begin{align}
A_a=A^{(0)}_a+H_a,
\end{align}
where \(A^{(0)}_a\) is a background solution, the perturbation satisfies
\begin{align}
\square H^b
-\nabla_a\nabla^b H^a
+\hat g^{ba}\nabla_a
\left(\tilde g^{cd}\nabla_c H_d\right)
=0.
\end{align}
We take the background to be time independent.
For high-frequency perturbations, we freeze the coefficients and
retain only the principal part, as described in \cref{sec:grl-form}.

With the plane-wave ansatz
\begin{align}
H_a=e^{i\ell_cx^c}h_a,
\end{align}
the principal part gives the characteristic equation
\begin{align}
\mathfrak{N}^{ab}(\ell)h_b
\equiv
\left(
\ell^2 g^{ab}
-\ell^a\ell^b
+\hat g^{ac}\ell_c\,\tilde g^{bd}\ell_d
\right)h_b
=0,
\label{eq_cha_ele_1}
\end{align}
where \(\ell^2:=g^{ab}\ell_a\ell_b\).
Its determinant is proportional to
\begin{align}
\det\mathfrak{N}^{ab}
\propto
\left(g^{ab}\ell_a\ell_b\right)^2
\left(\hat g^{ab}\ell_a\ell_b\right)
\left(\tilde g^{ab}\ell_a\ell_b\right).
\end{align}
The characteristic covectors therefore lie on the union of the three
null cones.

We choose
\begin{align}
\tilde g^{ab}
&=
\left(g^{ab}+n^an^b\right)
-\tilde c_\alpha^2 n^an^b,
\\
\hat g^{ab}
&=
\left(g^{ab}+n^an^b\right)
-\hat c_\alpha^2 n^an^b,
\end{align}
with \(\tilde c_\alpha,\hat c_\alpha>0\),
\(\tilde c_\alpha\neq\hat c_\alpha\), and
\(\tilde c_\alpha,\hat c_\alpha\neq1\).
The coincident-cone limits are relevant to general relativity and
will be discussed in \cref{sec:grav-formalism}.
Let \(\{n_a,e_{1a},e_{2a},k_a\}\) be an orthonormal coframe, with
\(k_a,e_{1a},e_{2a}\) tangent to \(\Sigma_t\).
Choosing \(k_a\) along the spatial projection of \(\ell_a\), we may
write, up to an overall rescaling,
\(\ell_a=\mu n_a+k_a\).

The null covectors associated with the three cones are
\begin{align}
l_a^\pm
&=\pm n_a+k_a,
&
\tilde l_a^\pm
&=\pm\frac{1}{\tilde c_\alpha}n_a+k_a,
&
\hat l_a^\pm
&=\pm\frac{1}{\hat c_\alpha}n_a+k_a.
\label{null_vec_elec}
\end{align}
For a fixed spatial wave covector, the general perturbation takes
the form
\begin{align}
H_a=H_a^++H_a^-,
\label{eq_H_ele_1}
\end{align}
where
\begin{align}
H_a^\pm
&=
e^{i(l^\pm\cdot x)}
\left(
\lambda_{e_1}^\pm h_a^{\pm,e_1}
+\lambda_{e_2}^\pm h_a^{\pm,e_2}
\right)
\bbreakline
+
e^{i(\tilde l^\pm\cdot x)}
\tilde\lambda^\pm\tilde h_a^\pm
+
e^{i(\hat l^\pm\cdot x)}
\hat\lambda^\pm\hat h_a^\pm,
\label{eq:pert-em}
\end{align}
with
\begin{align}
h_a^{\pm,e_{1,2}}
&=e_{1,2a},
\label{h_1_elec}\\
\tilde h_a^\pm
&=\tilde l_a^\pm,
\label{h_2_elec}\\
\hat h_a^\pm
&=
\pm\frac{\hat c_\alpha}{\tilde c_\alpha^2-1}n_a
+\frac{\hat c_\alpha^2}{\hat c_\alpha^2-1}k_a.
\label{h_3_elec}
\end{align}
The full solution follows by integrating over the spatial wave
covectors, restoring their arbitrary magnitude.

The characteristic speeds are
\(\pm1\), \(\pm1/\tilde c_\alpha\), and \(\pm1/\hat c_\alpha\), the analogues of the speeds $\pm \alpha$ and $\pm \tilde\alpha$ of the toy model in \cref{sec:grl-ivp}.
Each physical root has algebraic multiplicity two, while the gauge
and constraint roots are simple.
The eigenvectors in \cref{h_1_elec,h_2_elec,h_3_elec} show that the
geometric and algebraic multiplicities agree.
Their dependence on the direction of \(k_a\) also allows a uniformly
well-conditioned characteristic basis, establishing strong
hyperbolicity.

The eight amplitudes in \cref{eq:pert-em} separate into physical,
gauge, and constraint sectors.
The transverse eigenvectors \(h_a^{\pm,e_{1,2}}\) carry the two
physical polarizations.
The eigenvectors \(\tilde h_a^\pm=\tilde l_a^\pm\) are gradients and
hence describe pure-gauge perturbations, while \(\hat h_a^\pm\)
carry violations of \(Z=0\).
These sectors propagate on the null cones of \(g^{ab}\),
\(\tilde g^{ab}\), and \(\hat g^{ab}\), respectively.

In the coframe \((n,e_1,e_2,k)\), \cref{eq_H_ele_1} reads
\begin{align}
H_a
&=
\left(
\begin{array}{c}
\displaystyle
\frac{1}{\tilde c_\alpha}
e^{i(\tilde l^+\cdot x)}\tilde\lambda^+
+
\frac{\hat c_\alpha}{\tilde c_\alpha^2-1}
e^{i(\hat l^+\cdot x)}\hat\lambda^+
\\
e^{i(l^+\cdot x)}\lambda_{e_1}^+
\\
e^{i(l^+\cdot x)}\lambda_{e_2}^+
\\
\displaystyle
e^{i(\tilde l^+\cdot x)}\tilde\lambda^+
+
\frac{\hat c_\alpha^2}{\hat c_\alpha^2-1}
e^{i(\hat l^+\cdot x)}\hat\lambda^+
\end{array}
\right)
\bbreakline
+
\left(
\begin{array}{c}
\displaystyle
-\frac{1}{\tilde c_\alpha}
e^{i(\tilde l^-\cdot x)}\tilde\lambda^-
-
\frac{\hat c_\alpha}{\tilde c_\alpha^2-1}
e^{i(\hat l^-\cdot x)}\hat\lambda^-
\\
e^{i(l^-\cdot x)}\lambda_{e_1}^-
\\
e^{i(l^-\cdot x)}\lambda_{e_2}^-
\\
\displaystyle
e^{i(\tilde l^-\cdot x)}\tilde\lambda^-
+
\frac{\hat c_\alpha^2}{\hat c_\alpha^2-1}
e^{i(\hat l^-\cdot x)}\hat\lambda^-
\end{array}
\right)
\label{eq:em-inc-out}\\
&\equiv
\left(
\begin{array}{c}
H_n^{\mathrm{gauge}}+H_n^{\mathrm{constr}}
\\
\Lambda_{e_1}
\\
\Lambda_{e_2}
\\
H_k^{\mathrm{gauge}}+H_k^{\mathrm{constr}}
\end{array}
\right),
\label{eq:em-phys-gauge}
\end{align}
where
\begin{align}
\Lambda_{e_j}
=
e^{i(l^+\cdot x)}\lambda_{e_j}^+
+
e^{i(l^-\cdot x)}\lambda_{e_j}^-.
\end{align}
Whether a mode is incoming or outgoing depends on its propagation
direction relative to the boundary.
For the normal-incidence example below, we choose the orientation
so that the \(+\) modes are outgoing and the \(-\) modes incoming.
The boundary equations then determine
\(\{\lambda_{e_1}^-,\lambda_{e_2}^-,
\tilde\lambda^-,\hat\lambda^-\}\)
in terms of the outgoing fields and the prescribed data.

As an example, consider a boundary at \(z=0\), with \(k^a=(\partial_z)^a\).
Evaluating \cref{eq:em-inc-out} at the boundary gives
\begin{align}
-\frac{1}{\tilde c_\alpha}
\tilde\lambda^-e^{i\tilde l^-\cdot x}
-
\frac{\hat c_\alpha}{\tilde c_\alpha^2-1}
\hat\lambda^-e^{i\hat l^-\cdot x}
&=
H_n^{\mathrm{bdy}}
-
\frac{\hat c_\alpha}{\tilde c_\alpha^2-1}
\hat\lambda^+e^{i\hat l^+\cdot x}
\bbreakline
-
\frac{1}{\tilde c_\alpha}
\tilde\lambda^+e^{i\tilde l^+\cdot x},
\label{eq:em-tilde-hat-n}\\
\lambda_{e_1}^-e^{il^-\cdot x}
&=
H_{e_1}^{\mathrm{bdy}}
-\lambda_{e_1}^+e^{il^+\cdot x},
\label{eq:em-tilde-hat-e1}\\
\lambda_{e_2}^-e^{il^-\cdot x}
&=
H_{e_2}^{\mathrm{bdy}}
-\lambda_{e_2}^+e^{il^+\cdot x},
\label{eq:em-tilde-hat-e2}\\
\tilde\lambda^-e^{i\tilde l^-\cdot x}
+
\frac{\hat c_\alpha^2}{\hat c_\alpha^2-1}
\hat\lambda^-e^{i\hat l^-\cdot x}
&=
H_k^{\mathrm{bdy}}
-
\frac{\hat c_\alpha^2}{\hat c_\alpha^2-1}
\hat\lambda^+e^{i\hat l^+\cdot x}
\bbreakline
-
\tilde\lambda^+e^{i\tilde l^+\cdot x}.
\label{eq:em-tilde-hat-k}
\end{align}
The transverse data determine the incoming physical amplitudes
through \cref{eq:em-tilde-hat-e1,eq:em-tilde-hat-e2}.
The remaining two equations couple the gauge and constraint sectors.
Requiring constraint preservation restricts which data may be
prescribed in these equations.

To see this, impose \(Z=0\).
In the frozen-coefficient approximation,
\begin{align}
0=Z
=
\tilde g^{ab}\partial_b A_a^{(0)}
+
\tilde g^{ab}\partial_b H_a^+
+
\tilde g^{ab}\partial_b H_a^-.
\label{eq:em-z-deltaz-0}
\end{align}
The background satisfies the gauge condition, so the first term
vanishes.
The physical and gauge eigenvectors satisfy
\(\tilde g^{ab}\ell_bh_a=0\), leaving
\begin{align}
\tilde g^{ab}\partial_b H_a^\pm
=
i e^{i(\hat l^\pm\cdot x)}
\hat\lambda^\pm
\left(
\hat l_b^\pm\tilde g^{ab}\hat h_a^\pm
\right).
\end{align}
Thus only the constraint modes contribute to \(Z\).
Constraint-satisfying initial data set \(\hat\lambda^+=0\), and the
boundary conditions must enforce \(\hat\lambda^-=0\).

With these amplitudes set to zero,
\cref{eq:em-tilde-hat-n,eq:em-tilde-hat-k} imply
\begin{align}
H_n^{\mathrm{bdy}}
=
\frac{2}{\tilde c_\alpha}
e^{i(\tilde l^+\cdot x)}\tilde\lambda^+
-
\frac{1}{\tilde c_\alpha}H_k^{\mathrm{bdy}}.
\label{eq:em-tilde-hat-cond}
\end{align}
The outgoing amplitude \(\tilde\lambda^+\) is supplied by the bulk
evolution.
Consequently, \(H_n^{\mathrm{bdy}}\) and \(H_k^{\mathrm{bdy}}\) cannot
be prescribed independently: once one is chosen, the other must
satisfy \cref{eq:em-tilde-hat-cond}.
Boundary data that violate this relation admit no
constraint-satisfying solution for the normal-incidence modes
considered here.
When the relation holds, the incoming physical and gauge amplitudes
are uniquely determined, while the incoming constraint amplitude
vanishes.
These are the electromagnetic counterparts of requirements \ref{num:intro-ex} and \ref{num:intro-uni} of the Introduction.
Establishing well-posedness of the full IBVP still requires the
Kreiss--Lopatinski analysis, including modes with tangential
dependence.


\section{Gravitational case}\label{sec:grav-formalism}

We now apply the formalism to Einstein's equations with suitable gauge fixing.
Previous work has examined constraint-preserving boundary conditions in a
symmetric hyperbolic setting~\cite{Calabrese_2003}.
Here we use a strongly hyperbolic formulation whose characteristic fields
separate into physical, gauge, and constraint sectors, following the approach
illustrated for electrodynamics in \cref{sec:em}.

This decomposition allows us to identify restrictions on the boundary data
before addressing continuous dependence. Admissible initial data and
compatibility with the Einstein constraints are necessary for well-posedness;
the remaining stability question requires the Kreiss--Lopatinski analysis
described in \cref{sec:grl-form}~\cite{Kreiss1970,kreiss2004initial,
motamed2020generalized,Hilditch:2013sba}.

We first derive the characteristic fields in \cref{sec:grl-pert} and examine
normal incidence in \cref{sec:pert-bdy-orth}. For the concluding analysis of the Kreiss--Lopatinski criteria in \cref{sec:loss-bdy-mat}, we consider modes with generic incidence for boundary data consisting of the conformal
class of the boundary metric and a sixth datum.
The implications for admissible boundary data are collected in
\cref{sec:bdy-data-conclusion}, with calculations for particular choices given
in \cref{app:loss-data}.

\subsection{General Perturbation}\label{sec:grl-pert}

We consider the vacuum Einstein equations with gauge fixing,
\begin{align}
R_{ab}-\frac12Rg_{ab}-\hat G_{ab}^{~~cd}\nabla_cZ_d&=0,
\label{eq:GR_1}\\
\tilde G^{stfd}\partial_fg_{st}&=Z^d,
\label{eq:gauge_1}
\end{align}
where
\begin{align}
\hat G^{abcd}
&=\frac12\left(\hat g^{bc}g^{da}+\hat g^{ac}g^{db}-\hat g^{ab}g^{dc}\right),\\
\tilde G^{abcd}
&=\frac12\left(\tilde g^{bc}g^{da}+\tilde g^{ac}g^{db}-\tilde g^{ab}g^{dc}\right).
\end{align}
Here $\hat g^{ab}$ and $\tilde g^{ab}$ are auxiliary inverse Lorentzian metrics,
as in \cref{sec:em}. We refer to $\tilde g^{ab}$ as the gauge metric, since it
enters the definition of $Z^d$, and to $\hat g^{ab}$ as the constraint metric,
since it governs constraint propagation.
We also write $G^{abcd}$ for the same expression with the physical metric; i.e., $G^{abcd}=\frac12\left(g^{bc}g^{da}+g^{ac}g^{db}-g^{ab}g^{dc}\right)$.
For $\tilde g^{ab}=\hat g^{ab}=g^{ab}$, the equations recover the harmonic
$Z_4$ formulation, up to the normalization of
$Z_d$~\cite{BonaLedvinkaPalenzuelaZacek2003}.
The gauge condition \cref{eq:gauge_1} is known as modified harmonic
gauge~\cite{Kovacs:2020ywu}; we call it \ourgauge\ here to distinguish it from
other harmonic gauges.

Taking the divergence of \cref{eq:GR_1} and using the contracted Bianchi
identity gives
\begin{align}
0&=-\nabla_a\left(\hat G^{abcd}\nabla_cZ_d\right)
=-\frac12\hat g^{ac}\nabla_a\nabla_cZ^b+\cdots,
\label{eq:constrain_1}
\end{align}
where the omitted terms are of lower differential order in $Z$.
Initial data satisfying the Einstein constraints and $Z_d=0$ also satisfy
$n^a\nabla_aZ_d=0$, by the normal projection of \cref{eq:GR_1}.
With boundary conditions that eliminate incoming constraint violations,
\cref{eq:constrain_1} then implies $Z_d=0$ throughout the evolution.
As in electrodynamics, the evolution system is strongly hyperbolic if $n_a$
is timelike with respect to both auxiliary inverse metrics and the three
null cones do not intersect away from the zero covector.
The discussion in \cref{sec:grl-form} therefore applies.

Eliminating $Z_d$ using \cref{eq:gauge_1} gives
\begin{align}
0&=R_{ab}-\frac12Rg_{ab}
-\hat G_{ab}^{~~cd}\nabla_c\left(\tilde G^{stf}_{~~~~d}\partial_fg_{st}\right)
\nonumber\\
&=-\frac12G_{ab}^{~~cd}\square g_{cd}
+\left(\partial_{(a}\Gamma_{b)}
-\hat g^c_{(a}\partial_{|c|}\tilde\Gamma_{b)}\right)
\bbreakline
+\left(\frac12\hat g_{ab}\partial_c\tilde\Gamma^c
-\frac12g_{ab}\partial_c\Gamma^c\right)+\cdots,
\label{eq:evol_2}
\end{align}
where $\Gamma_a=g^{bc}\Gamma_{abc}$ and
$\tilde\Gamma_a=\tilde g^{bc}\Gamma_{abc}$.
Indices on the auxiliary inverse metrics in this expression are lowered with
the physical metric; in particular,
$\hat g_{ab}=g_{ac}g_{bd}\hat g^{cd}$.
The ellipsis denotes terms containing fewer than two derivatives of the metric.

We linearize about a background solution $(g_0)_{ab}$ and introduce a
high-frequency perturbation,
\begin{align}
g_{ab}&=(g_0)_{ab}+H_{ab},\label{eq:ansatz-g}\\
H_{ab}&=e^{i\ell_ax^a}\mathbbm h_{ab}.\label{eq:ansatz-H}
\end{align}
Freezing the coefficients and retaining the principal part gives
\begin{align}
0&=\underbrace{\left(
-\frac{\ell^2}{2}G^{mnab}
+G^{abcd}\ell_cG^{mnf}_{~~~~d}\ell_f
-\hat G^{abcd}\ell_c\tilde G^{mnf}_{~~~~d}\ell_f
\right)}_{\mathfrak N^{abmn}(\ell)}\mathbbm h_{mn}.
\label{eq:PS_1}
\end{align}
All coefficients are evaluated on the background.
The determinant takes the form
\begin{align}
\det\mathfrak N^{abmn}(\ell)
&=K\left(g^{ab}\ell_a\ell_b\right)^2
\left(\tilde g^{ab}\ell_a\ell_b\right)^4
\left(\hat g^{ab}\ell_a\ell_b\right)^4,
\label{eq:det-gr}
\end{align}
where $K$ is independent of $\ell$ and nonzero.
The characteristic covectors therefore lie on the null cones of the physical,
gauge, and constraint metrics. The powers in \cref{eq:det-gr} give the
corresponding algebraic multiplicities.

For a unit spatial covector $k_a$, choose an orthonormal coframe
$(n_a,e_{1a},e_{2a},k_a)$ with respect to $g_0$.
We take
\begin{align}
\tilde g^{ab}
&=(g^{ab}+n^an^b)-\frac1{\tilde\alpha^2}n^an^b,
\label{eq:aux-metr-tilde}\\
\hat g^{ab}
&=(g^{ab}+n^an^b)-\frac1{\hat\alpha^2}n^an^b,
\label{eq:aux-metr-hat}
\end{align}
with constant $\tilde\alpha,\hat\alpha>0$ and $g=g_0$ (this convention differs from the electromagnetic one of \cref{sec:em}: here $\tilde\alpha$ and $\hat\alpha$ are the gauge and constraint speeds themselves, as in \cref{sec:grl-ivp}).
Unless specified, we assume $\tilde\alpha\neq\hat\alpha$ and
$\{\tilde\alpha,\hat\alpha\}\neq1$, so that the three cones are distinct.
The characteristic equation
\begin{align}
\mathfrak N^{abrs}(\ell)\mathbbm h_{rs}&=0
\label{eq:char-eq}
\end{align}
then admits the null covectors
\begin{align}
l_\pm&=\pm|k| n+k,
&\tilde l_\pm&=\pm\tilde\alpha|k| n+k,
&\hat l_\pm&=\pm\hat\alpha|k| n+k.
\label{eq:eigen-l}
\end{align}

We call the symmetric tensors solving \cref{eq:char-eq}
``eigenperturbations'' and denote their physical, gauge, and constraint
sectors by $h$, $\tilde h$, and $\hat h$, respectively.
The physical and gauge eigenperturbations are
\begin{align}
h_{ab}^\sigma
&=\sigma_{ab}
-\frac{2}{l\cdot\tilde g\cdot l}
l_{(a}\tilde G^{rsf}_{~~~~b)}l_f\sigma_{rs},
\label{eq:h-phys}\\
\tilde h_{ab}^\chi&=\frac{\tilde l_a\chi_b+\tilde l_b\chi_a}{2},
\label{eq:h-gauge}
\end{align}
where
$\sigma_{ab}\in\{e_{1a}e_{1b}-e_{2a}e_{2b},
e_{1a}e_{2b}+e_{1b}e_{2a}\}$, and the four covectors $\chi_a$ are linearly
independent. Here $l\cdot\tilde g\cdot l=\tilde g^{ab}l_al_b$.
For the auxiliary metrics in \cref{eq:aux-metr-tilde,eq:aux-metr-hat},
the correction to $\sigma_{ab}$ in \cref{eq:h-phys} vanishes.
Thus $h_{ab}^\sigma=\sigma_{ab}$, with a regular continuation to
$\tilde\alpha=1$.

For distinct gauge and constraint cones, the constraint eigenperturbations
can be written as
\begin{align}
\hat h_{ab}^\xi
&=G_{abqr}\hat G^{qrst}\hat l_s\xi_t
-\frac{\hat l^2}{\hat l\cdot\tilde g\cdot\hat l}\hat l_{(a}\xi_{b)}
\bbreakline
-\frac{2}{\hat l\cdot\tilde g\cdot\hat l}
\hat l_{(a}\tilde G^{mnf}_{~~~~b)}G_{mnqr}\hat G^{qrst}
\hat l_f\hat l_s\xi_t,
\label{eq:def-hath}\\
\hat h^*_{ab}
&=\hat g_{ab}-\frac{(g\hat g)}2g_{ab}
+\frac4{\hat l\cdot\tilde g\cdot\hat l}\hat l_a\hat l_b
\bbreakline
+\frac{(g\hat g)}{\hat l\cdot\tilde g\cdot\hat l}
\hat l_{(a}(\tilde g\hat l)_{b)}
-\frac{(g\hat g)^2}{2\hat l\cdot\tilde g\cdot\hat l}
\hat l_a\hat l_b.
\label{eq:def-hath*}
\end{align}
Three suitable linearly independent covectors $\xi_a$ are chosen so that,
together with $\hat h^*_{ab}$, these give four independent constraint
eigenperturbations. We use $(g\hat g)=g_{ab}\hat g^{ab}$ and
$(\tilde g\hat l)_a=g_{ab}\tilde g^{bc}\hat l_c$.

When $\hat\alpha=1$, the physical and constraint cones coincide and admit
an alternative basis,
\begin{align}
\hat h^\theta_{ab}
&=(\mathbbm1^{rs}_{ab}+\mathfrak L^{rs}_{ab}
-\hat{\mathfrak L}^{rs}_{ab})\theta_{rs},
\end{align}
where
$\theta_{ab}\in\{e_{1(a}k_{b)},e_{2(a}k_{b)},k_ak_b,
e_{1a}e_{1b}+e_{2a}e_{2b}\}$ and
\begin{align}
\hat{\mathfrak L}^{rs}_{ab}
&=\delta_a^{(r}\delta_b^{s)}
-\frac2{\hat l\cdot\tilde g\cdot\hat l}
\hat l_{(a}\tilde G^{rsf}_{~~~~b)}\hat l_f.
\end{align}
The operator $\mathfrak L$ is defined analogously with $l$ in place of $\hat l$.
This basis also permits the limit $\tilde\alpha\to1$ with $\hat\alpha=1$,
giving $\tilde g=\hat g=g$ and recovering harmonic gauge.
In this limit the principal part of \cref{eq:evol_2} reduces to $-\tfrac12G_{ab}^{~~cd}\Box g_{cd}$, so the system remains strongly hyperbolic (it is in fact symmetric hyperbolic) although the three cones coincide.
The conclusions below do not depend on the explicit choice of basis for
the constraint sector. The eigenperturbations for a flat background,
$g_0=\mathrm{diag}(-1,1,1,1)$, are given in \cref{app:eigenpert}.

For each spatial wave covector, the general solution of the
frozen-coefficient principal equations is a superposition of these modes,
\begin{align}
H_{ab}
&=\sum_{h,\pm}\lambda_{\pm,h}e^{il_\pm\cdot x}(h_\pm)_{ab}
\bbreakline
+\sum_{\tilde h,\pm}\tilde\lambda_{\pm,\tilde h}
e^{i\tilde l_\pm\cdot x}(\tilde h_\pm)_{ab}
\bbreakline
+\sum_{\hat h,\pm}\hat\lambda_{\pm,\hat h}
e^{i\hat l_\pm\cdot x}(\hat h_\pm)_{ab}.
\label{eq:my-ansatz}
\end{align}
The full solution follows by integrating over the spatial wave covectors,
restoring their arbitrary magnitude.
There are twenty amplitudes: two physical, four gauge, and four constraint
amplitudes for each sign.
Their classification as incoming or outgoing depends on the orientation
of the boundary. For normal incidence, we choose the orientation so that
the $+$ modes are outgoing and the $-$ modes incoming.

The physical and gauge eigenperturbations satisfy
\begin{align}
\tilde G^{stfd}\partial_f(e^{il\cdot x}h_{st})
&=i e^{il\cdot x}\tilde G^{stfd}l_fh_{st}=0,\\
\tilde G^{stfd}\partial_f(e^{i\tilde l\cdot x}\tilde h_{st})
&=i e^{i\tilde l\cdot x}\tilde G^{stfd}\tilde l_f\tilde h_{st}=0.
\end{align}
At principal order, the perturbation of the gauge condition therefore receives
contributions only from the constraint sector:
\begin{align}
(\delta Z)^d\big|_{\mathrm{principal}}
&=\tilde G^{stfd}\partial_fH_{st}
\nonumber\\
&=i\sum_{\hat h,\pm}\hat\lambda_{\pm,\hat h}
e^{i\hat l_\pm\cdot x}\tilde G^{stfd}(\hat l_\pm)_f(\hat h_\pm)_{st}.
\label{eq:delta-z}
\end{align}
The variation of $\tilde G^{stfd}$ multiplying $\partial_f(g_0)_{st}$
is of lower order and is omitted here.
Constraint-satisfying initial data eliminate the outgoing constraint
amplitudes, and the boundary conditions must eliminate the incoming ones.
The constraint-satisfying perturbation is consequently
\begin{align}
H_{ab}
&=\sum_{h,\pm}\lambda_{\pm,h}e^{il_\pm\cdot x}(h_\pm)_{ab}
\bbreakline
+\sum_{\tilde h,\pm}\tilde\lambda_{\pm,\tilde h}
e^{i\tilde l_\pm\cdot x}(\tilde h_\pm)_{ab}
\label{eq:my-ansatz-constraint}\\
&=H^+_{ab}+H^-_{ab}.
\label{eq:split-inc-out}
\end{align}
The eigenperturbations may depend on the sign of the wave covector;
the decomposition in \cref{eq:split-inc-out} retains that dependence.

\subsection{Normal Perturbation at the Boundary}\label{sec:pert-bdy-orth}

Consider a timelike boundary $\mathcal C$ with unit spacelike normal $p$,
and choose the foliation so that its unit normal $n$ is tangent to
$\mathcal C$. The intersections of the slices with $\mathcal C$ define
the two-dimensional corner surfaces $\cornersurf$, orthogonal to both
$n$ and $p$. We write the metric perturbation in block form,
\begin{align}
H_{ab}
&=\begin{pmatrix}
H_{\mathcal C}&H_{\mathcal C p}\\
H_{p\mathcal C}&H_{pp}
\end{pmatrix},
&
(H_{\mathcal C})_{ab}
&=\begin{pmatrix}
H_{nn}&H_{n\cornersurf}\\
H_{\cornersurf n}&H_\cornersurf
\end{pmatrix}.
\label{eq:pert-metr-blocks}
\end{align}
Here $H_{\mathcal C}$ and $H_\cornersurf$ are the perturbations of the
induced boundary and corner metrics, with three and two dimensions,
respectively.

We now restrict attention to normal incidence, $k=p$, in the local
orthonormal frame $(n,e_1,e_2,p)$.
The boundary is taken to be timelike with respect to all three metrics.
The outgoing fields are supplied by the bulk evolution, while the boundary
conditions determine the incoming amplitudes.
After setting the four incoming constraint amplitudes to zero, the six
remaining amplitudes are
\begin{align}
\tilde\lambda_{-,\tilde l},\quad
\tilde\lambda_{-,e_1},\quad
\tilde\lambda_{-,e_2},\quad
\tilde\lambda_{-,\tilde m},\quad
\lambda_{-,+},\quad
\lambda_{-,\times}.
\label{eq:lambda-dof}
\end{align}
Here $\tilde l$ and $\tilde m$ label the two independent choices of $\chi$
in the $(n,p)$ plane; in \cref{app:eigenpert} these are the gauge covector
of the mode itself and the one of opposite sign, $\tilde l_\pm$ and $\tilde l_\mp$.

For these modes, each characteristic covector is a linear combination of
$n$ and $p$ and is orthogonal to $e_1$ and $e_2$ with respect to the
physical and auxiliary metrics.
The physical eigenperturbations act only on the corner block and agree
for the incoming and outgoing waves.
Their contribution is
\begin{align}
H^{\mathrm{phys}}_{ab}
&\equiv H^{\mathrm{phys},+}_{ab}+H^{\mathrm{phys},-}_{ab}
\label{eq:phys-decomp}\\
&=\sum_{\sigma,\pm}\lambda_{\pm,\sigma}
e^{il_\pm\cdot x}(h^\sigma_\pm)_{ab}
\nonumber\\
&=\begin{pmatrix}
0&0&0&0\\
0&\Lambda_+&\Lambda_\times&0\\
0&\Lambda_\times&-\Lambda_+&0\\
0&0&0&0
\end{pmatrix},
\label{eq:phys-pert}
\end{align}
where
\begin{align}
\Lambda_j
&=\lambda_{-,j}e^{il_-\cdot x}+\lambda_{+,j}e^{il_+\cdot x},
&j&\in\{+,\times\}.
\label{eq:phys-coeff}
\end{align}
Changing the polarization basis changes the components of $h^\sigma$,
but preserves its vanishing trace on $\mathrm{span}(e_1,e_2)$.
For an unconstrained perturbation, the corner block has three independent
components. For the constraint-satisfying normal-incidence modes considered
here, it is traceless and carries only the two physical polarizations.
Setting the gauge amplitudes $\tilde\lambda$ to zero gives the usual
transverse traceless perturbation.

The gauge eigenperturbations in \cref{eq:h-gauge} have no corner components,
since $\tilde l$ has no projection along $e_1$ or $e_2$.
Their contribution has the form
\begin{align}
H^{\mathrm{gauge}}_{ab}
&\equiv H^{\mathrm{gauge},+}_{ab}+H^{\mathrm{gauge},-}_{ab}
\label{eq:gauge-decomp}\\
&=\sum_{\tilde h,\pm}\tilde\lambda_{\pm,\tilde h}
e^{i\tilde l_\pm\cdot x}(\tilde h_\pm)_{ab}
\nonumber\\
&=\begin{pmatrix}
H^{\mathrm{gauge}}_{nn}&H^{\mathrm{gauge}}_{ne_1}&H^{\mathrm{gauge}}_{ne_2}&H^{\mathrm{gauge}}_{np}\\
H^{\mathrm{gauge}}_{e_1n}&0&0&H^{\mathrm{gauge}}_{e_1p}\\
H^{\mathrm{gauge}}_{e_2n}&0&0&H^{\mathrm{gauge}}_{e_2p}\\
H^{\mathrm{gauge}}_{pn}&H^{\mathrm{gauge}}_{pe_1}&H^{\mathrm{gauge}}_{pe_2}&H^{\mathrm{gauge}}_{pp}
\end{pmatrix}.
\label{eq:gauge-pert}
\end{align}
The pullback of $H^{\mathrm{phys}}+H^{\mathrm{gauge}}$ to the boundary is
therefore
\begin{align}
(H_{\mathcal C})_{ab}
&=\begin{pmatrix}
H^{\mathrm{gauge}}_{nn}&H^{\mathrm{gauge}}_{ne_1}&H^{\mathrm{gauge}}_{ne_2}\\
H^{\mathrm{gauge}}_{e_1n}&\Lambda_+&\Lambda_\times\\
H^{\mathrm{gauge}}_{e_2n}&\Lambda_\times&-\Lambda_+
\end{pmatrix}.
\label{eq:bdy-metric-inc}
\end{align}
The components $H^{\mathrm{gauge}}_{ne_j}$ depend on
$\tilde\lambda_{\pm,e_j}$, while $H^{\mathrm{gauge}}_{nn}$ depends on
$\tilde\lambda_{\pm,\tilde l}$ and $\tilde\lambda_{\pm,\tilde m}$.

Prescribing the induced boundary metric gives
\begin{align}
H_{\mathcal C}^{\mathrm{bdy}}
&=H_{\mathcal C}^++H_{\mathcal C}^-,
\label{eq:give-bdy-data}\\
H_{\mathcal C}^-
&=H_{\mathcal C}^{\mathrm{bdy}}-H_{\mathcal C}^+.
\label{eq:find-inc-data}
\end{align}
These are six linear equations for the incoming amplitudes in
\cref{eq:lambda-dof}, with the outgoing fields and prescribed data on
the right-hand side.
The three off-diagonal equations determine $\tilde\lambda_{-,e_1}$,
$\tilde\lambda_{-,e_2}$, and $\lambda_{-,\times}$.
The corner diagonal equations give
\begin{align}
H_\cornersurf^{\mathrm{bdy}}
&=H_\cornersurf^++H_\cornersurf^-
=\begin{pmatrix}
\Lambda_+&\Lambda_\times\\
\Lambda_\times&-\Lambda_+
\end{pmatrix},
\label{eq:H-bdy-corner}
\end{align}
and hence
\begin{align}
(H_\cornersurf^{\mathrm{bdy}})_{e_1e_1}
&=\Lambda_+,
&(H_\cornersurf^{\mathrm{bdy}})_{e_2e_2}
&=-\Lambda_+.
\end{align}
They determine $\lambda_{-,+}$ and impose the compatibility condition
\begin{align}
\mathrm{tr}(H_\cornersurf^{\mathrm{bdy}})&=0.
\end{align}
If this condition fails, no constraint-satisfying solution exists for
these normal-incidence modes.\footnote{\label{fn:constraints}
At principal order, the normal-incidence compatibility condition is the
corresponding reduction of the contracted Gauss constraint.
For general incidence, the latter gives a differential relation among
the components of $H_{\mathcal C}$; see \cref{sec:contr-gauss}.
The remaining constraint relations involve normal components of the
spacetime metric perturbation.}

The $nn$ equation fixes only one combination of
$\tilde\lambda_{-,\tilde l}$ and $\tilde\lambda_{-,\tilde m}$.
Thus the induced boundary metric supplies five independent conditions on
the six incoming amplitudes, leaving one gauge degree of freedom undetermined.
A sixth independent condition is needed to fix it.
This conclusion concerns the normal-incidence principal problem;
on a curved boundary, lower-order terms can supply information about the
boundary location that is absent at principal order.


\subsection{Boundary Matrix}\label{sec:loss-bdy-mat}

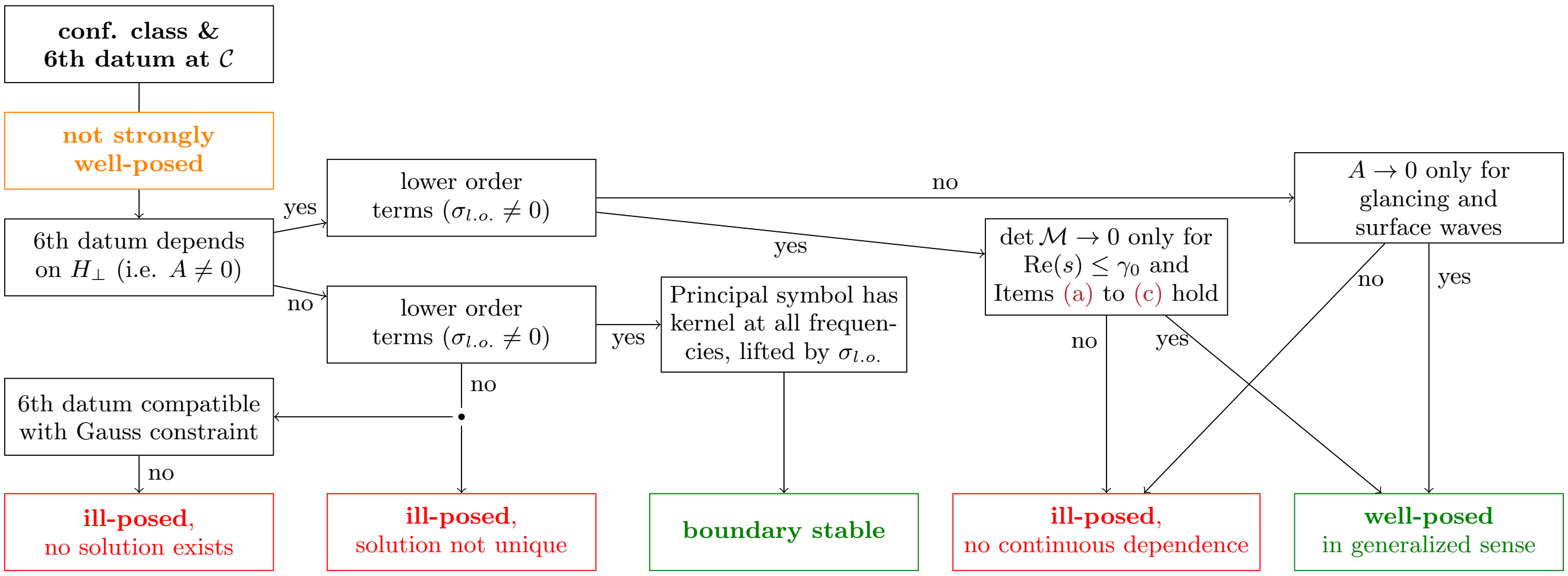
\begin{figure*}
\centering

\usetikzlibrary{shapes.geometric}
\usetikzlibrary{shapes.misc}
\usetikzlibrary{arrows,decorations.markings}
\usetikzlibrary{decorations.text}

\resizebox{\textwidth}{!}{
\newcommand{\dx}{4.2}
\newcommand{\dy}{1}
\newcommand{\wx}{3.5cm}
\newcommand{\wy}{1cm}

\begin{tikzpicture}

    \node[rectangle, fill=white ,minimum width = \wx, minimum height = \wy, draw, align=center] (start) at (\dx,3.1*\dy) {\textbf{conf. class \&}\\\textbf{6th datum at $\mathcal{C}$}};
    \node[rectangle, fill=white ,minimum width = \wx, minimum height = \wy, draw, align=center] (trace) at (\dx,-1.75*\dy) {6th datum compatible\\with Gauss constraint};
    \filldraw[black] (2*\dx,-1.75*\dy) circle (1pt) node (princ-ill) {};
    \node[rectangle, fill=white ,minimum width = \wx, minimum height = \wy, draw, align=center] (6th) at (\dx,0.325*\dy) {6th datum depends\\on $H_{\perp}$ (i.e. $A \neq 0$)};
    \node[rectangle, fill=white ,minimum width = \wx, minimum height = \wy, draw, align=center] (lo-6th) at (2*\dx,1.1*\dy) {lower order\\terms $(\sigma_{l.o.} \neq 0)$};
    \node[rectangle, fill=white ,minimum width = \wx, minimum height = \wy, draw, align=center] (lo) at (2*\dx,-0.55*\dy) {lower order\\terms $(\sigma_{l.o.} \neq 0)$};
    \node[rectangle, align=center, draw, minimum width = \wx, minimum height = \wy] (cont-A) at (5*\dx,1.1*\dy) {$A \to 0$ only for\\glancing and\\surface waves};
    \node[rectangle, align=center, draw] (cont-lo) at (4*\dx,0.2*\dy) {$\det\mathcal{M} \to 0$ only for\\$\mathrm{Re} (s)\leq\gamma_0$ and\\\cref{num:bound-inv,num:pure-imag,num:glanc-surf} hold};
    \node[rectangle, align=center, draw] (kernel) at (3*\dx,-0.55*\dy) {Principal symbol has\\kernel at all frequen-\\cies, lifted by $\sigma_{l.o.}$};
    
    \node[rectangle, draw=black!50!green, fill=white ,minimum width = \wx, minimum height = \wy, draw, align=center] (well) at (5*\dx,-3.25*\dy) {\textcolor{black!50!green}{\textbf{well-posed}}\\\textcolor{black!50!green}{in generalized sense}}; 
    \node[rectangle, draw=black!50!green, fill=white ,minimum width = \wx, minimum height = \wy, draw, align=center] (well2) at (3*\dx,-3.25*\dy) {\textcolor{black!50!green}{\textbf{boundary stable}}}; 
        
    \node[rectangle, draw=red, fill=white ,minimum width = \wx, minimum height = \wy, draw, align=center] (illex) at (\dx,-3.25*\dy) {\textcolor{red}{\textbf{ill-posed},}\\\textcolor{red}{no solution exists}};
    \node[rectangle, draw=red, fill=white ,minimum width = \wx, minimum height = \wy, draw, align=center] (illuni) at (2*\dx,-3.25*\dy) {\textcolor{red}{\textbf{ill-posed},}\\\textcolor{red}{solution not unique}};
    \node[rectangle, draw=red, fill=white ,minimum width = 4cm, minimum height = \wy, draw, align=center] (illcont) at (4*\dx, -3.25*\dy) {\textcolor{red}{\textbf{ill-posed},}\\\textcolor{red}{no continuous dependence}}; 
    
    \draw[->] (princ-ill) -- (trace);
    \draw [->] (6th) -- (lo-6th) node[midway,above] {yes};
    \draw [->] (6th) -- (lo) node[midway,below] {no};
    \draw [->] (lo) -- (kernel) node[midway,below] {yes};
    \draw [->] (lo-6th) -- (cont-lo) node[midway,below] {yes};
    \draw [->] (lo-6th) -- (cont-A) node[midway,above] {no};
    
    \draw [->] (cont-A) -- (well) node[pos=0.15,right] {yes};
    \draw [->] (cont-A) -- (illcont) node[pos=0.15,right] {no};
    \draw [->] (cont-lo) -- (well) node[pos=0.15,left] {yes};
    \draw [->] (cont-lo) -- (illcont) node[pos=0.15,left] {no};
    
    \draw [->] (trace) -- (illex) node[midway,right] {no};
    \draw [-] (lo) -- (princ-ill) node[midway,right] {no};
    \draw[->] (princ-ill) -- (illuni);

    \draw[->] (kernel) -- (well2) ;

    \draw[->] (start) -- (6th) node[midway,rectangle, draw=orange, fill=white ,minimum width = \wx, minimum height = \wy, align=center] {\textcolor{orange}{\textbf{not strongly}}\\\textcolor{orange}{\textbf{well-posed}}};
    
\end{tikzpicture}
}
\caption{Assessment of the IBVP for boundary data consisting of the
conformal class and a sixth datum. No such IBVP is strongly well-posed, but it can be well-posed in the generalized sense, depending on the sixth datum and on the lower order terms. The notions of well-posedness are recalled in
\cref{sec:grl-ibvp}, and in \cref{sec:ibvp-lo} with lower order terms included. \Cref{num:bound-inv} holds, and \cref{num:glanc-surf} applies, if the smallest singular value of $\mathcal M$, in a uniformly well-conditioned basis, vanishes only at glancing points or at simple surface-wave zeros. \Cref{num:pure-imag} requires in addition that no null vector contains modes propagating into the domain. When the kernel of the principal boundary matrix is lifted only by lower-order terms ($A=0$, as for Dirichlet data), the outcome is boundary stability with the corresponding loss (\cref{sec:gen-wp}). Given boundary stability, well-posedness in the generalized sense may be concluded after investigation of interior estimates, but this is not carried out in this work.
$H_\perp$ denotes a component of the spacetime metric perturbation with at least one index normal to the boundary. $\mathcal{M}$ is the boundary matrix of \cref{eq:bdy-mat-grl}; $A$ is the component of the sixth datum along the gauge mode in the direction of the boundary normal $p$, and $\sigma_{l.o.}$ the lower order coupling of the conformal class to the same mode.}
\label{fig:flowchart}
\end{figure*}

So far the waves hit the boundary head-on. For general incidence we return to the Laplace--Fourier decomposition of \cref{eq:laplace-fourier-org}, with Laplace frequency $s$ and wavenumber $\eta$ along the boundary. In the half-space $x>0$, a solution decaying away from the boundary reads
\begin{align}
H_{ab}
&=e^{st+i\eta y}\sum_{j=1}^{6}\Lambda_j e^{\nu_jx}\mathcal H^{(j)}_{ab},
\end{align}
with $\mathrm{Re}(s)>0$ and $\mathrm{Re}(\nu_j)<0$. The index $j$ labels the two physical and four gauge modes left once the constraint modes have been eliminated, $\mathcal H^{(j)}_{ab}$ are the corresponding eigenperturbations, $\nu_j$ their normal roots and $\Lambda_j$ their amplitudes\footnote{ 
In the Cartesian notation of \cref{app:loss-data}, with the boundary at $x=0$ and $\eta$ along $y$, the frame is $(n,p,e_1,e_2)=(t,x,y,z)$.}. For the physical modes $\nu^2=s^2+\eta^2$.
For the gauge modes, $\nu_{\tilde\alpha}^2=s^2/\tilde\alpha^2+\eta^2$, i.e.\ they propagate with speed $\tilde\alpha$.
At the boundary every term carries the same factor $e^{st+i\eta y}$, which we drop, leaving
\begin{align}
\mathcal H_{ab}=\sum_{j=1}^{6}\Lambda_j\mathcal H^{(j)}_{ab}.
\end{align}

The boundary data consist of the conformal class of the induced metric and a sixth datum $X$. Five combinations are blind to a pure conformal rescaling,
$\mathcal H_{nn}+\mathcal H_{e_1e_1}$,
$\mathcal H_{ne_1}$, $\mathcal H_{ne_2}$,
$\mathcal H_{e_1e_2}$ and
$\mathcal H_{e_1e_1}-\mathcal H_{e_2e_2}$, and with them the boundary conditions read
\begin{align}
\begin{pmatrix}
X\\
\mathcal H_{e_1e_1}-\mathcal H_{e_2e_2}\\
\mathcal H_{ne_1}\\
\mathcal H_{nn}+\mathcal H_{e_1e_1}\\
\mathcal H_{e_1e_2}\\
\mathcal H_{ne_2}
\end{pmatrix}
&=\mathcal B_X
\begin{pmatrix}
\tilde\lambda_p\\\lambda_+\\\tilde\lambda_n\\
\tilde\lambda_{e_1}\\\lambda_\times\\\tilde\lambda_{e_2}
\end{pmatrix}.
\label{eq:bdy-mat-grl-def}
\end{align}
The amplitudes $\Lambda_j$ are now named after the modes: $\lambda_+$ and $\lambda_\times$ for the two physical polarizations, and the tilded ones for the four gauge modes. On the left hand side, $X$ is the transformed sixth datum, with the derivatives in its boundary operator evaluated on each mode.

For a flat boundary, \cref{app:loss-data} gives
\begin{align}
\mathcal B_X^{\mathrm{flat}}
&=\begin{pmatrix}
A&B&C&D&E&F\\
0&\nu^2+s^2&0&i\eta&0&0\\
0&0&-i\eta/2&s/2&0&0\\
0&\nu^2&-s&i\eta&0&0\\
0&0&0&0&-\nu&i\eta/2\\
0&0&0&0&0&s/2
\end{pmatrix}.
\label{eq:bdy-mat-flat-original}
\end{align}
Only the first row knows about $X$. Its entries $A,\dots,F$ are the components of $X$ along the six modes, and $A$, the component along the gauge mode that displaces the boundary in the normal direction, will play the leading role.

The matrix also splits into two blocks. With $\eta$ along $e_1$, the modes $\lambda_\times$ and $\tilde\lambda_{e_2}$ are odd under the reflection $e_2\to-e_2$, and so are the data $\mathcal H_{e_1e_2}$ and $\mathcal H_{ne_2}$; all other modes and data are even. A scalar sixth datum, such as the trace of the boundary metric, the volume factor or the trace of the extrinsic curvature, is even, and therefore $E=F=0$. On a sphere this is just the decoupling of the axial (odd-parity) sector from the polar one, and it survives to all orders in $1/R$, with $R$ the radius of the boundary.

The determinant is
\begin{align}
\det\mathcal B_X^{\mathrm{flat}}
&=-\frac{A\nu^3s^3}{2}.
\label{eq:det-flat}
\end{align}
It does not, by itself, fix the derivative loss. As discussed in \cref{sec:loss-deriv}, that requires bounds on the inverse matrix in a uniformly well-conditioned basis, with the rows normalized according to the differential orders of the boundary operators, and factors coming from a degenerate mode basis have to be told apart from genuine zeros of the boundary operator. The factor $s^3$ is of the first kind, whatever the sixth datum. At $s=0$ all normal roots coincide, $\nu=\nu_{\tilde\alpha}=-|\eta|$, and the eigenperturbations become linearly dependent, with a condition number growing like $|s|^{-2}$. The kernel vectors of $\mathcal B_X^\mathrm{flat}$ there describe the trivial solution, which every boundary datum annihilates, $X$ included. In a well-conditioned basis the determinant is proportional to $A\nu^3$, and nothing is lost as $s\to0$. The estimates for the data of this paper are worked out in \cref{app:loss-data}.

To see how the undetermined normal gauge mode couples to the rest once lower order terms enter, a row reduction is useful. We write $M_{\lambda, \mathcal{H}}$ for the component of the boundary matrix in the column of the amplitude $\lambda$ and the row of the datum $\mathcal H$, including lower order corrections, and $T = M_{+,(11-22)} =\nu^2+s^2 + \mathcal{O}(\frac{1}{R})$ for the entry in the $\mathcal H_{e_1e_1}-\mathcal H_{e_2e_2}$ row and $\lambda_+$ column. We define
\begin{align}
\mathcal H_{\mathrm{combined}}
={}&(\mathcal H_{nn}+\mathcal H_{e_1e_1})
-\frac{M_{+,(nn+11)}}T(\mathcal H_{e_1e_1}-\mathcal H_{e_2e_2})\bbreakline-\frac{M_{n,(nn+11)}}{M_{n,(n1)}}\mathcal H_{ne_1}.
\end{align}
This removes the $\lambda_+$ and $\tilde\lambda_n$ entries of the fourth row, exactly, also when lower order corrections are included, and leaves the determinant unchanged. The coefficients are singular at $\eta=0$ and $T=0$, and there we keep the original boundary equations.

On a curved boundary, the simplest model keeps a single new coupling, $\sigma_{l.o.}$, of the normal gauge mode to $\mathcal H_{nn}+\mathcal H_{e_1e_1}$. For a sphere it is of order $1/R$, with a sign set by the orientation and the mode conventions; with those of \cref{sec:curv-corr-pol-phase}, the domain inside the sphere and $p$ pointing into it, $\sigma_{l.o.}=-1/R$. Replacing the fourth-row, first-column entry of \cref{eq:bdy-mat-flat-original} by $\sigma_{l.o.}$ gives a matrix $\overline{\mathcal B}_X$. After the row replacement $\mathcal H_{nn}+\mathcal H_{e_1e_1} \to \mathcal{H}_\mathrm{combined}$ it becomes
\begin{align}
\mathcal M_X
&=\begin{pmatrix}
A&B&C&D&E&F\\
0&T&0&i\eta&0&0\\
0&0&-i\eta/2&s/2&0&0\\
\sigma_{l.o.}&0&0&\frac{i\nu^2(T - \eta^2)}{T\eta}&0&0\\
0&0&0&0&-\nu&i\eta/2\\
0&0&0&0&0&s/2
\end{pmatrix}\bbreakline + \mathcal{O}\left(\tfrac{1}{R}\right),
\label{eq:bdy-mat-grl}
\end{align}
where $\mathcal O(1/R)$ stands for corrections to the entries that are nonzero for a flat boundary. The entry $\sigma_{l.o.}$ is itself of order $1/R$; we keep it because it sits where the flat matrix vanishes.
These corrections include the polarization and phase terms of \cref{sec:curv-corr-pol-phase}. Away from degeneracies they are subleading, but they cannot be dropped when deciding whether a degenerate boundary symbol gives a stable problem. They do not change the structure of the matrix, since they only enter entries that are already nonzero in $\mathcal B_X^\mathrm{flat}$, apart from $\sigma_{l.o.}$; the explicit corrections to the conformal-class rows are given in \cref{app:loss-conf-vol}.

For the principal part, $\sigma_{l.o.} = 0$ and all lower order corrections are dropped. $\mathcal{M}_X$ is then upper triangular and agrees with $\mathcal{B}_X^\mathrm{flat}$ up to the row replacement, which involves no rescaling, so the determinant is again \cref{eq:det-flat}. The uniform Kreiss--Lopatinski criterion fails. Lower order terms cannot restore it (\cref{sec:ibvp-lo}); the question is rather whether they spoil the weaker estimate with loss of derivatives. On a flat boundary there are no lower order terms, and derivatives are lost at the glancing points $s \to \pm i \eta$ and where $A \to 0$. If $A$ vanishes only at glancing points or at surface waves, the IBVP on a flat boundary is thus well-posed in the generalized sense. How many derivatives are lost is not decided by $A$ alone. Through $\tilde\lambda_p=(X-B\lambda_+-C\tilde\lambda_n-D\tilde\lambda_{e_1})/A$, the entries $B$, $C$ and $D$ can stack the factors of $\nu$ in a single direction, which is what happens for conformal--mean-curvature data.

The gauge speed enters this analysis in one further way. At the glancing points of the physical modes, $s=\pm i\eta$, the conformal-class rows of the boundary matrix degenerate along a direction that involves the gauge modes $\tilde\lambda_n$ and $\tilde\lambda_{e_1}$ together with $\lambda_+$. The normal root of these gauge modes there satisfies $\nu_{\tilde\alpha}^2=\eta^2\bigl(1-1/\tilde\alpha^2\bigr)$. For $\tilde\alpha>1$ they decay away from the boundary, for $\tilde\alpha=1$ they are themselves at glancing incidence, and in both cases the zero is of glancing type. For $\tilde\alpha<1$ they propagate into the bulk, and the zero is of the oscillatory type discussed in \cref{sec:loss-deriv}, which we do not analyze. The results for these data are therefore stated for $\tilde\alpha\geq1$.

With $\sigma_{l.o.} \neq 0$, and $E = F = 0$, the determinant becomes
\begin{align}
    \det \mathcal{M}_X
&=-\frac{\nu s}{2}\Big[
\frac{A}{2}\nu^2 (T - \eta^2)+\frac{\sigma_{l.o.}}2
\big(\eta^2B\bbreakline\quad+sTC+i\eta TD\big)
\Big] + A\,\mathcal{O}\Big(\frac{1}{R}\Big)+\mathcal{O}\Big(\frac{1}{R^2}\Big),
\label{eq:grl-detM-lo}
\end{align}
where $A$ includes its own $\mathcal O(1/R)$ part. If the principal part of $A$ vanishes, as for Dirichlet data, we have $A\mathcal{O}(\frac{1}{R}) = \mathcal{O}(\frac{1}{R^2})$ and $\sigma_{l.o.}$-term is the only contribution of order $\mathcal{O}(\frac{1}{R})$. If the principal part of $A$ does not vanish, then $A\mathcal{O}(\frac{1}{R})$ contributes terms of order $\mathcal{O}(\frac{1}{R})$, i.e. they
are as large as the $\sigma_{l.o.}$-term. Near glancing these terms are singular, of relative size $\eta^2/(R\nu^3)$; cf.\ \cref{app:loss-conf-vol}.
\Cref{eq:grl-detM-lo} shows how the curvature of the boundary feeds into the problem, but it is a model, not a substitute for the full boundary operator. Near glancing the curvature expansion is no longer uniform and has to be treated separately, as in \cref{app:loss-data}. The conditions under which well-posedness survives the lower order terms are those of \cref{sec:ibvp-lo}.


\subsection{Implications for Boundary Data}\label{sec:bdy-data-conclusion}

The characteristic decomposition identifies two necessary conditions on
the boundary data and the remaining question of continuous dependence:
\begin{enumerate}[label=(\roman*),itemsep=0pt,topsep=3pt]
\item\label{num:ex}
For existence, the prescribed data must be compatible with the
constraint-satisfying characteristic fields. If some combination of the
data is unaffected by every incoming field, its value is fixed by the
solution itself, and data that disagree with it admit no solution.
Dirichlet data on a flat boundary are of this kind (cf. \cref{sec:diri}): at normal incidence
and principal order the corner metric must be traceless,
$\mathrm{tr}(H_\cornersurf)=0$, and the induced metric then supplies
only five independent conditions on the incoming amplitudes.
\item\label{num:uni}
For uniqueness, the data must fix every incoming field, including the
gauge mode that displaces the boundary along its normal; fixing it can
be interpreted as determining the location of the boundary. This information may be
supplied by an additional boundary datum or, when the geometry permits,
by lower-order terms. Because the boundary matrix is square, the two
requirements fail together: a combination of data that no incoming field
affects comes with an incoming field that no datum fixes, and
lower-order terms that lift this degeneracy restore both.
\item\label{num:cont}
Continuous dependence requires estimates for the full boundary problem,
including modes with tangential dependence.
For the conformal-class boundary data considered here, the uniform
Kreiss--Lopatinski criterion fails.
One must therefore determine whether estimates with loss of derivatives
hold and whether they persist when lower-order terms are included,
following \cref{sec:ibvp-lo}.
\end{enumerate}

We apply these conditions to the different choices of boundary data in
\cref{sec:tensions}. The calculations are given in \cref{app:loss-data},
and the results are summarized in \cref{tab:summary}.
On curved boundaries, the lower-order terms must be retained when they
provide information absent from the principal boundary symbol or affect
its degeneracies.

A boundary that is null with respect to $\tilde g$ has a different
characteristic mode count and requires a separate analysis.
Here we restrict attention to boundaries timelike with respect to all
three metrics, allowing comparison with formulations in harmonic gauge,
where $\tilde g=\hat g=g$.

\section{Flat spacetime perturbations \& comparison with recent results}\label{sec:tensions}

A number of recent works have investigated perturbations of Minkowski spacetime subject to a variety of geometric boundary conditions and boundary geometries~\cite{AndersonAn2025a,AndersonAn2025b,AndersonAn2025c,AnninosGalanteMuhlmann2022,AnninosGalanteManeerat2023,LiuSantosWiseman2024,LiuReallSantosWiseman2025,AnninosAriasGalanteManeerat2025}. These studies consider both planar and spherical timelike boundaries. In this section, we revisit these results from the perspective of the requirements~\ref{num:ex}--\ref{num:cont} introduced in \cref{sec:bdy-data-conclusion}. The boundary data considered in the literature can be broadly classified into the following three categories:
\begin{enumerate}[label=(\Alph*),itemsep=0pt,topsep=3pt]
\item\label{num:diri} Dirichlet boundary data, consisting of the six components of the induced metric perturbation $H_\mathcal{C}$ on the boundary.
\item\label{num:conf-vol} Conformal--volume boundary data, consisting of the conformal class $[H_\mathcal{C}]$ of the induced boundary metric perturbation together with a sixth degree of freedom given by the volume factor $\mu_g=dv_g(dv_{g_\mathcal{C}})^{-2/3}$ (for a four-dimensional spacetime). The conformal class $[H_\mathcal{C}]$ of the perturbation is chosen to agree with the conformal class of the background metric, $[g_\mathcal{C}]$.
\item\label{num:conf-mean} Conformal--mean-curvature boundary data, consisting of the conformal class $[H_\mathcal{C}]$ (five degrees of freedom) together with the variation of the mean curvature of the timelike boundary hypersurface, $\delta\kappa$. As in \ref{num:conf-vol}, $[H_\mathcal{C}]$ is chosen to agree with $[g_\mathcal{C}]$. 
\end{enumerate}

At the linear level, prescribing the conformal class of the background means that $H_\mathcal{C}=\Omega\,g_\mathcal{C}$ for some function $\Omega$ on the boundary. We place no restriction on $\Omega$. In particular $\Omega=0$, the ``mirror boundary'' $H_\mathcal{C}=0$, is included; it has been studied both as a subclass of Dirichlet boundary data (e.g., Appendix~B of \cite{AnninosGalanteMuhlmann2022}) and of conformal--mean-curvature boundary data (e.g., Eq.~(4.24) of \cite{AnninosGalanteManeerat2023}).

For Dirichlet boundary data \ref{num:diri}, we compare primarily with Refs.~\cite{AndersonAn2025b,AnninosGalanteManeerat2023,AnninosGalanteMuhlmann2022}. For boundary conditions based on the conformal class and volume factor of the boundary metric \ref{num:conf-vol}, we consider Ref.~\cite{AndersonAn2025c}. Furthermore, conformal--mean-curvature boundary data \ref{num:conf-mean} have been studied extensively in Refs.~\cite{AndersonAn2025a,AnninosGalanteManeerat2023,LiuSantosWiseman2024,LiuReallSantosWiseman2025}. 

Most of these analyses are formulated in harmonic gauge. Since harmonic gauge is an instance of the \ourgauge, the results of \cref{sec:bdy-data-conclusion} apply directly. We therefore quote our results for $\tilde\alpha=1$. They hold unchanged for any gauge speed $\tilde\alpha\geq1$, for which the gauge modes involved in the degeneracies of the boundary matrix decay away from the boundary; slower gauge speeds require a separate analysis. We analyze the different choices of boundary data in \cref{sec:diri,sec:conf-mean,sec:conf-vol}.

Our primary goal is to assess whether the various boundary conditions satisfy the existence and uniqueness requirements \ref{num:ex} and \ref{num:uni}. Following \cref{sec:loss-bdy-mat}, we then assess well-posedness, with a possible loss of derivatives, from the boundary matrix. The explicit calculations to determine the number of derivatives lost are carried out in \cref{app:loss-data}. A summary of our findings in this section is given in \cref{tab:summary}.

\subsection{Dirichlet Boundary Data}\label{sec:diri}

On a flat boundary, generic Dirichlet data are incompatible with the constraints. For normal-incidence modes the induced metric on the corner surface must be traceless, and data that violate this admit no solution, so requirement \ref{num:ex} fails. Data that respect the trace condition satisfy requirement \ref{num:ex} but leave the location of the boundary undetermined, so requirement \ref{num:uni} fails and the solution is not unique (see \cref{sec:bdy-data-conclusion}). In the language of \cref{sec:loss-bdy-mat}, $X$ can be chosen to be, e.g., the trace of the corner metric, which yields the following components for the first row of $\mathcal{M}_X$:
\begin{align}
    X &= \mathcal{H}_{e_1e_1} + \mathcal{H}_{e_2e_2}\\
    (A, B, C, D, E, F) &= \begin{pmatrix}
        0, &(\nu^2 - s^2), & 0, & i \eta, & 0, & 0
    \end{pmatrix}
\end{align}
Since $A$ vanishes, $\det(\mathcal{M}_X)=0$ at every frequency on a flat boundary, which confirms the ill-posedness. On a curved boundary, terms of lower order change this picture, as we discuss below.

A particularly important example is provided by the ``mirror'' boundary condition, $H_{\mathcal C}=0$ (i.e. $H_\mathcal{C}^- =  - H_\mathcal{C}^+$), on a flat timelike boundary. The corresponding IBVP on a Minkowski background is known to be ill-posed~\cite{AnninosGalanteManeerat2023,AnninosGalanteMuhlmann2022}. As discussed in Appendix B of Ref.~\cite{AnninosGalanteMuhlmann2022}, the origin of this pathology can be traced to the fully orthogonal metric component, $H_{xx}$, which is not fixed by the Dirichlet data. In other words, the mirror boundary condition fails to satisfy requirement \ref{num:uni}, leaving one degree of freedom undetermined. This residual freedom is pure gauge. In the present gauge, a diffeomorphism that displaces the boundary along its normal is carried into the bulk by the gauge condition and appears as the gauge mode $\tilde\lambda_p$; Dirichlet data on a flat boundary leave it free at every frequency. It is precisely the ``physical diffeomorphism mode'' $\alpha^{(\perp)}$ identified in Ref.~\cite{AnninosGalanteManeerat2023}. The ill-posedness found here and in Refs.~\cite{AnninosGalanteManeerat2023,AnninosGalanteMuhlmann2022} therefore admits a common interpretation: the boundary conditions fail to eliminate a residual gauge mode, resulting in a non-unique solution.

On a spherical boundary the situation changes. The extrinsic curvature couples the displacement of the boundary along its normal to the induced metric, since a radial displacement of a sphere changes the area of its cross sections. On a flat boundary, one combination of the Dirichlet conditions involves none of the incoming modes. It leaves this displacement free and, at the same time, restricts the data. On the sphere the same combination involves the displacement and fixes it, so that the boundary conditions determine all incoming characteristic fields. This combination is the linearized contracted Gauss equation of the boundary (\cref{sec:contr-gauss}), which is therefore satisfied as a consequence rather than imposed. As a result, the boundary matrix is invertible, and requirements \ref{num:ex} and \ref{num:uni} are restored together. Any Dirichlet data, not only those with a traceless corner metric, determine a unique solution. This is not specific to the sphere. Because the boundary matrix is square, a lower-order term that fixes the undetermined gauge mode necessarily lifts the restriction on the data as well. The analysis of \cref{app:loss-diri-sph} gives boundary stability with a loss of two derivatives, for gauge speeds $\tilde\alpha>1/\sqrt2$ and outside the glancing layers, in agreement with Ref.~\cite{AnninosGalanteManeerat2023}.

Ref.~\cite{AndersonAn2025b} shows that the IBVP with generic Dirichlet data is well-posed under a convexity assumption on the boundary, which is consistent with this picture. On a curved boundary the location of the boundary obeys an equation whose principal part is $\Pi^{ab}D_aD_b$, with $\Pi_{ab}=K_{ab}-\kappa h_{ab}$; on the sphere its symbol is proportional to $2s^2+\eta^2$ (\cref{app:ampl-deriv-drop}). It is natural to expect that a condition on the extrinsic geometry, such as the convexity assumption of Ref.~\cite{AndersonAn2025b}, is what ensures in general that this equation determines the location, although this should be checked for non-spherical boundaries. Ref.~\cite{AndersonAn2025b} states a loss of derivatives of $\gamma=4$ in the notation of Ref.~\cite{Nirenberg2001Topics}. That count is obtained in a different framework from the loss of boundary regularity in \cref{sec:loss-deriv}. We read it as an upper bound on the number of derivatives lost, which is consistent with our count of two derivatives.

\subsection{Conformal-Volume Boundary Data}\label{sec:conf-vol}

Conformal-volume boundary data consist of the conformal class of the boundary metric and a volume factor $\mu_g$. Since we study perturbations of the metric, we consider the perturbation of the volume factor,
\begin{align}
    \mu_g &= \frac{\det^{1/2}(-g)}{\det^{1/3}(-g_\mathcal{C})}, \\
    \delta \mu_g &= \mu_g \left(\frac{\mathrm{tr}(g_0^{-1} H)}{2} - \frac{\mathrm{tr}((g_{0,\mathcal{C}})^{-1} H_\mathcal{C})}{3}\right)\label{eq:var-mug}
\end{align}
where $g = g_0 + H$, and using $\frac{\delta \mathrm{det}(g)}{\mathrm{det}(g)} = \mathrm{tr}(g_0^{-1} H)$. The only component of $\mathrm{tr}(g_0^{-1}H)$ not contained in the boundary metric is $H_{pp}$, which is sensitive to the displacement of the boundary along its normal. Prescribing $\delta\mu_g$ therefore fixes the location of the boundary, as requirement \ref{num:uni} demands. For Dirichlet data on a flat boundary, existence fails because one combination of the data cannot be affected by any incoming field; that combination involves the conformal factor of the boundary metric, which conformal-volume data leave unprescribed. Instead, every prescribed combination of the data acts on the incoming fields, and requirement \ref{num:ex} holds for any choice of data.

Following the notation of \cref{sec:loss-bdy-mat}, we can write:
\begin{align}
        X = \tfrac{\delta\mu_g}{\mu_g} &= \tfrac{\mathcal{H}_{pp}}{2} + \tfrac{-\mathcal{H}_{nn} + \mathcal{H}_{e_1e_1} + \mathcal{H}_{e_2e_2}}{6}\\
    (A, B, C, D, E, F) &= \begin{pmatrix}
        \frac{\nu_{\tilde\alpha}}{2}, &-\frac{\eta^2}{3}, & \frac{s}{6}, & \frac{i\eta}{6}, & 0, & 0
    \end{pmatrix}
\end{align}
With these components, the boundary matrix $\mathcal{M}_X$ gives a problem that is well-posed in the generalized sense on a flat boundary, with a loss of one derivative (cf. \cref{app:loss-conf-vol} for the full calculation).

Ref.~\cite{AndersonAn2025c} shows that conformal-volume boundary data yield a well-posed problem, and that the volume factor is crucial for the uniqueness of the solution. This agrees with our finding that the volume factor is what satisfies requirement \ref{num:uni}. Ref.~\cite{AndersonAn2025c} states a loss of derivatives of $\gamma = 3$ in the notation of Ref.~\cite{Nirenberg2001Topics}. As for Dirichlet data, that count is formulated in a different framework and is not strictly the same quantity as the loss of boundary regularity in \cref{sec:loss-deriv}, but it is consistent with our loss of one derivative. On a spherical boundary, the curvature corrections leave the weak Kreiss--Lopatinski criterion satisfied to order $1/R$ (\cref{app:loss-conf-vol}). Near glancing, however, the corrections are singular, of relative size $\eta^2/(R\nu^3)$, and the roots they produce lie in the layers $|\nu|^3\lesssim\eta^2/R$ where the expansion fails, as for conformal--mean-curvature data. The loss of one derivative on the flat boundary does not decide what happens there. The scalar wave equation with Dirichlet data on a circle loses no derivatives, yet its expansion gives the same equation, $\nu^3=-\eta^2/(2R)$, as the physical glancing modes here (\cref{app_circular_boundary}), and the exact solution has no growing modes. Whether conformal-volume data remain well-posed inside the layers requires the same uniform asymptotics as conformal--mean-curvature data.

\subsection{Conformal--Mean-Curvature Boundary Data}\label{sec:conf-mean}

For conformal--mean-curvature data, requirement \ref{num:ex} holds for the same reason as for conformal-volume data: the conformal factor of the boundary metric is left unprescribed, and every given combination of boundary data acts on the incoming fields. The variation of the mean curvature, $\delta\kappa$, is sensitive to the displacement of the boundary along its normal and fixes it, as requirement \ref{num:uni} demands. Whether the problem is well-posed is then decided by the Kreiss--Lopatinski analysis. Following \cref{sec:loss-bdy-mat}, we can write at the leading order:

\begin{align}
    X = \delta\kappa = \frac{\nu}{2}(\mathcal{H}_{e_1e_1} +& \mathcal{H}_{e_2e_2})-\frac{\nu}{2} \mathcal{H}_{nn} + s \mathcal{H}_{np} - i \eta \mathcal{H}_{pe_1}\label{eq:x-cmc}\\
    (A, B, C, D, E, F) &= \begin{pmatrix}
        \frac{\nu^2}{2}, &-\frac{\eta^2\nu}{2}, &0, &0, &0, &0
    \end{pmatrix}\label{eq:abc-cmc} 
\end{align}
On a flat boundary the problem is well-posed in the generalized sense, with a loss of $\frac{3}{2}$ derivatives (\cref{app:loss-cmc-flat}). The loss arises at glancing incidence, where gravitational waves propagate tangentially to the boundary, and it is concentrated in a single combination of incoming modes, so that $L=3/2$. On a curved boundary, terms of lower order must be retained, since near glancing they can displace the zeros of the boundary determinant (\cref{sec:ibvp-lo}). They cannot restore the uniform Kreiss--Lopatinski criterion, since their relative weight decreases with frequency; the question is rather whether they preserve the estimate with loss of derivatives. In this respect the situation differs from the Dirichlet case. There, the extrinsic curvature of the boundary provides the only coupling, $\sigma_{l.o.}$ in \cref{eq:bdy-mat-grl}, to the gauge mode that displaces the boundary along its normal, and this coupling alone fixes the location of the boundary. For conformal--mean-curvature data the mean curvature already determines this mode at principal order ($A\neq0$), and $\sigma_{l.o.}$ is one among several curvature corrections of the same order, including those to the conformal class and to $A$ itself (cf.\ the discussion following \cref{eq:grl-detM-lo}). Near glancing incidence of the physical modes, its singular contribution cancels exactly against that of the conformal class (\cref{app:loss-cmc-sph}). To order $1/R$, the weak Kreiss--Lopatinski criterion therefore holds outside the glancing layers, and the loss of $3/2$ derivatives found on the flat boundary persists. The behavior inside these layers is discussed at the end of this section.

Ref.~\cite{AndersonAn2025a} considered harmonic gauge, which is a special case of the \ourgauge, but argued that the corner angle between the initial hypersurface and the boundary has to be prescribed as additional data. They proposed specifying it through the metric component $g_{pn}$, where $n$ and $p$ denote the normals to the initial and boundary hypersurfaces, respectively. The condition on the mean curvature indeed involves this component. Writing $g_{pi}=(g_\mathcal{C})_{ij}b^j$ and $\mathfrak{g}=\sqrt{g_{pp}-b^i(g_\mathcal{C})_{ij}b^j}$ for $i,j\in\{n,e_1,e_2\}$,
\begin{equation}
    -2\kappa=\frac{1}{\mathfrak{g}}\Bigl[(g_\mathcal{C})^{ab}\bigl(\partial_p-b^c\partial_c\bigr)(g_\mathcal{C})_{ab}-2\,\partial_c b^c\Bigr],
\end{equation}
so that $\kappa$ contains $\partial_c b^c\supset(g_\mathcal{C})^{nn}\partial_n g_{pn}$, and prescribing it determines $g_{pn}$ along $\mathcal{C}$ only once its value at the corner is known. In the \ourgauge, however, this value is part of the initial data: \cref{eq:evol_2} evolves all ten components of the metric, and their initial data comprise $g_{ab}$ and $\partial_t g_{ab}$ on the initial hypersurface, $g_{pn}$ at the corner included. In the boundary problem, posed with vanishing initial data (cf.~\cref{sec:grl-ibvp}), the corner value vanishes. The corner angle is thus fixed by the initial data, in the linearized and in the nonlinear problem alike, and needs to be supplied separately only when the initial data are taken to be the induced metric and extrinsic curvature of the initial hypersurface, as in Ref.~\cite{AndersonAn2025a}. At linear order, a pure-gauge perturbation has $H_{pn}=\partial_n\xi_p+\partial_p\xi_n$: a displacement $\xi^p$ of the boundary with $\partial_t\xi^p\neq0$ at the corner changes the angle without affecting the induced metric and extrinsic curvature of the initial hypersurface. Prescribing the corner angle is thus tied to prescribing the initial velocity of the boundary along its normal.

For the flat-background configuration, the boundary data are $([H_\mathcal{C}],\delta\kappa)=([g_{\mathbb{R}^{1,2}}],0)$. In agreement with Ref.~\cite{AnninosGalanteManeerat2023}, we find that the corresponding IBVP satisfies requirements \ref{num:ex} and \ref{num:uni}. The uniform Kreiss--Lopatinski criterion is violated, but we recover well-posedness in the generalized sense with a loss of $\frac{3}{2}$ derivatives (\cref{app:loss-cmc-flat}).
The characteristic analysis of \cref{sec:grl-pert} uses plane waves with a real wave vector, classified as incoming or outgoing by their component normal to the boundary. A mode localized at the boundary is not of this form, which is why the boundary-localized ``physical diffeomorphism'' discussed in Ref.~\cite{AnninosGalanteManeerat2023} does not appear there. It appears instead in the boundary analysis of \cref{sec:loss-bdy-mat}, where the dependence on the normal coordinate is allowed to decay. There it is the gauge mode $\tilde\lambda_p$, which carries the displacement of the boundary along its normal into the bulk and decays away from the boundary at a rate set by the gauge speed. For conformal--mean-curvature data this $\tilde\lambda_p$ is fixed by the boundary data, since the mean curvature responds to such a displacement ($A\neq0$); for Dirichlet data on a flat boundary it is left free (\cref{sec:diri}).

Lastly, consider a spherical background geometry with boundary data
$([H_\mathcal{C}],\delta\kappa)=([g_{\mathbb{R}\times\mathbb{S}^2}],0)$ and the boundary given by $r = R$. Although the background extrinsic curvature $\kappa$ is non-vanishing, the boundary condition $\delta\kappa=0$ specifies that the perturbation leaves its value unchanged. Requirements \ref{num:ex} and \ref{num:uni} are satisfied for the same reasons as in the flat case, and the uniform Kreiss--Lopatinski criterion is again violated. Away from glancing incidence the curvature only corrects the flat result. The delicate region is a thin layer around glancing incidence, $|\nu|^3\lesssim\eta^2/R$. There, high-multipole gravitational waves travel along the boundary confined to a thin shell next to it, and the curvature enters at leading order rather than as a small correction, so the expansion in $1/R$ fails. The local expansion gives the scale of the frequency shift,
$|\delta s|\sim |\eta|^{1/3}R^{-2/3}$, but does not determine
the sign of its real part. For the spherical cavity,
Liu et al.~\cite{LiuReallSantosWiseman2025} find modes whose
growth rate increases as $\ell^{1/3}$. At any fixed positive
time their amplification exceeds any power of $\ell$, ruling
out an estimate with a finite loss of derivatives.
An and Anderson~\cite{AndersonAn2025a} include the corner angle
among their data. Their revised result gives a dense range for the
linearized data map and a uniqueness theorem for smooth solutions.
Continuous dependence is a separate question.

\section{Final Remarks}\label{sec:final-words}

In this work we have revisited the Einstein initial-boundary value problem
from a different perspective. Rather than beginning with a prescribed set of
boundary conditions, we started from the characteristic structure of a
strongly hyperbolic formulation of Einstein's equations and asked which
geometric boundary data are compatible with the incoming characteristic
fields.

The resulting decomposition into physical, gauge, and constraint sectors
provides a simple geometric interpretation of admissible boundary data.
On a flat boundary, and up to diffeomorphisms of the corner, only the physical characteristic modes perturb the intrinsic geometry of
the corner where a spacelike hypersurface meets the timelike boundary, so that
the corner metric carries only the two physical gravitational
degrees of freedom. This leads naturally to the existence and uniqueness
requirements formulated in \cref{sec:bdy-data-conclusion}. On a curved boundary, a displacement of the boundary along its normal also changes the corner metric, through the extrinsic curvature; this is what allows Dirichlet data to fix the location of the boundary on a sphere. These
requirements provide a common framework within which different classes of
boundary data can be analyzed before addressing continuous dependence
through the Kreiss--Lopatinski criterion.

Applying this framework to Dirichlet,
conformal-volume, and conformal--mean-curvature boundary data clarifies several recent results presented in the literature. Rather than viewing
these analyses as contradictory, our characteristic decomposition explains
how their different conclusions arise from the way in which the physical,
gauge, and constraint sectors are fixed, and from the lower-order terms that have to be included for spherical boundary geometries.

A central outcome of this work is that, for the class of local gravitational boundary problems considered here, data including the conformal class of the boundary metric do not give a strongly well-posed problem. The conformal class does not control gravitational waves at glancing incidence uniformly, whatever sixth datum is added, and terms of lower order cannot restore the uniform estimate. At best the estimates hold with a loss of derivatives, and the extrinsic curvature of the boundary must then be taken into account. For Dirichlet data on a sphere, the extrinsic curvature fixes the
normal displacement that remains free on a flat boundary. Outside
the glancing layers, the boundary estimate loses two derivatives
for $\tilde\alpha>1/\sqrt{2}$. For conformal--mean-curvature data the location is already fixed by the mean curvature, and to order $1/R$ the curvature corrections leave the flat result intact away from glancing. What remains open is a thin layer around glancing incidence, where the curvature enters at leading order and can destabilize high-multipole waves travelling along the boundary; Ref.~\cite{LiuReallSantosWiseman2025} shows that this happens on a spherical boundary. Our local analysis gives the same picture for conformal-volume data and does not tell the two apart inside the layer. Ref.~\cite{AndersonAn2025b} proposed a convexity condition under which Dirichlet data yield a well-posed problem. It would be interesting to investigate whether a geometric condition of this kind also controls the conformal--mean-curvature problem.

More broadly, our results show that (consistent) local boundary data in General Relativity are understood most directly from the characteristic structure of Einstein's equations, rather than as independent geometric prescriptions. From this viewpoint, the characteristic decomposition provides a natural organizing principle for local gravitational boundaries and offers a unified framework for interpreting formulations of the Einstein initial-boundary value problem.
In particular, the steps outlined in \cref{sec:grav-formalism} and visualized in \cref{fig:flowchart} provide a procedure for assessing well-posedness of the IBVP when the conformal class is part of the boundary data. Ref.~\cite{FournodavlosSmulevici2021} recently proved  well-posedness for umbilic boundaries. These do not fit the type of boundary conditions studied in \cref{sec:loss-bdy-mat}, but could be investigated with the general framework. A first assessment of umbilic boundaries with our framework suggests a verdict of well-posedness with loss of derivatives. A detailed analysis including spherical boundaries is beyond the scope of this paper.

 The approach employed  here differs conceptually from previous ones to
the Einstein IBVP. Rather than studying a particular choice of geometric
boundary data within a fixed formulation, we exploit the freedom introduced
by the auxiliary gauge and constraint metrics to construct a strongly
hyperbolic system whose characteristic structure separates naturally into
physical, gauge, and constraint sectors. It is precisely this separation
that allows the incoming degrees of freedom to be identified geometrically
and makes it possible to formulate general requirements for admissible
boundary data before considering any particular boundary condition. In this
sense, the three-metric construction is not merely a technical device for
obtaining hyperbolicity, but a central ingredient that reveals the
underlying geometric structure of the boundary problem.

The gauge enters these results through a simple kinematical condition. A degeneracy of the boundary matrix at frequency $\omega$ and tangential wavenumber $\eta$ corresponds to a disturbance that travels along the boundary with phase speed $|\omega|/\eta$. The gauge modes it excites decay away from the boundary if this speed is smaller than the gauge speed $\tilde\alpha$, and propagate into the bulk otherwise. For the data considered here the relevant disturbances are gravitational waves at glancing incidence, which travel along the boundary at the speed of light, and, for Dirichlet data on a sphere, the displacement of the boundary, which travels at $1/\sqrt{2}$. For $\tilde\alpha\ge1$ no gauge mode propagates into the bulk, the degeneracies are of glancing or surface-wave type, and our conclusions hold as stated. For slower gauge speeds the gauge modes excited at the boundary propagate into the bulk, a situation in which a derivative can be lost at each reflection (Section III D) and which we have not analyzed. Since these modes are pure gauge, this would not by itself signal a loss of geometric uniqueness. It does show that the gauge should propagate at least as fast as the fastest disturbance along the boundary. Since the gauge speed is at our disposal, this is a simplification rather than a restriction: whatever $\tilde\alpha$ is chosen, the boundary problem remains tied to the gauge through the mode $\tilde\lambda_p$ that carries the location of the boundary, but for $\tilde\alpha\ge1$ its degeneracies stay of the glancing and surface-wave types treated here.

Several directions naturally follow from the present work. Although our
analysis has been carried out for linear perturbations, the geometric origin
of the characteristic decomposition suggests that similar ideas may extend
to the fully nonlinear Einstein equations. It would also be interesting to
investigate whether the same viewpoint can be developed for alternative
strongly hyperbolic formulations, for null or mixed boundaries, and for
interfaces separating different spacetime regions. 
We hope that the framework introduced here
will prove useful not only in clarifying existing formulations of the
Einstein initial-boundary value problem, but also in guiding the development
of new ones as well as simplifying their numerical implementations.

\section*{Acknowledgments}
We thank D. Anninos and D. Galante for conversations that started this project.
Also S. Faraji, D. Hilditch, S. Langenscheidt,  X. Liu, C. Maneerat, C. Palenzuela and T. Wiseman for discussions.
AS thanks the Universitat de les Illes Balears (Spain) and  King's College London (UK) for
hospitality where parts of this work were carried out. FA thanks Perimeter Institute for hospitality where
parts of this work were carried out.
The work of  LL is supported by the 
Natural Sciences and Engineering Research Council (NSERC) of Canada. LL is also
supported in part by the Simons Foundation through Award SFI-MPS-BH-00012593-12.
 LL also thanks financial support via the Carlo Fidani Rainer Weiss Chair at 
 Perimeter Institute and CIFAR. 
 This research was supported
in part by Perimeter Institute for Theoretical Physics.
Research at Perimeter Institute is supported in part by
the Government of Canada through the Department of
Innovation, Science and Economic Development and by
the Province of Ontario through the Ministry of Colleges
and Universities. FA acknowledges partial support from project PID2022-138963NB-I00, funded by the Spanish Ministry of Science, Innovation and Universities (MCIN/AEI/10.13039/501100011033). Claude and ChatGPT assistance was used for a thorough scanning of the literature, double-checking some calculations, and writing improvement. Every content in this paper was carried out and extensively reviewed by the authors.

\bibliography{references.bib}

\appendix
\crefalias{section}{appendix}
\crefalias{subsection}{appendix}

\section{Scalar Model with Different Boundary Data on Flat and Circular Boundaries}\label{app:scalar-ex} 

Strictly speaking, the Kreiss--Lopatinski analysis is local~\cite{Kreiss1970,GKO}: it replaces the boundary at each point by its tangent plane and keeps only the principal part of the equations and of the boundary conditions. When the uniform condition holds, this suffices, and the curvature of the boundary affects only the constants in the estimates. When it fails, terms of lower order---among them those due to the extrinsic curvature of the boundary---can decide whether the problem is well-posed and how many derivatives are lost, and an extension of the analysis is required.
To illustrate this approach, we describe the scalar wave equation in $2+1$ dimensions with three types of boundary data---Dirichlet, Neumann and the boundary d'Alembertian---on a flat and on a circular boundary. 
This model is simple enough to be solved in closed form, yet it displays the two mechanisms that govern the gravitational problem of \cref{sec:grav-formalism,sec:tensions}: the loss of derivatives associated with modes propagating tangentially to the boundary, and the way the extrinsic curvature of the boundary enters the boundary matrix when the analysis is carried out in Cartesian coordinates.

\subsection{Setting}
Consider
\begin{equation}
    \partial_t^2u=\partial_x^2u+\partial_y^2u
    \label{eq:A-wave}
\end{equation}
in Cartesian coordinates $(t,x,y)$, either in the half-plane $x<R$, bounded by the line $\cornersurf_{\mathrm{flat}} = \{x=R\}$, or in the disk $x^2+y^2<R^2$, bounded by the circle of radius $R$, $\cornersurf_{\mathrm{circ}} = \{x^2+y^2=R^2\}$. In both cases we write $\mathcal C = \cornersurf \times \{t\geq0\}$, and we work near the common boundary point $P=(R,0)$. At a boundary point, $\hat p$ is the unit normal pointing into the domain and $\hat q$ the unit tangent; at $P$, $\hat p=-\hat x$ and $\hat q=\hat y$. Along the boundary we use the arc length $\sigma$, measured from $P$: on the line $\sigma=y$, and on the circle $\sigma=R\arcsin(y/R)=y+O(y^3/R^2)$, so that to first order in $1/R$ the two coincide near $P$.

The three types of data are
\begin{align}
    u\big|_\mathcal C&=g,& \hat p\cdot\nabla u\big|_\mathcal C&=h,& \bigl(\partial_t^2-\partial_\sigma^2\bigr)u\big|_\mathcal C&=f, 
    \label{eq:A-bc}
\end{align}
which we refer to as Dirichlet, Neumann and boundary d'Alembertian data. They involve zero, one and two derivatives of $u$, and we call this number $\ordercond=0,1,2$ the order of the condition. 

As in \cref{sec:grl-form} we Laplace transform in time and Fourier transform along the boundary, and consider a single mode $e^{st+i\eta\sigma}$ with $\gamma=\mathrm{Re}(s)>0$ and frequency $\varrho=(|s|^2+\eta^2)^{1/2}$. For each mode there is a single solution decaying into the domain, with decay rate
\begin{equation}
    \nu=-\sqrt{s^2+\eta^2},\qquad\mathrm{Re}(\nu)<0 .
    \label{eq:A-nu}
\end{equation}
If $\Lambda$ denotes the value of the mode on the boundary, each condition in \cref{eq:A-bc} takes the form 
\begin{align}
    \text{datum}=\mathcal{M}\,\Lambda, \label{eq:bdy-data-scalar-ex}
\end{align}
and the number $\mathcal{M}$---which we write $\mathcal{M}_D$, $\mathcal{M}_N$ or $\mathcal{M}_\Box$---is the boundary matrix of the corresponding problem, here of size one. \Cref{eq:bdy-data-scalar-ex} is the scalar analogue of \cref{eq:bdy-data-unifKL}, and the loss of derivatives can be read off as in \cref{sec:loss-deriv}.

\subsection{Flat boundary}

On the line $x=R$ the decaying solution is the plane wave
\begin{equation}
    u=\Lambda\,e^{\,st+\nu(R-x)+i\eta y},
    \label{eq:A-pw}
\end{equation}
which solves \cref{eq:A-wave} by virtue of \cref{eq:A-nu} and decays into $x<R$. Its value on the boundary is $\Lambda$, its derivative along $\hat p=-\hat x$ is $\nu \Lambda$, and the boundary d'Alembertian gives $(s^2+\eta^2)\Lambda=\nu^2\Lambda$. Hence
\begin{equation}
    \mathcal{M}_D=1,\qquad \mathcal{M}_N=\nu,\qquad \mathcal{M}_\Box=\nu^2 .
    \label{eq:A-flat}
\end{equation}
At generic frequencies $|\nu|\sim\varrho$, and none of the three conditions loses derivatives. The situation changes near the modes propagating tangentially to the boundary, $s=\pm i\eta$, at which $\nu$ vanishes. Writing $s=i\eta+\gamma$,
\begin{equation*}
    \nu^2=(s-i\eta)(s+i\eta)\simeq2i\eta\gamma,\qquad |\nu|\sim(\varrho\gamma)^{1/2},
\end{equation*}
so that $\nu$ is smaller than its generic size by the factor $(\gamma/\varrho)^{1/2}$. Dirichlet data therefore lose nothing, Neumann data lose half a derivative and boundary d'Alembertian data lose one (at the level of the boundary values, cf.\ \cref{sec:loss-deriv}). The origin of the loss is that a mode propagating tangentially to the boundary has $\nu=0$, so its normal derivative and its boundary d'Alembertian vanish identically; it does not contribute to Neumann or d'Alembertian data at all, and near such modes these data determine the solution only through the small quantities $\nu\propto\gamma^{1/2}$ and $\nu^2\propto\gamma$. In the terminology of \cref{sec:grl-ibvp}, Dirichlet data satisfy the uniform Kreiss--Lopatinski criterion and give a strongly well-posed problem~\cite{Kreiss1970,Sakamoto,GKO}, while Neumann and d'Alembertian data satisfy only the weak condition~\cite{Kreiss:2010uh}. Neumann data are nevertheless maximally dissipative: for homogeneous data the energy flux through the boundary, $\int_{\mathcal C}u_t\,\hat p\cdot\nabla u$, vanishes, and the energy is conserved. This is the example referred to in \cref{sec:grl-ibvp}: an energy estimate holds although the uniform criterion fails.

\subsection{Circular boundary} \label{app_circular_boundary}

The circle has extrinsic curvature $\mathfrak K_{\sigma\sigma}=-1/R$, and mean curvature $\kappa=-1/R$, with respect to $\hat p$. In polar coordinates the boundary is a coordinate line, but the wave equation acquires the lower-order term $r^{-1}\partial_r$ and an $r$-dependent coefficient in front of $\partial_\theta^2$, and the decaying solution is no longer a simple exponential. In Cartesian coordinates the equation keeps constant coefficients and the plane waves from \cref{eq:A-pw} remain exact solutions, at the price that the boundary is no longer a coordinate line. The curvature of the boundary then manifests itself near $P$ in two ways. First, the circle is the graph $x=\sqrt{R^2-y^2}\simeq R-y^2/(2R)$, so that the boundary point with coordinate $y$ lies at a distance $y^2/(2R)$ from the tangent line $x=R$, on the side of the domain. Second, the normal and the tangent vary along the boundary: at that point, in components $(x,y)$,
\begin{equation}
    \hat p\simeq\Bigl(-1,\ -\frac yR\Bigr),\qquad \hat q\simeq\Bigl(-\frac yR,\ 1\Bigr),
    \label{eq:A-frame}
\end{equation}
or, equivalently, $\partial_\sigma\hat q=\hat p/R$ and $\partial_\sigma\hat p=-\hat q/R$. Dirichlet data involve no direction and are affected only by the first effect; Neumann data are affected by both. For the boundary d'Alembertian, the second derivative along the circle is not a second derivative along a fixed direction, and with $\partial_\sigma=\hat q\cdot\nabla$ one finds
\begin{equation}
    \partial_\sigma^2u=\hat q^i\hat q^j\,\partial_i\partial_ju+\frac1R\,\hat p\cdot\nabla u ,
    \label{eq:A-dsigma}
\end{equation}
so that in Cartesian coordinates this condition contains a normal derivative with coefficient $-\kappa=1/R$.

We use the plane waves \cref{eq:A-pw} with unit amplitude. Evaluating them at the boundary point with coordinate $y$, the distance to the tangent line contributes the factor 
\begin{align}
    e^{\nu y^2/(2R)}\simeq1+\frac{\nu y^2}{2R},
\end{align}
while \cref{eq:A-frame} and $\nabla u=(-\nu,\,i\eta)\,u$ give 
\begin{align}
    \hat p\cdot\nabla u\simeq\Bigl(\nu-\frac{i\eta y}{R}\Bigr)u,
\end{align}
and, through \cref{eq:A-dsigma}, 
\begin{align}
    \partial_\sigma^2u\simeq\Bigl[-\eta^2+\frac{2i\eta\nu y}{R}+\frac{\nu}{R}\Bigr]u.
\end{align}
To first order in $1/R$, the three boundary values are therefore $e^{st+i\eta y}$ multiplied by
\begin{align}
    &1+\frac{\nu y^2}{2R},&
    &\nu-\frac{i\eta y}{R}+\frac{\nu^2y^2}{2R},&
    &\nu^2-\frac{\nu}{R}-\frac{2i\eta\nu y}{R}+\frac{\nu^3y^2}{2R},
    \label{eq:A-values}
\end{align}
respectively. Because of the factors of $y$, a single plane wave does not give a single mode along the circle. A single mode is obtained by superposing plane waves of neighbouring wave numbers, $u=\int d\eta\,\Lambda(\eta)\,u_\eta$. Writing $y\,e^{i\eta y}=-i\partial_\eta e^{i\eta y}$ and $y^2e^{i\eta y}=-\partial_\eta^2e^{i\eta y}$ and integrating by parts in $\eta$, a term $c(\eta)\,y$ in \cref{eq:A-values} contributes $i\partial_\eta(c\Lambda)$ to the mode $e^{i\eta y}$, and a term $c(\eta)\,y^2$ contributes $-\partial_\eta^2(c\Lambda)$. The part proportional to $\Lambda$ gives the entry of the boundary matrix; the remainder couples neighbouring wave numbers. Using $\partial_\eta\nu=\eta/\nu$ and $\partial_\eta^2\nu=s^2/\nu^3$ one obtains
\begin{align}
    \mathcal{M}_D&=1-\frac{s^2}{2R\nu^3},& \mathcal{M}_N&=\nu,& \mathcal{M}_\Box&=\nu^2-\frac{s^2}{2R\nu},
    \label{M_wave_eq_1}
\end{align}
where, for Neumann data, the variation of $\hat p$ contributes $+1/R$ and the distance to the tangent line $-1/R$. These entries refer to the amplitude of a plane wave rather than to the value of the solution on the boundary, and depend on how the plane waves are normalized. Dividing by $\mathcal{M}_D$, the value on the boundary per unit amplitude, removes this dependence and gives, to first order in $1/R$,
\begin{align}
    \mathcal{M}_D&=1,& \mathcal{M}_N&=\nu+\frac{s^2}{2R\nu^2},& \mathcal{M}_\Box&=\nu^2 .
    \label{eq:A-circle}
\end{align}
Eliminating $\Lambda$ between the value on the circle and the Neumann or d'Alembertian data, the terms involving $\partial_\eta\Lambda$ and $\partial_\eta^2\Lambda$ cancel identically, so that \cref{eq:A-circle} holds as a relation between the data themselves.\footnote{This is a property of the scalar model. In the gravitational problem the coupling terms of the column associated with the location of the boundary do not cancel: since the corresponding coefficient is of order $R$ times the data, they modify the coefficients of the gauge modes tangential to the boundary at leading order, although they leave the physical amplitudes and the location of the boundary itself unchanged.} The boundary d'Alembertian receives no correction because, once the solution is normalized by its value on the circle, the operator differentiates only along the boundary. These expressions agree with the exact solution~\cite{Watson,DLMF}
\begin{align}
    u&=e^{st}e^{im\theta}I_m(sr), &m &\in\mathbb Z, &\eta&=m/R,
\end{align}
for which 
\begin{align}
    \mathcal{M}_D&=1, & \mathcal{M}_N&=-\frac{s\,I_m'(sR)}{I_m(sR)}, & \mathcal{M}_\Box&=s^2+\frac{m^2}{R^2},
\end{align}
and whose large-$m$ expansion~\cite{Olver1954,DLMF} reproduces \cref{eq:A-circle}.

Away from the modes propagating tangentially to the boundary, the curvature modifies $\mathcal{M}_N$ by a relative amount of order $1/(R\varrho)$ and leaves $\mathcal{M}_D$ and $\mathcal{M}_\Box$ unchanged. Near those modes, however, the correction $s^2/(2R\nu^2)$ ceases to be small compared with $\nu$ once $|\nu|^3\lesssim\eta^2/R$, which defines a layer of width $\gamma\sim\eta^{1/3}R^{-2/3}$ around $s=\pm i\eta$. Within it the decay length $1/|\nu|$ becomes comparable with the distance between the circle and its tangent line over a wavelength; the local plane-wave description no longer applies, and the solution is a mode propagating tangentially to the circle and localized near it~\cite{Rayleigh1910,KellerRubinow1960,BabichBuldyrev}, described by Airy functions~\cite{Olver1954,DLMF}. The first-order expression for $\mathcal{M}_N$ cannot be used there; in particular, the zeros of $\nu+s^2/(2R\nu^2)$, which lie in this layer, do not correspond to solutions. The exact solution settles the question of growth: the zeros of $I_m(sR)$, of $I_m'(sR)$ and of $(s^2+m^2/R^2)I_m(sR)$ lie on the imaginary axis~\cite{Watson,DLMF}, so none of the three problems admits growing modes. Dirichlet data thus remain strongly well-posed on the circle~\cite{Kreiss1970,Sakamoto}, with $\mathcal{M}_D=1$ at all frequencies. The relation $\mathcal{M}_\Box=s^2+\eta^2$ is exact, so the loss of one derivative of boundary d'Alembertian data near $s=\pm i\eta$ persists unchanged. For Neumann data the loss of half a derivative persists outside the layer; within it the precise loss is determined by the Airy analysis rather than by the local count~\cite{LasieckaTriggiani1990,Tataru1998}.

\begin{table}[t]
\centering
\small
\setlength{\tabcolsep}{3pt}
\renewcommand{\arraystretch}{1.15}
\begin{tabular}{@{}lcccc@{}}
\toprule
& \multicolumn{2}{c}{$\mathcal{M}$}
& \multicolumn{2}{c}{Derivative loss} \\
\cmidrule(lr){2-3}\cmidrule(l){4-5}
Data & Flat & Circle & Flat & Circle \\
\midrule
Dirichlet
& $1$ & $1$ & None & None \\
Neumann
& $\nu$ & $\nu+\frac{s^2}{2R\nu^2}$
& $\tfrac12$ & $\tfrac12^{\dagger}$ \\[2pt]
\shortstack[l]{Boundary\\d'Alembertian}
& $\nu^2$ & $\nu^2$ & $1$ & $1$ \\
\bottomrule
\end{tabular}
\caption{Boundary matrices normalized to unit boundary
value, and derivative losses for the scalar model.
${}^{\dagger}$Outside the layer.}
\label{tab:scalar-boundary-loss}
\end{table}

In the scalar model every loss of derivatives originates in a zero of $\mathcal M$ at the modes propagating tangentially to the boundary, and that zero is already present for a flat boundary; the extrinsic curvature neither creates nor removes it, but modifies $\mathcal M$ at relative order $1/(R\varrho)$ and, near those modes, invalidates the local description. The gravitational problem with Dirichlet data differs precisely in this respect. There the boundary matrix on a flat boundary has a column that vanishes at every frequency---the one associated with the location of the boundary---and it is the extrinsic curvature, through the normal component that the tangent vectors acquire along the boundary, that gives this column non-vanishing entries.

\section{Explicit Curvature Corrections to the Boundary Matrix}
\label{sec:curv-corr-pol-phase}

\subsection{Modal Representation}

We consider the domain inside a sphere of radius $R$ and expand about the
boundary point $P=(R,0,0)$, with fixed Cartesian frame
$n^a=(\partial_t)^a$, $p^a=-(\partial_x)^a$ (pointing into the domain),
$q^a=(\partial_y)^a$, $e_1^a=(\partial_z)^a$. The solution is written as a
superposition of modes,
\begin{equation}\label{eq:modes}
\begin{split}
  H_{ab}(t,\vec{x})={}&\frac{1}{(2\pi i)(2\pi)^2}\int_{\operatorname{Re}s=\gamma}\!ds
  \int_{\mathbb{R}^2}\!d\eta_1\,d\eta_2\;e^{st+i\eta_1y+i\eta_2z}\\
  &\times\sum_j h^{(j)}_{ab}(s,\eta_1,\eta_2)\,\Lambda_j(s,\eta_1,\eta_2)\,e^{\nu_j(R-x)},
\end{split}
\end{equation}
with $\gamma>0$, $\eta^2=\eta_1^2+\eta_2^2$, and normal roots
\begin{align}
  \nu_j=\nu&=-\sqrt{s^2+\eta^2} &&(j=+,\times),\\
  \nu_j=\nu_{\tilde\alpha}&=-\sqrt{s^2/\tilde\alpha^2+\eta^2} &&(j=n,p,q,1),
\end{align}
on the branches $\operatorname{Re}(\nu_j)<0$. The polarizations
$h^{(j)}_{ab}(s,\eta_1,\eta_2)$ are constant in position; the
$\Lambda_j$ are the modal amplitudes. Dirichlet data
prescribe the induced-metric perturbation $H_{AB}=t_A{}^a t_B{}^b H_{ab}$,
ordered as
\begin{equation}
  H_C=(H_{nn},H_{nq},H_{n1},H_{qq},H_{q1},H_{11})^T.
\end{equation}

On a flat boundary this gives $\hat H_C=\mathcal{M}_0\Lambda$, with columns ordered
$(+,\times,n,p,q,1)$:
\begin{equation}\label{eq:M0}
  \mathcal{M}_0=\begin{pmatrix}
    0 & 0 & -s & 0 & 0 & 0\\
    0 & 0 & -\tfrac{i\eta_1}{2} & 0 & \tfrac{s}{2} & 0\\
    0 & 0 & -\tfrac{i\eta_2}{2} & 0 & 0 & \tfrac{s}{2}\\
    h^{(+)}_{qq} & h^{(\times)}_{qq} & 0 & 0 & i\eta_1 & 0\\
    h^{(+)}_{q1} & h^{(\times)}_{q1} & 0 & 0 & \tfrac{i\eta_2}{2} & \tfrac{i\eta_1}{2}\\
    h^{(+)}_{11} & h^{(\times)}_{11} & 0 & 0 & 0 & i\eta_2
  \end{pmatrix}.
\end{equation}
The physical polarizations (for $\eta^2>0$) are
\begin{equation}
  \begin{pmatrix}
    h^{(+)}_{qq} & h^{(\times)}_{qq}\\
    h^{(+)}_{q1} & h^{(\times)}_{q1}\\
    h^{(+)}_{11} & h^{(\times)}_{11}
  \end{pmatrix}
  =\frac{1}{\eta^2}
  \begin{pmatrix}
    \nu^2\eta_1^2-s^2\eta_2^2 & -2\nu\eta_1\eta_2\\
    (\nu^2+s^2)\eta_1\eta_2 & \nu(\eta_1^2-\eta_2^2)\\
    \nu^2\eta_2^2-s^2\eta_1^2 & 2\nu\eta_1\eta_2
  \end{pmatrix}.
\end{equation}
Crucially, the column of the gauge mode $p$, which  captures the displacement of the boundary along its normal, vanishes identically in \cref{eq:M0}.

\subsection{Boundary Data on the Sphere} 

Near $P$ the sphere is $x=R-(y^2+z^2)/2R+\dots$, and the tangent frame
rotates: $t_q{}^a=q^a+\tfrac{y}{R}p^a+\dots$,
$t_1{}^a=e_1^a+\tfrac{z}{R}p^a+\dots$. Restricting~\eqref{eq:modes} to the
boundary produces two $O(1/R)$ effects\textcolor{blue}{:} frame rotation through $h^{(j)}_C(y,z)$\textcolor{blue}{,} and phase through $e^{\nu_j(R-x)}$\textcolor{blue}{,}
\begin{align}
  h^{(j)}_C(y,z)&=(\mathcal{M}_0)_j+\tfrac{y}{R}(B_1)_j+\tfrac{z}{R}(B_2)_j+\dots,\\
  e^{\nu_j(R-x)}&=1+\tfrac{\nu_j}{2R}(y^2+z^2)+\dots,
\end{align}
where $B_A$ collects the components $h^{(j)}_{pq},h^{(j)}_{p1},h^{(j)}_{np}$
generated by the rotation. Converting the coordinate factors into frequency
derivatives, $y\to i\partial_{\eta_1}$, $z\to i\partial_{\eta_2}$,
$y^2+z^2\to-\Delta_\eta$, and integrating by parts (assuming the frequency
boundary terms vanish) gives, with $V=\operatorname{diag}(\nu,\nu,\nu_{\tilde\alpha},\nu_{\tilde\alpha},\nu_{\tilde\alpha},\nu_{\tilde\alpha})$,
\begin{align}\label{eq:full}
  \hat H_C&\simeq \mathcal{M}_{\mathrm{mult}}\Lambda
  +\frac1R\sum_{A=1}^2\bigl(iB_A-\partial_{\eta_A}(\mathcal{M}_0V)\bigr)\partial_{\eta_A}\Lambda
  \bbreakline-\frac{1}{2R}\mathcal{M}_0V\,\Delta_\eta\Lambda,
\end{align}
where the multiplicative part is
\begin{align}\label{eq:Mmult}
  \mathcal{M}_{\mathrm{mult}}&=\mathcal{M}_0+\delta \mathcal{M}_{\mathrm{pol}}+\delta \mathcal{M}_{\mathrm{phase}},\\
  \delta \mathcal{M}_{\mathrm{pol}}&=\frac{i}{R}\bigl(\partial_{\eta_1}B_1+\partial_{\eta_2}B_2\bigr),\\
  \delta \mathcal{M}_{\mathrm{phase}}&=-\frac{1}{2R}\Delta_\eta(\mathcal{M}_0V).\label{eq:def-Mphase}
\end{align}
The amplitude derivatives in~\eqref{eq:full} are retained as
$\mathcal{M}_{\mathrm{mult}}$ alone is not the full boundary operator.

The scalar model of \cref{app_circular_boundary} has the same structure. There the amplitude carries no polarization, so for Dirichlet data the rotation of the frame plays no role, $\delta\mathcal{M}_{\mathrm{pol}}=0$; and $\mathcal{M}_{\mathrm{mult}}=\mathcal{M}_0+\delta\mathcal{M}_{\mathrm{phase}}=1-s^2/(2R\nu^3)$, the first entry of \cref{M_wave_eq_1}. For Neumann data the rotation of $\hat p$ does contribute, $\delta\mathcal{M}_{\mathrm{pol}}=+1/R$, and cancels $\delta\mathcal{M}_{\mathrm{phase}}=-1/R$. \Cref{eq:A-circle} follows from \cref{M_wave_eq_1} after normalizing by the value of the solution on the circle.

\subsection{Order of the Phase Correction}\label{sec:phase-corr-diri}

The key structural fact concerns the normal gauge column. Since $(\mathcal{M}_0)_p=0$,
\begin{align}
  (\delta \mathcal{M}_{\mathrm{phase}})_p&=-\frac{1}{2R}\Delta_\eta\bigl(\nu_{\tilde\alpha}(\mathcal{M}_0)_p\bigr)=0,
  \\
  (\delta \mathcal{M}_{\mathrm{pol}})_p&=-\frac1R\,(0,0,0,1,0,1)^T,
\end{align}
so the $p$ column of $\mathcal{M}_{\mathrm{mult}}$ is purely the $O(1/R)$ frame
correction. The determinant is linear in each column, so every nonzero term
must draw this $O(1/R)$ factor from the $p$ column. Each remaining column is
$(\mathcal{M}_0)_j+O(1/R)$, and any phase contribution from it supplies a
\emph{second} factor of $1/R$. Hence
\begin{align}
  \det \mathcal{M}_{\mathrm{mult}}
  &=\det\bigl[(\mathcal{M}_0)_+,(\mathcal{M}_0)_\times,(\mathcal{M}_0)_n,(\delta \mathcal{M}_{\mathrm{pol}})_p,\bbreakline\qquad(\mathcal{M}_0)_q,(\mathcal{M}_0)_1\bigr]+O(R^{-2}),
\end{align}
and the phase correction drops out at first order.

Explicitly, reordering the columns as $(n,q,1,+,\times,p)$ (an even
permutation) makes the matrix block lower triangular. The gauge block
contributes $-\tfrac{s^3}{4}T_{\mathrm{mult}}^3$, with the scalar factor
$T_{\mathrm{mult}}=1-(2s^2/\tilde\alpha^2+\eta^2)/(2R\nu_{\tilde\alpha}^3)$
coming from the phase, and the physical block, after using
$(\eta_1^2-\eta_2^2)^2+4\eta_1^2\eta_2^2=\eta^4$, gives
\begin{align}
  \det \mathcal{M}_{\mathrm{mult}}&=\frac{s^3}{4R}\,T_{\mathrm{mult}}^3
  \Bigl(\nu+\frac{2s^2}{R\eta^2}\Bigr)
  \Bigl[2s^2+\eta^2\bbreakline+\frac1R\Bigl(\frac{4s^2\nu}{\eta^2}-\frac{(2s^2+\eta^2)^2}{2\nu^3}\Bigr)\Bigr].
\end{align}
The factors $T_{\mathrm{mult}}$ and $\nu+2s^2/(R\eta^2)$ vanish only within the layers $|\nu_{\tilde\alpha}|^3\lesssim\eta^2/R$ and $|\nu|^3\lesssim\eta^2/R$ around the gauge cone and the light cone, where the expansion does not apply (see the end of \cref{app:ampl-deriv-drop}).
Without the phase correction, the same reduction yields exactly
\begin{equation}
  \det\bigl(\mathcal{M}_0+\delta \mathcal{M}_{\mathrm{pol}}\bigr)=\frac{s^3\nu}{4R}\,(2s^2+\eta^2)+\frac{s^3\eta^2}{2R^2}.
\end{equation}
Therefore
\begin{align}
  \det \mathcal{M}_{\mathrm{mult}}&=\det\bigl(\mathcal{M}_0+\delta \mathcal{M}_{\mathrm{pol}}\bigr)+O(R^{-2})\\
  &=\frac{s^3\nu}{4R}\,(2s^2+\eta^2)+O(R^{-2}).\label{eq:detresult}
\end{align}
The phase correction modifies $\mathcal{M}_{\mathrm{mult}}$ at order $1/R$ but its
determinant only at order $1/R^2$.

\subsection{Amplitude-Derivative Terms}\label{app:ampl-deriv-drop}

The full operator~\eqref{eq:full} also contains the derivative terms
\begin{align}
  &\frac1R\sum_{A=1}^2 D_A\,\partial_{\eta_A}\Lambda-\frac{1}{2R}\mathcal{M}_0V\,\Delta_\eta\Lambda,\\
  & D_A=iB_A-\partial_{\eta_A}(\mathcal{M}_0V).
\end{align}
They couple neighbouring frequencies, so they have no ordinary determinant.
They nevertheless do not affect the result at order $1/R$.
At flat order $\mathcal{M}_0$ has rank five: its right null vector is $e_p$, and its
left null vector is the row
\begin{align}\
  w&=\bigl(\eta^2,\;2i\eta_1s,\;2i\eta_2s,\;-(s^2+\eta_2^2),\;2\eta_1\eta_2,\;-(s^2+\eta_1^2)\bigr),\label{eq:w-expl-diri}
\end{align}
satisfying   
  $w\mathcal{M}_0=0$;
which is, up to normalization, the Laplace--Fourier symbol of the linearized intrinsic scalar
curvature of the boundary. Hence the leading determinant of any $O(1/R)$
perturbation is fixed by its projection $w(\cdot)e_p$, and invertibility
at leading order is decided by the single equation obtained by applying $w$
to~\eqref{eq:full}. The derivative coefficients satisfy
\begin{equation}
  wD_A=0\quad(A=1,2),\qquad w\mathcal{M}_0V=0,
\end{equation}
so the derivative terms drop out of the projected equation. The multiplicative part on the other hand, as $w$ depends on $\eta_A$, does not annihilate $\delta\mathcal{M}_{\mathrm{phase}}=-\frac{1}{2R}\Delta_\eta(\mathcal{M}_0V)$, even though $w\mathcal{M}_0V=0$. Adding the two multiplicative corrections, their contributions to the $n$, $q$ and $1$ columns cancel, and
\begin{equation}
  w\bigl(\delta\mathcal{M}_{\mathrm{pol}}+\delta\mathcal{M}_{\mathrm{phase}}\bigr)=\frac1R\bigl(-\nu\eta^2,\;0,\;0,\;2s^2+\eta^2,\;0,\;0\bigr),\label{eq:gauss-constr-pol-phase}
\end{equation}
with columns ordered as in~\eqref{eq:M0}. The projected equation is therefore purely algebraic:
\begin{equation}
  w\hat H_C=\frac1R\bigl[(2s^2+\eta^2)\Lambda_p -\nu\eta^2\Lambda_+\bigr]+O(R^{-2}).\label{eq:gauss-constr-mult}
\end{equation}
\Cref{eq:gauss-constr-mult} is the linearized contracted Gauss equation of the boundary, cf.~\cref{sec:contr-gauss}, and it determines the displacement of the boundary, $\Lambda_p$. Its coefficient, $(2s^2+\eta^2)/R$, is proportional to the symbol on the sphere of $\Pi^{ab}D_aD_b$, with $\Pi^{ab}=K^{ab}-\kappa h^{ab}$. The amplitude $\Lambda_+$ also appears, but it is not a further unknown: the other five boundary equations can be used to express the leading order of $\Lambda_+$ through boundary data plus terms of order $\Lambda_p/R$. Substituting $\Lambda_+$ in \cref{eq:gauss-constr-mult}, the term $-\nu\eta^2\Lambda_+/R$ changes the coefficient of $\Lambda_p$ only at order $1/R^2$. At leading order the equation therefore determines $\Lambda_p$ wherever $2s^2+\eta^2\neq0$.

The coefficient of $\Lambda_p$, $w(\delta \mathcal{M}_{\mathrm{pol}})_p=(2s^2+\eta^2)/R$, is
exactly the factor in the leading determinant~\eqref{eq:detresult}. On the
complementary five-dimensional block, $\mathcal{M}_0$ is invertible, and the derivative
terms are $O(1/R)$ perturbations that cannot change invertibility at leading
order, with one exception. Since $\Lambda_p=O(R)$ relative to the data, the derivative terms acting on it are of order one. They satisfy $D_Ae_p=i\mathcal{M}_0e_{(A)}$, with $e_{(1)}=e_q$ and $e_{(2)}=e_1$, and are therefore absorbed by the shift $\Lambda_q\to\Lambda_q+\frac{i}{R}\partial_{\eta_1}\Lambda_p$, $\Lambda_1\to\Lambda_1+\frac{i}{R}\partial_{\eta_2}\Lambda_p$. Away from $P$ the fixed direction $p^a$ is not normal to the sphere, and a displacement along it has a component along the boundary, which is pure gauge. Neither the determinant nor $\Lambda_p$ is affected.
The same identity shows that the leading determinant does not depend on
how the amplitudes are normalized. A rescaling $\Lambda=G(\eta)\tilde\Lambda$
moves terms $D_A\partial_{\eta_A}G$ into the multiplicative part, but $w$
annihilates them. Beyond order $1/R$ the split into multiplicative and
derivative parts, and hence $\det \mathcal{M}_{\mathrm{mult}}$, is no longer invariant.
This assumes $\partial_\eta\Lambda$ and $\Delta_\eta\Lambda$ are $O(1)$, as
for the integration by parts.

These expansions hold at fixed frequency, for $\eta^2>0$, and require
$\sqrt{y^2+z^2}/R\ll1$ and $|\nu_j|(y^2+z^2)/R\ll1$. Since $\partial_\eta^2\nu_j\propto\nu_j^{-3}$, the corrections are small at high frequency except in layers around the light cone and the gauge cone, $|\nu|^3,|\nu_{\tilde\alpha}|^3\lesssim\eta^2/R$, of width $\gamma=\operatorname{Re}(s)\sim|\eta|^{1/3}R^{-2/3}$ about $s=\pm i|\eta|$ and $s=\pm i\tilde\alpha|\eta|$. Beyond order $1/R$, \cref{eq:detresult} concerns
only the multiplicative part of~\eqref{eq:full}, and near $2s^2+\eta^2=0$, where the leading
determinant vanishes, agreement through $O(1/R)$ does not determine the
behavior of the full boundary problem.

\subsection{Applicability to Other Boundary Data}

In the flat case the boundary matrices derived in \cref{sec:loss-bdy-mat,app:loss-data} contain no lower-order terms and are exact. Here we consider spherical boundaries; for other curved boundaries the same argument holds with $1/R$ replaced by the extrinsic curvature of $\mathcal{C}$.

For boundary data consisting of the conformal class and a sixth datum, the flat boundary matrix is invertible away from glancing incidence and has no left null vector (\cref{sec:contr-gauss}), so the argument of \cref{app:ampl-deriv-drop} neither applies nor is needed. Away from glancing incidence all $\mathcal O(1/R)$ terms, the amplitude-derivative terms included, are corrections of relative order $1/(\varrho R)$ to an invertible operator and do not affect the solvability of the boundary problem. Near glancing they all grow. The phase correction $\delta\mathcal{M}_{\mathrm{phase}}$ contains second derivatives of $\nu_j$ with respect to $\eta$ and scales as $\nu_j^{-3}$. The amplitude-derivative terms contain only first derivatives of $\nu_j$, but they act on the amplitudes, which near glancing vary with $\eta$ on the scale $|\nu_j|^2/|\eta|$; hence $\partial_\eta\Lambda\sim(|\eta|/|\nu_j|^2)\Lambda$, and these terms are of the same order, $\eta^2/(R\nu_j^3)$. All corrections therefore become comparable to the flat terms in the same layers, $|\nu_j|^3\lesssim\eta^2/R$. The analysis of \cref{app:loss-conf-vol,app:loss-cmc-sph} retains only the multiplicative part $\mathcal{M}_{\mathrm{mult}}$. Outside the layers this is justified, since all corrections are small; inside them it is a model, which, like the expansion itself, cannot decide the behaviour of the full problem.

We now discuss the effect of $\delta\mathcal{M}_{\mathrm{phase}}$ on the determinant. We order the rows as $(X,\,\mathcal{H}_{nn}+\mathcal{H}_{e_1e_1},\,\text{other conformal-class components})$ and the columns as $(\Lambda_p,\,\text{other amplitudes})$. On a flat boundary the $p$ column has a single nonzero entry, $A_0$, in the row of $X$. On the sphere, $\delta\mathcal{M}_{\mathrm{pol}}$ adds $\sigma=-1/R$ in the row $\mathcal{H}_{nn}+\mathcal{H}_{e_1e_1}$ and a correction $A_1/R$ in the row of $X$. Since the conformal-class entries of $(\mathcal{M}_0)_p$ vanish, $\delta\mathcal{M}_{\mathrm{phase}}$ leaves them untouched and only adds $\delta A=-\frac{1}{2R}\Delta_\eta(\nu_{\tilde\alpha}A_0)$ in the row of $X$. Hence
\begin{align}
    \mathcal{M}_{\mathrm{mult}}&=\begin{pmatrix}
        A & \ast\\
        \begin{array}{c}
            \sigma \\
            0
        \end{array} & \mathcal{M}_\mathrm{cc}+\delta\mathcal{M}_\mathrm{cc}
    \end{pmatrix},& A&=A_0+\frac{A_1}{R}+\delta A,
\end{align}
where $\mathcal{M}_\mathrm{cc}$ is the boundary matrix for the conformal class, cf.~\cref{eq:bdy-mat-conf-class}, without the $\Lambda_p$ column, $\delta\mathcal{M}_\mathrm{cc}=O(1/R)$ collects its frame and phase corrections, and $\ast$ denotes the remaining entries of the row of $X$. We denote by $\mathcal{M}_\sigma+\delta\mathcal{M}_\sigma$ the matrix $\mathcal{M}_{\mathrm{mult}}$ with the first column and the second row removed. Expanding along the first column,
\begin{equation}
    \det\mathcal{M}_\mathrm{mult} = A\,\det(\mathcal{M}_\mathrm{cc} + \delta \mathcal{M}_\mathrm{cc})-\sigma\,\det(\mathcal{M}_\sigma + \delta\mathcal{M}_\sigma).
\end{equation}
For Dirichlet data, with $X$ the trace of the induced metric, $A_0=0$, and therefore $\delta A=0$. Both $A$ and $\sigma$ are then $O(1/R)$, so
\begin{equation}
    \det\mathcal{M}_\mathrm{mult} = \underbrace{\frac1R\bigl(A_1\det\mathcal{M}_\mathrm{cc}+\det\mathcal{M}_\sigma\bigr)}_{\mathcal{O}(1/R)} + \mathcal{O}(R^{-2}),
\end{equation}
and the phase correction enters only at $\mathcal{O}(R^{-2})$, as found in \cref{sec:phase-corr-diri}. For more general data, $A_0\neq0$ and
\begin{align}
    &\det\mathcal{M}_\mathrm{mult} = \underbrace{A_0\det\mathcal{M}_\mathrm{cc}}_{\mathcal{O}(1)} + \nonumber \\ &\underbrace{\frac1R\bigl(A_1\det\mathcal{M}_\mathrm{cc}+\det\mathcal{M}_\sigma\bigr)+A_0\,\delta\!\det\mathcal{M}_\mathrm{cc}+\delta A\,\det\mathcal{M}_\mathrm{cc}}_{\mathcal{O}(1/R)} \nonumber \\
    &+ \mathcal{O}(R^{-2}),
\end{align}
where $\delta\!\det\mathcal{M}_\mathrm{cc}=\det(\mathcal{M}_\mathrm{cc}+\delta\mathcal{M}_\mathrm{cc})-\det\mathcal{M}_\mathrm{cc}$. The phase correction now enters at $\mathcal{O}(1/R)$, on the same footing as the frame correction.

Away from the zeros of $A_0\det\mathcal{M}_\mathrm{cc}$ these terms are small and do not alter the flat conclusions. At a zero they matter, because they can turn a mode that the flat problem leaves neutral, with $\operatorname{Re}s=0$, into one that grows. If the determinant is analytic in $s$ at the zero, only its order $k$ matters: writing $\det\mathcal{M}_\mathrm{mult}\simeq c\,(s-s_0)^k+d/R$, the perturbed frequencies are the $k$ roots of $(s-s_0)^k=-d/(cR)$, and for $k\geq3$ one of them always has $\operatorname{Re}s>0$; for $k\leq2$ the outcome depends on the phase of $d/c$, and $\delta\mathcal{M}_\mathrm{phase}$ must be kept. Glancing zeros, where waves travel tangentially to the boundary, behave differently, and for the conformal-volume and conformal--mean-curvature data they are the only zeros that occur. The determinant then vanishes as a power of the normal wavenumber, $\nu_j^k$ with $\nu_j\propto(s-s_0)^{1/2}$, and a root describes a solution only if the mode decays into the domain, $\operatorname{Re}\nu_j<0$. The sign of the correction therefore matters even for $k\geq3$: near $s=i\eta$, $\nu^3=c$ admits a growing mode for $c>0$ but not for $c<0$ (cf.~\cref{app:loss-conf-vol}). Because $\delta\mathcal{M}_\mathrm{phase}$ carries factors $\nu_j^{-3}$, any such mode sits at $|\nu_j|^3\sim\eta^2/R$, inside the layer where the expansion in $1/R$ fails, and by \cref{eq:scale-root} it would grow at a rate $\operatorname{Re}s\sim\eta^{1/3}R^{-2/3}$ that increases with frequency. For conformal--mean-curvature data on a sphere, the only singular correction at order $1/R$ gives $\nu_{\tilde\alpha}^3=-2\eta^2/R$, the stable sign (\cref{app:loss-cmc-sph}). Whether growth sets in deeper inside the layer, as found in Ref.~\cite{LiuReallSantosWiseman2025}, is beyond the reach of the expansion.

\subsection{Contracted Gauss Constraint}\label{sec:contr-gauss}

Any solution of the Einstein equations satisfies the Gauss--Codazzi equations of the embedding of the boundary $\mathcal{C}$ in spacetime. Contracting the Einstein tensor twice with the unit normal $p^a$ of $\mathcal{C}$ gives the \emph{contracted Gauss (Hamiltonian) constraint}, which involves only the intrinsic and extrinsic geometry of $\mathcal{C}$.

As discussed in \cref{sec:pert-bdy-orth}, the constraints $\delta Z^d = 0$ impose four conditions on the metric perturbation. Three of them are the linearized Codazzi equations,
\begin{align}
    D^b \delta \mathfrak{K}_{ab} - D_a \delta \kappa &= 0,\label{eq:codazzi}
\end{align}
which relate the components $H_{np}, H_{e_1 p}, H_{e_2 p}, H_{pp}$ to the boundary metric perturbation $H_\mathcal{C}$. The fourth is the linearized contracted Gauss equation,
\begin{align}
    2 \kappa\, \delta \kappa - 2 \mathfrak{K}^{ab} \delta \mathfrak{K}_{ab}+2\mathfrak{K}^{a}{}_{c}\mathfrak{K}^{bc}H_{ab} &= \delta R_\mathcal{C}.\label{eq:gauss-pert}
\end{align}
On a flat boundary the left-hand side vanishes, and the constraint restricts the boundary metric alone. On a curved boundary $\delta\mathfrak{K}_{ab}$ contains $D_aD_b\,\xi^p$, where $\xi^p$ is the displacement of the boundary along $p$, so that the constraint also involves the location of the boundary.

The left-hand side of \cref{eq:gauss-pert} is of lower order, and to leading order
\begin{align}
    0 = \delta R_\mathcal{C} = (g_\mathcal{C})^{ac} (g_\mathcal{C})^{bd} D_c D_d H_{ab} - (g_\mathcal{C})^{ab} D_a D_b \mathrm{tr}(H_\mathcal{C}). \label{eq:gauss-leading}
\end{align}
For a mode $e^{st+i\eta y}$, in the notation of \cref{app:loss-data}, this reads
\begin{align}
    -\eta^2 \mathcal{H}_{tt} - 2 i \eta s \mathcal{H}_{ty} + s^2 \mathcal{H}_{yy} + \nu^2 \mathcal{H}_{zz} &= 0. \label{eq:gauss-comp-flat}
\end{align}
For $\eta=0$, the case of \cref{sec:pert-bdy-orth}, we have $\nu^2=s^2$, and \cref{eq:gauss-comp-flat} reduces to $s^2\,\mathrm{tr}(H_\cornersurf)=0$, the tracelessness condition found there.

We can also write \cref{eq:gauss-comp-flat} as
\begin{align}
    w^T \mathcal{M}_0 &= 0, & w &= \begin{pmatrix} -\eta^2 \\ -2i\eta s \\ 0 \\ s^2 \\ 0 \\ \nu^2 \end{pmatrix},
\end{align}
for $\mathcal{M}_0$ from \cref{eq:M0} and $w$ its left null vector, cf. \cref{eq:w-expl-diri}, where we have chosen $(\eta_1,\eta_2)=(\eta,0)$ here for simplicity. For flat boundaries, no lower order terms are present ($\delta \mathcal{M}_{\mathrm{pol}} = 0 = \delta \mathcal{M}_{\mathrm{phase}}$) and thus we find
\begin{align}
    \mathcal{M}_{xyz}^\mathrm{flat} = \mathcal{M}_\mathrm{mult} = \mathcal{M}_{0} + \delta \mathcal{M}_{\mathrm{pol}} + \delta \mathcal{M}_{\mathrm{phase}} = \mathcal{M}_0.
\end{align}
Hence, $w$ is indeed the left null vector of the flat Dirichlet boundary matrix $\mathcal{M}_{xyz}^\mathrm{flat}$, cf. \cref{eq:bdy-mat-diri-flat}.

On a spherical boundary the column of $\tilde\lambda_p$ of the Dirichlet boundary matrix no longer vanishes. Instead we have lower order terms, cf. \cref{eq:gauss-constr-mult,eq:gauss-constr-pol-phase}, and applying $w^T$ to $\mathcal{M}_\mathrm{mult}$ gives, to first order in $1/R$,
\begin{align}
    &-\eta^2 \mathcal{H}_{nn} - 2 i \eta s \mathcal{H}_{nb_2} + s^2 \mathcal{H}_{b_2b_2} + \nu^2 \mathcal{H}_{b_1b_1} = \nonumber \\&\quad\quad\quad-\frac{1}{R}\Bigl[(s^2 + \nu^2)\,\tilde\lambda_p-\nu\eta^2\lambda_+\Bigr],\label{eq:gauss-comp-sph}
\end{align}
The combination of boundary conditions that, on a flat boundary, involves none of the incoming modes, now instead involves the normal displacement of the boundary, $\tilde\lambda_p$, and fixes it, cf.~\cref{app:ampl-deriv-drop}. (This combination is the contracted Gauss equation, which the resulting solution therefore satisfies without its being imposed separately.)

For data that prescribe only the conformal class of the boundary metric, the situation is different. A conformal rescaling $H_\mathcal{C}\to H_\mathcal{C}+2\phi\, g_\mathcal{C}$ changes $\delta R_\mathcal{C}$ by $-4D^aD_a\phi$, so \cref{eq:gauss-leading} imposes no condition on the conformal class, and accordingly the flat boundary matrix of the conformal class has no left null vector. The conformal factor is then fixed by the sixth datum together with the conformal class, and the constraint holds automatically.

In summary, the contracted Gauss constraint is never imposed as an additional condition on the geometric boundary data as  it holds for every solution built from the constraint-satisfying characteristic fields. What depends on the data and on the geometry is its role in the boundary problem. For Dirichlet data on a flat boundary it is a combination of the data that the incoming fields cannot affect, and so it restricts the data. On a curved boundary the same combination involves the displacement of the boundary which is then fixed. For data that leave the conformal factor free, it imposes no condition on the data and only relates the conformal factor to quantities already fixed by the remaining data. Imposed as a further condition on these data, it therefore adds no information and cannot restore well-posedness when they fail to provide it. Its role lies instead in the constraint sector, as one of the conditions that keep constraint violations from entering through the boundary, which our analysis assumes from the outset.

\section{Loss of Derivatives for Different Boundary Data and Geometries}\label{app:loss-data}

As discussed in \cref{sec:loss-deriv}, problems that violate the uniform Kreiss--Lopatinski criterion may still be well-posed with a loss of derivatives. In this appendix, we investigate this option for different choices of boundary data and geometries.

\subsection{Boundary Matrix for Dirichlet Boundary Data}\label{app:loss-diri-sph}

To derive a boundary matrix $\mathcal{M}$ as defined in \cref{sec:grl-ibvp} for Dirichlet boundary data, we start with the solutions found for flat background. We work in Cartesian coordinates, $(t, x, y, z)$ and consider a Laplace--Fourier mode of the perturbation,
\begin{align}
    H_{ab} &= e^{\ell_\mu x^\mu} \mathcal{H}_{ab}
\end{align}
with wave vector $\ell_a = (s,\nu,i\eta, 0)$. In general, $\ell_a$ may have a $z$ component, but this does not change the results. Following \cref{eq:my-ansatz-constraint}, we can write $\mathcal{H}$ as 
\begin{align}
    \mathcal{H}_{ab} &= \sum_{h, \pm} \lambda_{\pm, h} (h_\pm)_{ab} + \sum_{\tilde h, \pm} \tilde \lambda_{\pm, \tilde h} (\tilde  h_\pm)_{ab}.\label{eq:mathcalH-aafo-lambda}
\end{align}
The components of the physical and gauge eigenperturbations are given by
\begin{align}
    h^+ &= \epsilon\epsilon - s^2 e_z e_z, &
    h^\times &= \epsilon\, e_z + e_z\,\epsilon, \\
    \tilde h^\chi_{ab} &= \tfrac12\left(\tilde l_a\chi_b + \tilde l_b\chi_a\right),
\end{align}
where $\chi\in\{e_t, e_x, e_y, e_z\}$ and $\epsilon = (0,-i\eta,\nu,0)$. Note that $(\epsilon, e_z, l)$ are orthogonal, and $\epsilon^2 = \nu^2 - \eta^2$ where $s^2 = \nu^2 - \eta^2$ follows from the wave equation.
Then we can write 
\begin{equation}
\begin{pmatrix}
\mathcal H_{tt}\\ \mathcal H_{ty}\\ \mathcal H_{tz}\\
\mathcal H_{yy}\\ \mathcal H_{yz}\\ \mathcal H_{zz}
\end{pmatrix}
= \mathcal{M}^\mathrm{flat}_{xyz}
\begin{pmatrix}
\lambda_+\\ \lambda_\times\\ \tilde \lambda_t\\ \tilde \lambda_x\\ \tilde \lambda_y\\ \tilde \lambda_z
\end{pmatrix},\label{eq:H-matflat-lambda}
\end{equation}
where
\begin{align}
    \mathcal{M}^\mathrm{flat}_{xyz} &= \left(\begin{array}{cccccc}
         0 & 0 & -s & 0 & 0 &  0\\
         0 & 0 & -\frac{i\eta}{2} & 0 & \frac{s}{2} & 0\\
         0 & 0 & 0 & 0 & 0 & \frac{s}{2}\\
         \nu^2 & 0 & 0 & 0 & i \eta & 0\\
         0 & -\nu & 0 & 0 & 0 & \frac{i\eta}{2}\\
        -s^2 & 0 & 0 & 0 & 0 & 0
    \end{array}\right).\label{eq:bdy-mat-diri-flat}
\end{align}
This matrix is not of full rank, thus the weak Kreiss--Lopatinski criterion fails. As noted in \cref{sec:grl-ibvp}, we have two possible paths out of this: to include lower order terms and to allow for loss of derivatives. For the flat boundary, no lower order terms exist, and loss of derivatives cannot cure the boundary matrix not being invertible. Thus the solution is not uniquely determined and the IBVP is ill-posed for Dirichlet boundary data on a flat boundary.

Now consider a spherical boundary and define
\begin{align}
    r^2 &= x^2 + y^2 + z^2, & \rho^2 &= x^2 + y^2.
\end{align}
We define the boundary as
\begin{align}
    r = R = \mathrm{const.}
\end{align}
with the boundary normal given by
\begin{align}
    p = \frac{1}{r}(0, x, y, z)\label{eq:bdy-normal-sph-cart}
\end{align}
and the boundary is spanned by $n = e_t$ and the two corner vectors
\begin{align}
    b_1 &= \frac{1}{\rho r}(0, xz, yz, -\rho^2),
    & b_2 &=\frac{1}{\rho}(0, -y, x, 0).\label{eq:bdy-tangent-sph-cart}
\end{align}
We can compute the components of $\mathcal{H}$ in the boundary frame $(n, p, b_1, b_2)$ by
\begin{align}
    \mathcal{H}_{v_1v_2} &= v_1^av_2^b \mathcal{H}_{ab}
\end{align}
for any $v_1, v_2 \in \{n, p, b_1, b_2\}$. We find
\begin{align}
        \begin{pmatrix}
\mathcal H_{nn}\\ \mathcal H_{nb_2}\\ \mathcal H_{nb_1}\\
\mathcal H_{b_2b_2}\\ \mathcal H_{b_1b_2}\\ \mathcal H_{b_1b_1}
\end{pmatrix} &=\mathcal{M}^\mathrm{lead}_{pb_1b_2}
\begin{pmatrix}
\lambda_+\\ \lambda_\times\\ \tilde \lambda_n\\ \tilde \lambda_{p}\\ \tilde \lambda_{b_2}\\ \tilde \lambda_{b_1}
\end{pmatrix}.
\end{align}
To leading order, we have 
\begin{align}
    \mathcal{M}^\mathrm{lead}_{pb_1b_2} &= \mathcal{M}^\mathrm{flat}_{xyz} + \mathcal{O}\left(\frac{y}{r}, \frac{z}{r}\right)
\end{align}
As before, this matrix is not invertible. However, in the spherical case, we have lower order terms that have to be considered to decide on the well-posedness.

We follow \cref{sec:curv-corr-pol-phase} to evaluate $\delta \mathcal{M}_\mathrm{pol}$ and $\delta \mathcal{M}_\mathrm{phase}$, both of which are of order $\mathcal{O}(\frac{1}{R})$. The phase correction only affects components that have non zero values from $\mathcal{M}_0$, and thus does not affect the determinant at the leading order. $\delta \mathcal{M}_\mathrm{pol}$ contributes leading orders to the previously vanishing $\tilde\lambda_p$ column. These entries are of order $\mathcal{O}(\frac{1}{R})$, thus the leading order of the determinant is of order $\mathcal{O}(\frac{1}{R})$ as well. Corrections to non-vanishing components enter only at order $\mathcal{O}(\frac{1}{R^2})$ in the determinant. We thus focus on the leading order of each component and obtain
\begin{align}
\mathcal{M}_{pb_1b_2}^\mathrm{sph} 
        &= \left(\begin{array}{cccccc}
         0 & 0 & -s & 0 & 0 &  0\\
         0 & 0 & -\frac{i\eta}{2} & 0 & \frac{s}{2} & 0\\
         0 & 0 & 0 & 0 & 0 & \frac{s}{2}\\
         \nu^2 & 0 & 0 & -\frac{1}{R} & i \eta & 0\\
         0 & -\nu & 0 & 0 & 0 & \frac{i\eta}{2}\\
        -s^2 & 0 & 0 & -\frac{1}{R} & 0 & 0
    \end{array}\right) + \mathcal{O}\left(\frac{1}{R}\right).\label{eq:mat-diri-sph}
\end{align}
This is invertible, thus we find a unique solution to the IBVP.
At the boundary $r = R$, the determinant of this matrix is
\begin{align}
    \det(\mathcal{M}_{pb_1b_2}^\mathrm{sph}) =
    - \frac{s^3}{4}\frac{\nu(2 s^2 + \eta^2)}{R} + \mathcal{O}\left(\frac{1}{R^2}\right)\label{eq:det-sph-mat}    
\end{align}
The overall sign differs from \cref{eq:detresult} only through the choice of frame; at the point $(R,0,0)$ the vector $b_1$ defined above equals $-e_1$ of \cref{app:ampl-deriv-drop}, which reverses one column. The zeros are unaffected.
From this determinant we find the uniform Kreiss--Lopatinski criterion to be violated. 

We now determine the loss of derivatives. As in \cref{sec:loss-bdy-mat}, the factor $s^3$ in \cref{eq:det-sph-mat} reflects the degeneracy of the mode basis at $s=0$ and does not correspond to a loss. The loss is governed by the way in which the location of the boundary is determined. Denoting by $w$ the left null vector of the leading-order matrix, $w^T \mathcal{M}^\mathrm{lead}_{pb_1b_2} = 0$, the boundary conditions give
\begin{align}
    \tilde \lambda_p = \frac{R\,(w \cdot g)}{2s^2 + \eta^2}
\end{align}
for boundary data $g$. The components of $w$ are quadratic in the frequencies, so the metric perturbation carried by this mode, of order $\varrho\,\tilde\lambda_p$, exceeds the data by a factor of order $R\varrho$ at generic frequencies. This is the loss of one derivative, for all directions of incidence, anticipated in \cref{sec:ibvp-lo}. The denominator $2s^2+\eta^2$ vanishes at two points on the imaginary axis, which we denote by $s_0=\pm i\eta/\sqrt{2}$, following the notation of \cref{sec:loss-deriv}. Both are simple zeros. Near them a further factor $\varrho/\gamma$ appears, and the total loss is two derivatives. The glancing zero $\nu\to0$ affects only the cross polarization and costs half a derivative, which does not add to this count. The zeros at $s_0$ describe a displacement of the boundary that travels along it with speed $1/\sqrt{2}$ and is carried into the bulk by the gauge mode $\tilde\lambda_p$. 
 Its normal root there satisfies $\nu_{\tilde\alpha}^2=\eta^2\bigl(1-1/(2\tilde\alpha^2)\bigr)$. For $\tilde\alpha>1/\sqrt{2}$, and in particular for $\tilde\alpha\geq1$, this mode decays away from the boundary, so the zeros are of surface-wave type and the problem is boundary stable. For slower gauge speeds the mode propagates into the bulk, a case we do not analyze.

\subsection{Boundary Matrix for Conformal-Volume Boundary Data}\label{app:loss-conf-vol}

As an alternative to Dirichlet boundary data, the conformal class of the boundary metric has been considered. This gives five degrees of freedom, and a sixth datum is chosen additionally. The five pieces of data from the conformal class can be interpreted as the components of a trace-free boundary metric, with the trace $-H_{tt} + H_{yy} + H_{zz}$ being determined from the conformal factor.
The leading order of the boundary matrix for the conformal class is given by
\begin{equation}
\begin{pmatrix}
\mathcal H_{tt} + \mathcal H_{yy}\\ \mathcal H_{ty}\\ \mathcal H_{tz}\\
\mathcal H_{yy} - \mathcal H_{zz}\\ \mathcal H_{yz}\\
\end{pmatrix}
= \mathcal{M}_0^\mathrm{cc}
\begin{pmatrix}
\lambda_+\\ \lambda_\times\\ \tilde \lambda_t\\ \tilde \lambda_x\\ \tilde \lambda_y\\ \tilde \lambda_z
\end{pmatrix},\label{eq:H-matconf-lambda}
\end{equation}
where
\begin{align}
    \mathcal{M}_0^\mathrm{cc}&= \left(\begin{array}{cccccc}
         \nu^2 & 0 & -s & 0 & i \eta &  0\\
         0 & 0 & -\frac{i\eta}{2} & 0 & \frac{s}{2} & 0\\
         0 & 0 & 0 & 0 & 0 & \frac{s}{2}\\
         \nu^2 + s^2 & 0 & 0 & 0 & i \eta & 0\\
         0 & -\nu & 0 & 0 & 0 & \frac{i\eta}{2}
    \end{array}\right).\label{eq:bdy-mat-conf-class}
\end{align}
In the flat case, the boundary matrix for the conformal class is entirely determined by this, $\mathcal{M}^\mathrm{flat, \, cc}_{xyz} = \mathcal{M}_0^\mathrm{cc}$.
In the spherical case, we have to consider the additional correction terms
\begin{align}
    &R(\delta\mathcal{M}_\mathrm{pol}^\mathrm{cc} + \delta\mathcal{M}_\mathrm{phase}^\mathrm{cc})\nonumber\\
    &= \begin{pmatrix}
 \frac{2(\nu^2+\eta^2)}{\nu} +  \frac{4s^4-7\eta^4}{2\eta^2\nu} & 0 & s\tau & -1 & Q & 0\\
 0 & 0 & -\frac{Q}{2} & 0 & -\frac{s\tau}{2} & 0\\
 0 & 0 & 0 & 0 & 0 & -\frac{s\tau}{2}\\
 \frac{2\eta^2}{\nu} + \frac{8s^6+12\eta^2s^4-5\eta^6}{2\eta^2\nu^3} & 0 & 0 & 0 & Q & 0\\
 0 & -\frac{2s^2}{\eta^2} & 0 & 0 & 0 & \frac{Q}{2}
\end{pmatrix}\label{eq:bdy-mat-conf-class-pol-phase}
\end{align}
where $Q = \frac{i\eta}{\nu_{\tilde\alpha}} - 2i\eta \frac{3\eta^2+4s^2/\tilde\alpha^2}{4\nu_{\tilde\alpha}^3}$ and $\tau = \frac{2s^2/\tilde\alpha^2+\eta^2}{2\nu_{\tilde\alpha}^3}=\frac{1}{2}\Delta_\eta\nu_{\tilde\alpha}$.
The $(\mathcal H_{yz},\lambda_\times)$ entry receives no frame-rotation contribution, $\delta\mathcal M_\mathrm{pol}=0$ there, and its phase correction is $-\frac{1}{2R}\Delta_\eta\big[-\nu^2(\eta_1^2-\eta_2^2)/\eta^2\big]=-\frac{2s^2}{R\eta^2}$ at $\eta_2=0$, with the sign fixed by the $-\nu$ of the same column in \cref{eq:bdy-mat-conf-class}.
Unlike in the Dirichlet case, the sixth boundary datum has a non-vanishing $\tilde\lambda_p$ component and thus the $\delta\mathcal{M}_\mathrm{pol}$ and $\delta\mathcal{M}_\mathrm{phase}$ corrections enter at order $\mathcal{O}(\frac{1}{R})$ in the determinant (see \cref{eq:grl-detM-lo} and discussion thereafter for more details).

The boundary matrix for the conformal class includes only five pieces of boundary data. One choice for a sixth piece of information is the volume factor, cf. \cref{sec:conf-vol} and Ref.~\cite{AndersonAn2025c}.
From \cref{eq:var-mug} we find for a flat boundary 
\begin{align}
    \frac{\delta \mu_g}{\mu_g} &= \frac{1}{2} \mathrm{tr}(g_0^{-1} H) - \frac{1}{3}\,\mathrm{tr}(g_{0,\mathcal{C}}^{-1} H_\mathcal{C})
    \\&= \frac{\mathcal{H}_{xx}}{2} + \frac{-\mathcal{H}_{tt} + \mathcal{H}_{yy} + \mathcal{H}_{zz}}{6}.
\end{align}
By inserting \cref{eq:mathcalH-aafo-lambda}, we can write this in the columns of $\mathcal{M}_0^\mathrm{cc}$:
\begin{align}
    \mathcal{M}_0^{\delta\mu_g} = \left(\begin{array}{cccccc}
        -\frac{\eta^2}{3} & 0 & \frac{s}{6} &\frac{\nu_{\tilde\alpha}}{2} & \frac{i\eta}{6} & 0
    \end{array}\right)
\end{align}
This row can be combined with $\mathcal{M}_0^\mathrm{cc}$ to determine the leading order of the $6\times 6$ boundary matrix,
\begin{align}
    \mathcal{M}_0 &= \left(\begin{array}{cccccc}
         \nu^2 & 0 & -s & 0 & i \eta &  0\\
         0 & 0 & -\frac{i\eta}{2} & 0 & \frac{s}{2} & 0\\
         0 & 0 & 0 & 0 & 0 & \frac{s}{2}\\
         \nu^2 + s^2 & 0 & 0 & 0 & i \eta & 0\\
         0 & -\nu  & 0 & 0 & 0 & \frac{i\eta}{2}\\
         -\frac{\eta^2}{3} & 0 & \frac{s}{6} &\frac{\nu_{\tilde\alpha}}{2} & \frac{i\eta}{6} & 0
    \end{array}\right)
\end{align}
In the spherical case, the volume factor includes correction terms,
\begin{align}
    &R(\delta\mathcal{M}_\mathrm{pol}^{\delta\mu_g} + \delta\mathcal{M}_\mathrm{phase}^{\delta\mu_g})=\nonumber\\
    &\left(\begin{array}{cccccc}
        \frac{9\eta^4+14\eta^2s^2+4s^4-4\nu^2(3\eta^2+2s^2)}{6\nu^3} & 0 & -\frac{s\tau}{6} &-\frac{1}{3} & (\frac{Q}{6} - \frac{i\eta}{2\nu_{\tilde\alpha}}) & 0
    \end{array}\right)
\end{align}
The corrections to $\mathcal{M}_0$ are found by combining this with the corrections to the conformal class matrix from \cref{eq:bdy-mat-conf-class-pol-phase}.

The resulting determinants are
\begin{align}
\det \mathcal{M}_0 &= \frac{s^3\nu^3\nu_{\tilde\alpha}}{4},\label{eq:det-cv-flat}\\
\det \mathcal{M}_\mathrm{mult} &= \det \mathcal{M}_0 \breakline+ \frac{\det \mathcal{M}_0}{R}\Big(-3\tau+\frac{4s^2}{\eta^2\nu}-\frac{\eta^4}{2s^2\nu^3}-\frac{2s^2-\eta^2}{2s^2\nu_{\tilde\alpha}}\Big)\breakline+\mathcal O(R^{-2}).\label{eq:det-cv-sph}
\end{align}
The factors of $s$ in \cref{eq:det-cv-flat} do not signal a loss of derivatives. At $s=0$ the physical and gauge normal roots coincide, $\nu=\nu_{\tilde\alpha}=-\eta$, the physical and gauge wave vectors become equal, and the eigenperturbations become linearly dependent: $h^\times$ with $\tilde h^z$, and $h^+$ with a combination of $\tilde h^x$ and $\tilde h^y$. The basis of incoming modes is then not uniformly well conditioned (its condition number grows as $|s|^{-2}$), contrary to the requirement of \cref{sec:grl-ibvp}. Replacing it by a well-conditioned basis of the same incoming subspace removes the factors of $s$: in such a basis $\|\mathcal{M}_0^{-1}\|$ remains bounded as $s\to 0$ at fixed $|\eta|$.

As $\nu, \nu_{\tilde\alpha} \to 0$, the leading order of the determinant is given by
\begin{align}
    \det \mathcal{M}_\mathrm{mult}\simeq\frac{s^3\nu^3\nu_{\tilde\alpha}}{4}\Big[1+\frac{\eta^2}{2R\,\nu^3}+\frac{3\eta^2}{2R\,\nu_{\tilde\alpha}^3}\Big].\label{eq:det-cv-glancing}
\end{align}
Only these singular terms are independent of the normalization of the eigenperturbations. Under a rescaling $\lambda_j\to G_j(\eta)\lambda_j$, smooth in $\eta$, the regular $\mathcal O(1/R)$ terms of \cref{eq:det-cv-sph} change, because the amplitude-derivative terms of \cref{eq:full} are not retained, whereas the coefficients of $\nu^{-3}$ and $\nu_{\tilde\alpha}^{-3}$ do not change.

In the flat case ($R \to \infty$), $\det\mathcal M_0$ vanishes only at the glancing points of the physical modes, $s\to\pm i\eta$ ($\nu\to0$), and of the gauge modes, $s\to\pm i\tilde\alpha\eta$ ($\nu_{\tilde\alpha}\to 0$). With the columns normalized by $\varrho^2$ (physical) and $\varrho$ (gauge), the factors of $\nu$ sit in different columns, with at most $\nu^2$ in a single direction, so that $\|\mathcal M_0^{-1}\|\sim\varrho/\gamma$ near $s=\pm i\eta$ and $\|\mathcal M_0^{-1}\|\sim(\varrho/\gamma)^{1/2}$ near $s=\pm i\tilde\alpha\eta$. The IBVP is therefore well-posed in the generalized sense with a loss of one derivative, lost at the glancing points of the physical modes. 
This holds for all $\tilde\alpha\geq1$, including $\tilde\alpha=1$, where the two glancing points coincide.

In the spherical case, the expansion of \cref{sec:curv-corr-pol-phase} holds only outside the layers $|\nu|^3\lesssim\eta^2/R$ and $|\nu_{\tilde\alpha}|^3\lesssim\eta^2/R$ around the glancing points. Outside them $\det\mathcal M_0\neq0$, and the $\mathcal O(1/R)$ terms are small relative corrections that neither create nor remove zeros; the loss of derivatives is that of the flat boundary. To see whether the curvature terms can produce growing modes at the edge of these layers, we set the bracket in \cref{eq:det-cv-glancing} to zero. For $\tilde\alpha\neq1$ this gives
\begin{align}
    \nu^3&=-\frac{\eta^2}{2R}\quad\text{near } s=\pm i\eta, \\
    \nu_{\tilde\alpha}^3&=-\frac{3\eta^2}{2R}\quad\text{near } s=\pm i\tilde\alpha\eta,\label{eq:cv-layer-roots}
\end{align}
and for $\tilde\alpha=1$, where $\nu_{\tilde\alpha}=\nu$, it gives $\nu^3=-2\eta^2/R$. Near $s=i\eta$ we have $s=i\eta\,(1-\nu^2/\eta^2)^{1/2}\simeq i\eta-i\nu^2/(2\eta)$, hence $\mathrm{Re}(s)\simeq\mathrm{Im}(\nu^2)/(2\eta)$. A mode with $\mathrm{Re}(s)>0$ and $\mathrm{Re}(\nu)<0$ therefore requires $\pi<\arg\nu<3\pi/2$, and $\pi/2<\arg\nu<\pi$ near $s=-i\eta$. The same holds for $\nu_{\tilde\alpha}$ near $s=\pm i\tilde\alpha\eta$, with $\mathrm{Re}(s)\simeq\tilde\alpha\,\mathrm{Im}(\nu_{\tilde\alpha}^2)/(2\eta)$. The roots of \cref{eq:cv-layer-roots} have $\arg\nu,\arg\nu_{\tilde\alpha}\in\{\pi,\pm\pi/3\}$. The real root gives $\mathrm{Re}(s)=0$, while the two complex roots have positive real part and are not decaying modes. Hence no root with $\mathrm{Re}(s)>0$ appears at this order, for $\tilde\alpha=1$ as well as for $\tilde\alpha\neq1$, and the weak Kreiss--Lopatinski criterion is not violated.

In all of these cases, the roots have $|\nu|^3\sim\eta^2/R$ (respectively $|\nu_{\tilde\alpha}|^3\sim\eta^2/R$) and thus lie inside the layers where the expansion breaks down. As for Neumann data in \cref{app_circular_boundary}, they need not correspond to solutions, and their position is sensitive to the terms the expansion does not control. Retaining all $\mathcal O(1/R)$ terms and solving $1+c(s)/R=0$, with $c$ the bracket in \cref{eq:det-cv-sph}, moves the real root slightly off the imaginary axis only for $\tilde\alpha\neq1$, and only at the outer glancing point: near $s=\pm i\tilde\alpha\eta$ for $\tilde\alpha>1$ and near $s=\pm i\eta$ for $\tilde\alpha<1$. There the other family is no longer evanescent, $\nu^2=\eta^2(1-\tilde\alpha^2)<0$ or $\nu_{\tilde\alpha}^2=\eta^2(1-\tilde\alpha^{-2})<0$ respectively, so its regular $\mathcal O(1/R)$ terms are complex and shift the root to $\mathrm{Re}(s)=\mathcal O(10^{-1})/R$. For $\tilde\alpha=1$ the two glancing points coincide, there is no outer glancing point, and the root stays on the imaginary axis. This shift is not robust: it is absent, to the accuracy of our computation, when $\det(\mathcal M_0+\delta\mathcal M_\mathrm{pol}+\delta\mathcal M_\mathrm{phase})$ is used instead of its expansion to $\mathcal O(1/R)$, and it depends on the regular, normalization-dependent terms. In any case the growth rate is bounded in frequency, which is compatible with well-posedness (\cref{sec:loss-deriv}); the apparent difference between $\tilde\alpha=1$ and $\tilde\alpha\neq1$ is therefore not a property of the IBVP. We conclude that, outside the glancing layers, conformal-volume data on a spherical boundary give a well-posed IBVP in the generalized sense with the loss of one derivative found for the flat boundary. A sharp statement inside the layers requires the uniform (Airy-type) asymptotics used in \cref{app_circular_boundary}.

\subsection{Boundary Matrix for Conformal-- Mean-Curvature Data}\label{app:loss-cmc-flat}

To write down the boundary matrix for conformal--mean-curvature data, we consider \cref{eq:bdy-mat-conf-class} again, which gives the part of the boundary matrix that corresponds to the conformal class (with $\sigma = 0$ for a flat boundary). As the sixth piece of boundary data, we use the variation of the mean curvature, $\delta \kappa$:
\begin{align}
    \delta \kappa &= -D^\mu H_{\mu p} + \tfrac12 D_p H + \tfrac12 D_p H_{pp} - \mathfrak{K}^{\mu\nu} H_{\mu\nu} + \tfrac12\kappa H_{pp}
\end{align}
where $H = g_0^{\mu\nu}H_{\mu\nu}$. 
For the flat boundary this yields
\begin{align}
    \delta\kappa|_\mathrm{flat} 
    &= \frac{\nu}{2}(\mathcal{H}_{yy} + \mathcal{H}_{zz})-\frac{\nu}{2} \mathcal{H}_{tt} + s \mathcal{H}_{tx} - i \eta \mathcal{H}_{xy} 
\end{align}
Using \cref{eq:mathcalH-aafo-lambda}, we can write this in the columns of $\mathcal{M}_0$:
\begin{align}
    \mathcal{M}_0^{\delta\kappa} = \left(\begin{array}{cccccc}
        -\frac{\eta^2\nu}{2} & 0 & 0 & \frac{\nu^2}{2} & 0 & 0
    \end{array}\right).\label{eq:bdy-M0-curv}
\end{align}
Combining this with the conformal class matrix from \cref{eq:bdy-mat-conf-class}, we find the boundary matrix to be
\begin{align}
    \mathcal{M}^\mathrm{flat}_{xyz} &= \left(\begin{array}{cccccc}
         \nu^2 & 0 & -s & 0 & i \eta &  0\\
         0 & 0 & -\frac{i\eta}{2} & 0 & \frac{s}{2} & 0\\
         0 & 0 & 0 & 0 & 0 & \frac{s}{2}\\
         \nu^2 + s^2 & 0 & 0 & 0 & i \eta & 0\\
         0 & -\nu  & 0 & 0 & 0 & \frac{i\eta}{2}\\
         -\frac{\eta^2\nu}{2} & 0 & 0 & \frac{\nu^2}{2} & 0 & 0
    \end{array}\right)\label{eq:bdy-mat-cmc-flat}.
\end{align}
with the determinant 
\begin{align}
    \det(\mathcal{M}^\mathrm{flat}_{xyz})&=\frac{s^3\,\nu^5}{4}.\label{eq:det-cmc-flat}
\end{align}
As in \cref{app:loss-conf-vol}, the factors of $s$ do not signal a loss of derivatives, as they disappear when choosing a basis that is uniformly well-conditioned for $s \to 0$. 
Investigating the inverse of $\mathcal{M}^\mathrm{flat}_{xyz}$ we find that the factors of $\nu$ are attributed to different columns. The highest multiplicity found within one column is $\nu^3$. As each power implies a loss of $\frac{1}{2}$ derivative, a total of $\frac{3}{2}$ derivatives are lost for conformal--mean-curvature data on a flat boundary. The derivatives are lost at glancing modes and the IBVP is well-posed in the generalized sense.

\subsection{Conformal--Mean Curvature Data on a Spherical Boundary}\label{app:loss-cmc-sph}

At a spherical boundary, the boundary matrix for the conformal class is given by \cref{eq:bdy-mat-conf-class} with corrections from \cref{eq:bdy-mat-conf-class-pol-phase}. The variation of the mean curvature is given by
\begin{align}
    \delta\kappa|_\mathrm{sph} 
    &= -\frac{\eta^2}{2}\Big(\nu\textcolor{blue}{-}\frac4R\Big)\lambda_+ +\Big[\frac{\nu^2}{2}\textcolor{blue}{-}\frac{\nu_{\tilde\alpha}}{R}\Big]\tilde\lambda_x
    \bbreakline + \frac{i\eta}{R}\tilde\lambda_y + \mathcal{O}\left(\frac{y}{R}, \frac{z}{R}\right).
\end{align}
This agrees with the flat case, \cref{eq:bdy-M0-curv}, to leading order. The sub-leading order yields
\begin{align}
    R\mathcal{M}_K^{\delta\kappa} = \left(\begin{array}{cccccc}
        2\eta^2 & 0 & 0 & -\nu_{\tilde\alpha} & i\eta & 0    \end{array}\right).\label{eq:bdy-Mk-curv}
\end{align}
in addition to the $\delta\mathcal{M}_\mathrm{pol}$ and $\delta\mathcal{M}_\mathrm{phase}$ corrections. Together, we find the full boundary matrix
\begin{align}
    \mathcal{M}_{pb_1b_2}^\mathrm{sph} = \left(\begin{array}{c}
        \\
        \mathcal{M}_0^\mathrm{cc} + \delta \mathcal{M}^\mathrm{cc}_\mathrm{pol} + \delta \mathcal{M}^\mathrm{cc}_\mathrm{phase}  \\ 
        \\
         \begin{array}{cccccc}
            -\frac{\eta^2\nu}{2}-\frac{s^2}{R} & 0 & 0 & \frac{\nu^2}{2}\left(1-\frac{\tau}{R}\right) & 0 & 0
         \end{array}
    \end{array}\right)
\end{align}
where the domain is the interior of the sphere and $p$ points into it, so that $\mathfrak{K}_{ab}=-h_{ab}/R$ on the two-sphere and $\kappa=-2/R$, and we have defined $\tau = \frac{2s^2/\tilde\alpha^2+\eta^2}{2\nu_{\tilde\alpha}^3}$. Reversing the orientation of $p$ would change the sign of the whole last row, leading terms included, and leave the zeros unchanged. 

The determinant is given by
\begin{align}
\det \mathcal{M}_{pb_1b_2}^\mathrm{sph} &= \det \mathcal{M}_0\Big[1+\frac1R\Big(\frac{4s^2}{\eta^2\nu}-4\tau\Big)\Big]+\mathcal O(R^{-2}),\label{eq:detM-sph-cmc}
\end{align}
where $\det \mathcal{M}_0 = \det(\mathcal{M}^\mathrm{flat}_{xyz})$ from \cref{eq:det-cmc-flat}. As in the flat case, we find a loss of $\frac{3}{2}$ derivatives through glancing as $\nu \to 0$. 
For $\nu_{\tilde\alpha} \to 0$, the leading order correction term is given by
    $\det\mathcal{M}_{pb_1b_2}^\mathrm{sph}\simeq\det \mathcal{M}_0\Big[1+\frac{2\eta^2}{R\,\nu_{\tilde\alpha}^3}\Big]
=\frac{s^3\nu^5}{4\nu_{\tilde\alpha}^3}\Big(\nu_{\tilde\alpha}^3+\frac{2\eta^2}{R}\Big)$. 
This yields the additional root $\nu_{\tilde\alpha} = -\sqrt[3]{\frac{2\eta^2}{R}}$ with negative real part, which has $\mathrm{Re}(s) = 0$. The other roots for $\nu_{\tilde\alpha}$ have positive real part and are thus not admissible. Hence, we do not find any admissible roots with positive $\mathrm{Re}(s)$ at this order, thus the weak Kreiss--Lopatinski criterion remains satisfied.

The form of the curvature correction in the determinant in \cref{eq:detM-sph-cmc} above is clearest in comparison with conformal-volume data, \cref{eq:det-cv-sph}. The two sets of data share the conformal class, whose curvature corrections enter both determinants in the same way. For conformal-volume data they produce the term $-\eta^4/(2s^2\nu^3)$, singular where gravitational waves graze the boundary, and nothing cancels it. For conformal--mean-curvature data the coupling $\sigma_{l.o.}=-1/R$ of the boundary displacement to the conformal class adds, through \cref{eq:grl-detM-lo} with $A=\nu^2/2$ and $B=-\eta^2\nu/2$, the relative correction $-\sigma_{l.o.}\,\eta^4/(2s^2\nu^3)=+\eta^4/(2Rs^2\nu^3)$, and the two terms cancel identically. What remains singular is $-4\tau$: the conformal class contributes $-3\tau$, as for conformal-volume data, and the curvature correction to $A$ in the last row above, taken with the inward normal, contributes $-\tau$. This term is singular only where the gauge modes graze the boundary.
The remaining singular term, $4s^2/(R\eta^2\nu)$, would vanish only at $\nu\simeq-4s^2/(R\eta^2)\simeq4/R$ near $s=\pm i\eta$, which has $\mathrm{Re}(\nu)>0$ and is not admissible. The same holds in harmonic gauge, $\tilde\alpha=1$, where physical and gauge modes graze the boundary together and $\nu_{\tilde\alpha}=\nu$. The bracket becomes $[1+2\eta^2/(R\nu^3)]$, and $\nu^3=-2\eta^2/R$ has no growing mode that decays into the domain.

As for conformal-volume data (\cref{app:loss-conf-vol}), these roots lie inside the layers where the expansion breaks down. Here, retaining all $\mathcal{O}(1/R)$ terms moves one root off the imaginary axis for $\tilde\alpha > 1$, though again this shift is not robust. The resulting $\mathrm{Re}(s)$ is of order $1/R$ and decreases as the frequency grows, which is compatible with well-posedness. As noted in \cref{app:loss-conf-vol}, a sharp statement inside the layers would require analyzing the uniform asymptotics as in \cref{app_circular_boundary}.

What the expansion cannot exclude is growth inside the glancing layers. As for conformal-volume data, the curvature can shift the glancing modes by an amount that grows with frequency, $\mathrm{Re}(s)\sim\eta^{1/3}R^{-2/3}$, within the layers $|\nu|^3\lesssim\eta^2/R$ where our expansion no longer applies. Whether the shift goes towards growth is a question for the uniform asymptotics of these modes. Ref.~\cite{LiuReallSantosWiseman2025} carries out this analysis and finds growing modes, consistent with Ref.~\cite{AnninosGalanteManeerat2023}. The relation of these modes to the corner angle proposed in Ref.~\cite{AndersonAn2025a} is discussed in \cref{sec:conf-mean}.

\section{Eigenperturbations on Flat Background}\label{app:eigenpert}

Consider the orthogonal coordinate basis $(n, e_1, e_2, k)$ for $n$ 
the unit normal of the initial hypersurface. We choose the following metrics and null covectors for a flat background metric $g_0 = \mathrm{diag}(-1, 1, 1, 1) = g$:
\begin{align}
    g^{ab} &= \left(\begin{array}{cc}
        -1 &  \\
         & \mathbbm{1}
    \end{array}\right), & l_\pm &= \pm |k| n + k\label{eq:lphys-alpha}\\
    \tilde g^{ab} &= \left(\begin{array}{cc}
        -\frac1{\tilde \alpha^2} &  \\
         & \mathbbm{1}
    \end{array}\right) =\left(\begin{array}{cc}
        -\alpha^2 &  \\
         & \mathbbm{1}
    \end{array}\right), & \tilde l_\pm &= \pm \tilde\alpha |k| n + k\label{eq:ltilde-alpha}\\
    \hat g^{ab} &= \left(\begin{array}{cc}
        -\frac1{\hat \alpha^2} &  \\
         & \mathbbm{1}
    \end{array}\right), & \hat l_\pm &= \pm \hat \alpha |k| n + k
\end{align}
for some constants $\tilde \alpha, \hat \alpha$. Throughout this appendix any metric components that are not written explicitly vanish. We write $\alpha = \frac{1}{\tilde \alpha}$ and we will present the resulting eigenperturbations in the following subsections. A general plane-wave perturbation is of the form, cf. \cref{eq:my-ansatz},
\begin{align}
    H_{ab} &= \sum_{\sigma, \pm} \lambda_{\pm, \sigma}e^{i l_\pm^a x_a} (h^\sigma_\pm)_{ab}\breakline + \sum_{\chi, \pm} \tilde \lambda_{\pm, \chi}e^{ i \tilde l_\pm^a x_a}(\tilde  h^\chi_\pm)_{ab} \breakline+ \sum_{\hat h, \pm} \hat \lambda_{\pm, \theta}e ^{i  \hat l_\pm^a x_a } (\hat h^\theta_\pm)_{ab},
\end{align}
where we have indexed physical perturbations by the two choices of $\sigma$, gauge perturbations by four independent 4-vectors $\chi$ and the four constraint perturbations by $\theta$. As the eigenperturbations depend on the wave vectors, cf. \cref{eq:h-phys,eq:h-gauge,eq:def-hath,eq:def-hath*}, they differ for incoming and outgoing modes. We do not state the subscripts explicitly in this appendix, but they follow from the chosen wave vector $\ell \in \{l_\pm, \tilde l_\pm, \hat l_\pm\}$.

\subsection{Physical and Gauge Eigenperturbations}\label{sec:ev-phys-gauge}

With $l$ a null vector with respect to $g_{ab}$ and defining
\begin{align}
    \hat{ \mathfrak{L}}^{rs}_{ab} &= \delta_a^r\delta_b^s - \frac{2}{\hat l . \tilde g . \hat l} \hat l_{(a} \tilde{G}^{rsf} \ _{b)}\hat l_f\label{eq:defL},
\end{align}
and $\mathfrak{L}$ analogously, the following eigenperturbations solve \cref{eq:PS_1} 
for physical $\ell = l_\pm$, cf. \cref{eq:h-phys}: 
\begin{align}
    h_{ab}^\sigma &= \sigma_{ab} - \frac{2}{l.\tilde{g}.l} l_{(a}{{\tilde{G}}^{rsf}}\ _{b)} l_f \sigma_{rs}\\
    &= \mathfrak{L}_{ab}^{rs} \sigma_{rs}\\
    &= \sigma_{ab} - \frac{l_{a} (l.\tilde{g}.\sigma)_{b} + l_{b} (l.\tilde{g}.\sigma)_{a} - (\tilde{g}.\sigma) l_{a} l_{b}}{l.\tilde{g}.l}\\
    &\in \left\{\left(\begin{array}{cccc}
        0 & & & \\
         & 1 & & \\
         & & -1 & \\
         & & & 0
    \end{array}\right), \left(\begin{array}{cccc}
        0 & & & \\
         & 0 & 1 & \\
         & 1 & 0 & \\
         & & & 0
    \end{array}\right)\right\}
\end{align}
where $\sigma_{ab} \in \{e_{1a} e_{1b} - e_{2a} e_{2b} , \ e_{1a} e_{2b} + e_{1b} e_{2a} \}$ the traceless metrics on $\mathrm{span}(e_1, e_2)$. As the $l$ vector is chosen to be null with respect to the physical metric, the corresponding modes propagate at unit speed. 

We also find the four gauge eigenperturbations, which are eigenvectors of $\mathfrak{N}^{abrs}(\tilde l)$ with $\tilde l$ a null vector of the gauge metric $\tilde g$, cf. \cref{eq:h-gauge}:
\begin{align}
    \tilde{h}^\chi_{ab} &= \frac{\tilde l_a \chi_b + \tilde l_b \chi_a}{2}\\
    &\in \left\{|k|\left(\begin{array}{cccc}
        0 & \pm\frac{\tilde\alpha}{2} & & \\
        \pm\frac{\tilde\alpha}{2} & 0 & & \frac{1}{2} \\
         & & 0 & \\
         & \frac{1}{2} & & 0
    \end{array}\right), |k|\left(\begin{array}{cccc}
        0 & &  \pm\frac{\tilde\alpha}{2} & \\
        & 0 & & \\
        \pm\frac{\tilde\alpha}{2} &  & 0 & \frac{1}{2} \\
         & &  \frac{1}{2} & 0
    \end{array}\right), \right.\bbreakline
    |k|^2\left(\begin{array}{cccc}
-\tilde\alpha &  &  & \pm\tfrac12(\tilde\alpha-1)\\
 & 0 &  & \\
 &  & 0 & \\
\pm\tfrac12(\tilde\alpha-1) &  &  & 1
\end{array}\right), \bbreakline\left.
    |k|^2\left(\begin{array}{cccc}
   \tilde\alpha^2 & 0 & 0 & \pm\tilde\alpha\\
0 & 0 & 0 & 0\\
0 & 0 & 0 & 0\\
\pm\tilde\alpha & 0 & 0 & 1
    \end{array}\right)\right\}
\end{align}
where we choose the four independent 4-vectors $\chi \in \{e_1, e_2, \tilde l_\mp, \tilde l_\pm\}$.
These perturbations are linearly independent and propagate with speed $\tilde \alpha = \frac{1}{\alpha}$ as the wave vector $\tilde l$ is null with respect to $\tilde g$.

Note that all physical ($h$) and gauge ($\tilde h$) eigenvectors listed here are well defined for arbitrary values of $\tilde\alpha$, including the limit $\tilde\alpha \to \hat\alpha$, i.e. $\tilde g \to \hat g$.

\subsection{Constraint Eigenperturbations for \texorpdfstring{$\hat g \neq \tilde g, g$}{Constraint Metric different from Gauge and Physical Metrics}}

Now consider a null vector $\hat l$ with respect to $\hat g _{ab}$ (the constraint metric). For $\hat\alpha \neq \tilde\alpha, 1$ 
we find for the constraint eigenperturbations, 
cf. \cref{eq:def-hath},
\begin{align}
    \hat h_{ab}^\chi &= G_{abqr} \hat G^{qrst} \hat l_s \chi_t - \frac{\hat l^2}{\hat l . \tilde g . \hat l} \hat l_{(a} \chi_{b)} \bbreakline- \frac{2}{\hat l . \tilde g . \hat l} \hat l_{(a} \tilde{G}^{mnf} \ _{b)} G_{mnqr} \hat G^{qrst} \hat l_f \hat l_s \chi_t\\
    &= \hat{\mathfrak{L}}_{ab}^{mn} G_{mnqr} \hat G^{qrst} \hat l_s \chi_t - \frac{\hat l^2}{\hat l . \tilde g . \hat l} \hat l_{(a} \chi_{b)}\\
    &= \frac{(\hat g \hat l)_{(a} \chi_{b)}}{2} - \frac{\hat l^2}{\hat l . \tilde g . \hat l} \hat l_{(a} \chi_{b)} \bbreakline - \frac{1}{\hat l . \tilde g . \hat l} \frac{\hat l_{(a} (\hat g \hat l)_{b)} (\hat l \tilde g \chi) + \hat l_{(a} \chi_{b)} (\hat l \tilde g \hat g \hat l) - \hat l_{(a} \hat l_{b)} (\chi \tilde g \hat g \hat l)}{2},
\end{align}
resulting in
\begin{align}
    \hat h^{e_1}_{ab} =  
    &\frac{|k|\,(\hat\alpha^2-1)}{2(\tilde\alpha^2-\hat\alpha^2)}\begin{pmatrix}
0 & \pm\dfrac{\tilde\alpha^2(\hat\alpha^2-1)}{\hat\alpha} & 0 & 0\\[3mm]
\pm\dfrac{\tilde\alpha^2(\hat\alpha^2-1)}{\hat\alpha} & 0 & 0 & \tilde\alpha^2-1\\[3mm]
0 & 0 & 0 & 0\\[1mm]
0 & \tilde\alpha^2-1 & 0 & 0
\end{pmatrix}
\end{align}
\begin{align}
    \hat h^{e_2}_{ab} = 
    &\frac{|k|\,(\hat\alpha^2-1)}{2(\tilde\alpha^2-\hat\alpha^2)}\begin{pmatrix}
0 & 0 & \pm\dfrac{\tilde\alpha^2(\hat\alpha^2-1)}{\hat\alpha} & 0\\[3mm]
0 & 0 & 0 & 0\\[1mm]
\pm\dfrac{\tilde\alpha^2(\hat\alpha^2-1)}{\hat\alpha} & 0 & 0 & \tilde\alpha^2-1\\[3mm]
0 & 0 & \tilde\alpha^2-1 & 0
\end{pmatrix}
\end{align}
\begin{align}
    & \hat h^{n}_{ab} =
    \pm\frac{|k|\,(1-\hat\alpha^2)}{4\hat\alpha}\begin{pmatrix}
\dfrac{\tilde\alpha^2(1-\hat\alpha^2)}{\tilde\alpha^2-\hat\alpha^2} & 0 & 0 & 0\\[3mm]
0 & 1 & 0 & 0\\[1mm]
0 & 0 & 1 & 0\\[1mm]
0 & 0 & 0 & \dfrac{2\tilde\alpha^2-\hat\alpha^2-1}{\tilde\alpha^2-\hat\alpha^2}
\end{pmatrix}
\end{align}
for $\chi \in \{e_1, e_2, n\}$,
as well as, cf. \cref{eq:def-hath*},
\begin{align}
    \hat h^*_{ab} &= \left(\delta_a^r\delta_b^s - \frac{2}{ \hat l . \tilde g . \hat l} \hat l_{(a} \tilde{G}^{rst} \ _{b)} \hat l_t\right)\left(\hat g_{rs} - \frac{(g^{vw}\hat g_{vw})}{2}g_{rs}\right)\bbreakline + \frac{2\hat l_{a} \hat l_{b}}{\hat l . \tilde g . \hat l}\\
    &= \hat g_{ab} - \frac{(g\hat g)}{2}g_{ab} + \frac{4}{ \hat l . \tilde g . \hat l} \hat l_{a} \hat l_{b} + \frac{(g\hat g)}{ \hat l . \tilde g . \hat l}\hat l_{(a} (\tilde g\hat l)_{b)} - \frac{(g\hat g)^2}{2 \hat l . \tilde g . \hat l}\hat l_{a} \hat l_{b}
\end{align}
which yields
\begin{align}
    &\hat h^*_{ab} =\nonumber\\ 
    &\begin{pmatrix}
\dfrac{\tilde\alpha^2(\hat\alpha^4-1)}{2\hat\alpha^2(\tilde\alpha^2-\hat\alpha^2)} & 0 & 0 & \pm\dfrac{\tilde\alpha^2\hat A}{\hat\alpha(\tilde\alpha^2-\hat\alpha^2)}\\[3mm]
0 & -\dfrac{1+\hat\alpha^2}{2\hat\alpha^2} & 0 & 0\\[3mm]
0 & 0 & -\dfrac{1+\hat\alpha^2}{2\hat\alpha^2} & 0\\[3mm]
\pm\dfrac{\tilde\alpha^2\hat A}{\hat\alpha(\tilde\alpha^2-\hat\alpha^2)} & 0 & 0 & \dfrac{\hat A (\hat\alpha^2+2\tilde\alpha^2-1)}{2\hat\alpha^2(\tilde\alpha^2-\hat\alpha^2)}
\end{pmatrix}
\end{align}
where $\hat g_{rs}\equiv g_{ra}g_{sb}\,\hat g^{ab}$ and $\hat A \equiv \hat \alpha^2 - 1$.
By choosing $\hat h^{e_1}, \hat h^{e_2}, \hat h^{n}, \hat h^*$ for the constraint eigenvectors, we can complete the six eigenperturbations from \cref{sec:ev-phys-gauge} into a set of 10 linearly independent eigenvector metrics here. However, this does not hold in the limit $\hat \alpha \to 1$. 

\subsection{Constraint Eigenperturbations for \texorpdfstring{$\hat g = g$}{Constraint Metric = Background Metric}}
\newcommand{\trace}{\mathrm{tr}}

Now consider $\hat \alpha = 1$, i.e. $\hat g = g$, and arbitrary $\tilde\alpha$, possibly $\tilde\alpha = 1 = \hat\alpha$. 
In this case, any eigenvector of the form
\begin{align}
    (\mathbbm{1}^{rs}_{ab} + \mathfrak{L}^{rs}_{ab} - \hat{\mathfrak{L}}^{rs}_{ab}) \theta_{rs}
\end{align}
with arbitrary $\theta$ solves the characteristic equation \cref{eq:PS_1}. In particular, we can choose alternative constraint eigenvectors
\begin{align}
    \hat h^\theta_{ab} &= (\mathbbm{1}^{rs}_{ab} + \mathfrak{L}^{rs}_{ab} - \hat{\mathfrak{L}}^{rs}_{ab}) \theta_{rs} \\
    &= \theta_{ab} + \frac{2 (\hat l \theta - \hat l\tilde g \theta)_{(a}\hat l_{b)} - \trace(\theta - \theta\tilde g) \hat l_a \hat l_b}{\hat l . \tilde g . \hat l}, \\
    &\in \left\{\left(\begin{array}{cccc}
        0 &  & & \\
         & 0 & & \frac{|k|}{2} \\
         & & 0 & \\
         & \frac{|k|}{2} & & 0
    \end{array}\right), \left(\begin{array}{cccc}
        0 & &  & \\
        & 0 & & \\
         &  & 0 & \frac{|k|}{2}\\
         & & \frac{|k|}{2} & 0
    \end{array}\right),\right.\bbreakline \left.\left(\begin{array}{cccc}
        0 & & & \\
         & 0 & & \\
         & & 0 & \\
         & & & |k|^2
    \end{array}\right), \left(\begin{array}{cccc}
        0 & & & \\
         & 1 & & \\
         & & 1 & \\
        & & & 0
    \end{array}\right)\right\}
\end{align}
for $\theta_{ab} \in\left\{e_{1(a} k_{b)}, e_{2(a} k_{b)}, k_ak_b, e_{1a}e_{1b} + e_{2a}e_{2b}\right\}$. For these choices of $\theta$ and our $\tilde g$, we have $\tilde g^{rs} \theta_{st} = g^{rs} \theta_{st}$ as $\tilde g$ and $g$ only differ in the $m$ component and we choose $\theta$ not to have any $m$ components. These $\hat h^\theta$ are only solutions in the case $\hat g = g$, but in this setting they are well-defined also in the limit $\tilde g \to g = \hat g$.
We can thus take the limit $\hat g \to g$ for constant $\tilde g$ with the $\hat h^\chi, \hat h^*$ from before, but can take advantage of the increased space of eigenvectors in this setting and then take the limit $\tilde g \to g$ using the basis of $\hat h^\theta$.

\end{document}